\pdfoutput=1
\documentclass[%
prl,reprint,
notitlepage,
superscriptaddress,
footinbib,
bibnotes,
amsmath,
amssymb,
aps,
floatfix,
nolongbibliography
]{revtex4-2}
\usepackage[T1]{fontenc}

\usepackage{color}
\usepackage{amsmath}
\usepackage{amssymb}
\usepackage{bm}
\usepackage{graphicx}
\usepackage[usenames,dvipsnames]{xcolor}
\usepackage[%
  colorlinks=true,
  urlcolor=blue,
  linkcolor=blue,
  citecolor=blue
]{hyperref}

\makeatletter

\protected\def\revtex@note@sep{}

\def\revtex@split@notes#1{%
  \expandafter\revtex@split@notes@i
  #1\revtex@note@sep\@nil
}

\def\revtex@split@notes@i#1\revtex@note@sep#2\@nil{%
  \frontmatter@footnote{#1}%
  \def\revtex@rest{#2}%
  \ifx\revtex@rest\@empty
  \else
    \comma@space
    \expandafter\revtex@split@notes@i#2\@nil
  \fi
}

\def\revtex@print@notes#1{%
  \begingroup
    \def\@separator{\noexpand\revtex@note@sep}%
    \protected@edef\revtex@notes{#1}%
    \expandafter\revtex@split@notes
      \expandafter{\revtex@notes}%
  \endgroup
}

\def\doauthor#1#2#3{%
  \ignorespaces#1\unskip\@listcomma
  \begingroup
    #3%
  \@if@empty{#2}{\endgroup{}{}}{%
    \endgroup{\comma@space}{}%
    \revtex@print@notes{#2}%
  }%
  \space\@listand
}

\makeatother

\usepackage{array}
\usepackage{ulem}
\usepackage{tikz}
\usetikzlibrary{calc,decorations.markings}

\usepackage{mathrsfs}

\DeclareMathOperator{\erf}{erf}
\newcommand{\id}{\mathrm{d}} % for integral d

\renewcommand{\d}[2]{\frac{\id #1}{\id #2}} % for derivatives
\newcommand{\dd}[2]{\frac{\id^2 #1}{\id #2^2}} % for double derivatives
\newcommand{\pd}[2]{\frac{\partial #1}{\partial #2}} 
\definecolor{bleu}{rgb}{0.16,0.2.5,0.36}
\definecolor{darkGreen}{RGB}{4,161,85}

\begin{document}
\pdfoutput=1

\setlength{\parskip}{0pt} % MG: added to fix issue with parskip on page 1

\title{Rate-Enabled Access to Restabilized States through Sequential Bifurcations}

%Rate-Enabled Access to Restabilized States across a Finite Unstable Interval

\author{Weicheng Huang}
\thanks{These authors contributed equally.}
\affiliation{School of Engineering, Newcastle University, Newcastle upon Tyne, NE1 7RU, UK}

\author{Michael Gomez}
\thanks{These authors contributed equally.}
\email{michael.gomez@kcl.ac.uk}
\affiliation{Department of Engineering, King's College London, Strand, London, WC2R 2LS, UK}

\author{Mingchao Liu}
\email{m.liu.2@bham.ac.uk}
\affiliation{Department of Mechanical Engineering, University of Birmingham, Birmingham, B15 2TT, UK}

%TC:ignore
\begin{abstract}

Mechanical instabilities drive transitions between equilibrium configurations, potentially rendering restabilized states inaccessible under quasi-static loading. We show that finite-rate loading can circumvent this constraint when a primary equilibrium branch loses and regains linear stability through two sequential pitchfork bifurcations. Under slow loading, symmetry-breaking perturbations grow within the intervening unstable interval and divert the system toward a buckled branch. Above a critical loading rate, however, the system traverses this interval before perturbations grow appreciably and approaches the restabilized primary state. Using a minimal truss model, we perform an asymptotic analysis of the dynamics and derive a scaling law for the critical imperfection amplitude for this dynamic bridging. This scaling law exhibits an exponential dependence on the inverse loading rate, as expected for linear instability, modulated by an algebraic term that depends delicately on the importance of external damping. We demonstrate that the underdamped scaling holds for both a precompressed beam under midpoint indentation and a precompressed ribbon under transverse shear. These results offer a strategy for designing functional mechanical systems in which distinct states can be programmed through the magnitude and rate of a single loading parameter.
\end{abstract}
%TC:endignore

\date{\today}

\maketitle

Elastic instabilities can redirect mechanical systems from one equilibrium configuration to another. Buckling and snap-through, for example, enable rapid shape change, energy release, and switching in systems ranging from biological structures to deployable devices, soft robots, and mechanical metamaterials \cite{forterre2005venus,rafsanjani2015snapping,chen2018harnessing,Wang2023insect,yan2025snap}. In such systems, function is governed not only by the stable configurations that exist, but also by the pathways through which transitions between them occur \cite{sano2019twist,radisson2023elastic,Wang2024transient,miyazawa2026dynamic}.

A fundamental constraint on these pathways is stability. Under quasi-static loading, a mechanical system typically follows a stable equilibrium branch until that branch loses stability, after which small perturbations, often arising from initial imperfections, grow and divert the system \cite{bazant2010stability}. Unstable equilibrium segments therefore organize the bifurcation landscape but are not normally followed during quasi-static evolution \cite{thompson1963basic,wheatcroft2023}. Even if the original branch regains stability upon further loading, the system may already have evolved toward a competing stable branch, rendering the restabilized states inaccessible. Consequently, the range of configurations accessible through a single actuation input is limited, even when multiple stable configurations may coexist.

Finite-rate loading offers a possible way around this constraint.
Loss of static stability need not lead to immediate departure from an equilibrium branch: an unstable mode requires finite time to grow and reach a macroscopic amplitude \cite{simpkins2026snap}, giving rise to \textit{bifurcation delay} when the relevant control parameter varies in time \cite{haberman1979slowly,erneux1986imperfect,mandel1987slow,maree1996slow,su2001,neishtadt2009stability}. Such delays have been widely studied in dynamic buckling and snap-through, where the loading rate can shift observed instability thresholds and alter transition dynamics \cite{hoff1951dynamics,erneux1989,tredicce2004,majumdar2013,Zhao2019,huang2024exploiting,Wang2024transient}. Related delay phenomena arise in many other physical systems, including laser emissions~\cite{tredicce2004}, bistable chemical reactions \cite{erneux1989}, and phase transitions in nematic liquid crystals \cite{majumdar2013}. However, when a branch is unstable over only a limited range of a control parameter, delay may do more than postpone departure. Can the system traverse or `bridge' the entire unstable interval while remaining close to the original branch until stability is recovered? If so, what determines the threshold for such bridging?

\begin{figure*}[t!]
    \centering
    \includegraphics[width=\linewidth]{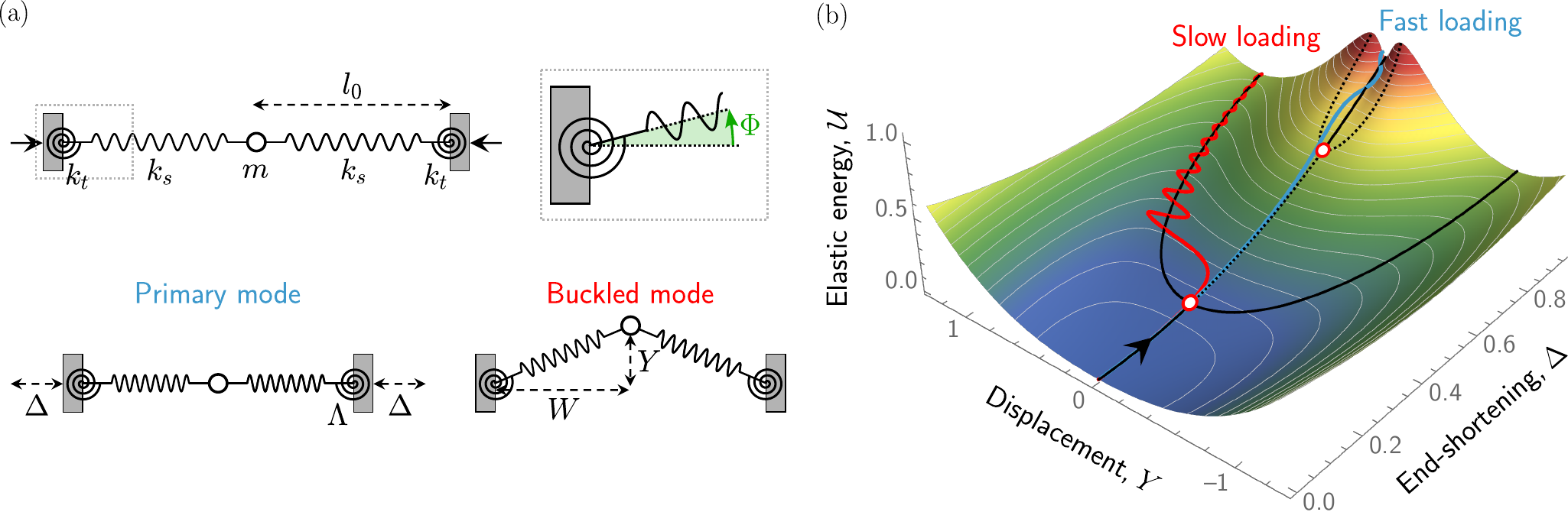}
    \caption{ \textbf{Theoretical model and rate-dependent path selection.}
    (a) Truss model with a symmetric primary mode and a symmetry-breaking buckling mode.
    (b) Landscape of the dimensionless elastic energy $\mathcal{U}(\Delta,Y)$, showing two sequential pitchfork bifurcations along the primary equilibrium branch. Under slow loading, symmetry-breaking perturbations grow within the unstable interval and divert the system onto a buckled branch. Under fast loading, the system traverses the unstable interval before these perturbations reach macroscopic amplitude, allowing it to reach the restabilized segment of the primary branch.
    See Movie~S1 in the Supplemental Material~\cite{endnoteSM} for the corresponding dynamics.
    }
    \label{fig:model}
\end{figure*}

Here, we show that such bridging behavior is possible when the system is symmetric about a primary equilibrium branch that undergoes two sequential pitchfork bifurcations, losing linear stability at the first bifurcation and regaining it at the second (Fig.~\ref{fig:model}). Under sufficiently slow loading, symmetry-breaking perturbations grow after the first bifurcation point and divert the system onto a buckled branch. At sufficiently high loading rates, however, the system traverses the unstable interval before these perturbations grow significantly in magnitude, allowing it to remain close to the primary branch until stability is recovered. We study a modified form of the von Mises truss~\cite{mises1923} as a simple model system which exhibits this phenomenology; similar truss structures have been successfully used to gain analytical insight into dynamic buckling behavior in a range of elastic and viscoelastic systems \cite{nachbar1967,hayman1978,santer2010,brinkmeyer2013,Zhang2016,Gomez2019,Wang2023insect,Wang2024transient,Giudici2025}. We analytically derive an exponentially sensitive rate--imperfection threshold at which bridging occurs. We then demonstrate the same mechanism and scaling behavior in two continuum elastic systems: a precompressed beam under midpoint indentation, and a precompressed ribbon under transverse shear. These results establish rate-enabled traversal of finite unstable intervals as a route to stable mechanical states that cannot normally be reached under quasi-static loading.

We consider the von Mises truss shown in Fig.~\ref{fig:model}(a).
The truss consists of a central point mass \(m\) connected to two identical linear springs of stiffness \(k_s\) and natural length \(l_0\).
The outer ends of the linear springs are attached to pin joints through torsional springs of stiffness \(k_t\).
The truss serves as a lumped model for a continuum elastic structure that exhibits symmetry-breaking buckling; the linear and torsional springs represent stretching (membrane) and bending stiffness, respectively.
% Geometric imperfection is introduced by prescribing 
To model the presence of geometric imperfections, we prescribe a small inclination angle \(\Phi\geq0\) of the linear springs in their natural state [Fig.~\ref{fig:model}(a)]. 
% Viscous damping is included with constant coefficient $\eta$.
%
A symmetric end-shortening \(2\delta(t)\) (with $0\leq\delta< l_0\cos\Phi$, where $\delta=l_0\cos\Phi$ corresponds to complete compression) is imposed horizontally at time $t$, so that the point mass moves only in the vertical direction with displacement \(y(t)\). Viscous damping is included with constant coefficient $\eta$.
Introducing the dimensionless variables $T=t/\sqrt{m/k_s}$, $\Delta={\delta}/{l_0}$, $W=\cos \Phi -\Delta$, $Y={y}/{l_0}$ and  $\Lambda=k_t/(l_0^2k_s)$, the dimensionless elastic energy (scaled by \(k_s l_0^2\)) is
\begin{equation*}
{\mathcal{U}}(\Delta,Y)
=
\left(\sqrt{W^2+Y^2}-1\right)^2
+
\Lambda
\left[
\tan^{-1}\left(\frac{Y}{W}\right)-\Phi
\right]^2.
% \label{eq:energy_truss}
\end{equation*}
The dimensionless energy landscape is shown in Fig.~\ref{fig:model}(b). Throughout, we focus on the case when the end-shortening $\Delta$ is ramped at a constant rate $\dot{\Delta}=\id\Delta/\id T\geq 0$ over the physical range $0\leq\Delta<\cos\Phi$. Using $\Delta$ as the independent variable ($\id/\id T=\dot{\Delta}\,\id/\id\Delta$, etc.), the equation of motion of the point mass can then be written as
\begin{equation}
\dot{\Delta}^{2}\dd{Y}{\Delta} +\Upsilon\dot{\Delta}\d{Y}{\Delta} = -\pd{\mathcal{U}}{Y} \equiv F(\Delta,Y),
\label{eq:ramp_ode}
\end{equation}
where \(\Upsilon= \eta/\sqrt{mk_s}\) is a dimensionless damping coefficient and $F$ corresponds to the internal elastic force. The full expression for $F$ is provided in the Supplemental Material~\cite{endnoteSM} and is used in numerical solutions; in what follows, it is useful to consider its expansion for small imperfection $\Phi$ and displacement $Y$: 
\begin{equation}
F(\Delta,Y) \sim
\frac{2\Lambda}{1-\Delta}\Phi
+
Q(\Delta)Y
-
R(\Delta)Y^3,
\label{eq:force_expansion}
\end{equation}
where we introduce $Q(\Delta) =
2\left(\Delta-\Delta^2-\Lambda\right)/(1-\Delta)^2$ and $R(\Delta) =
(1-\Delta-8\Lambda/3)/(1-\Delta)^4$.

\begin{figure}[t!]
    \centering
    \includegraphics[width=\linewidth]{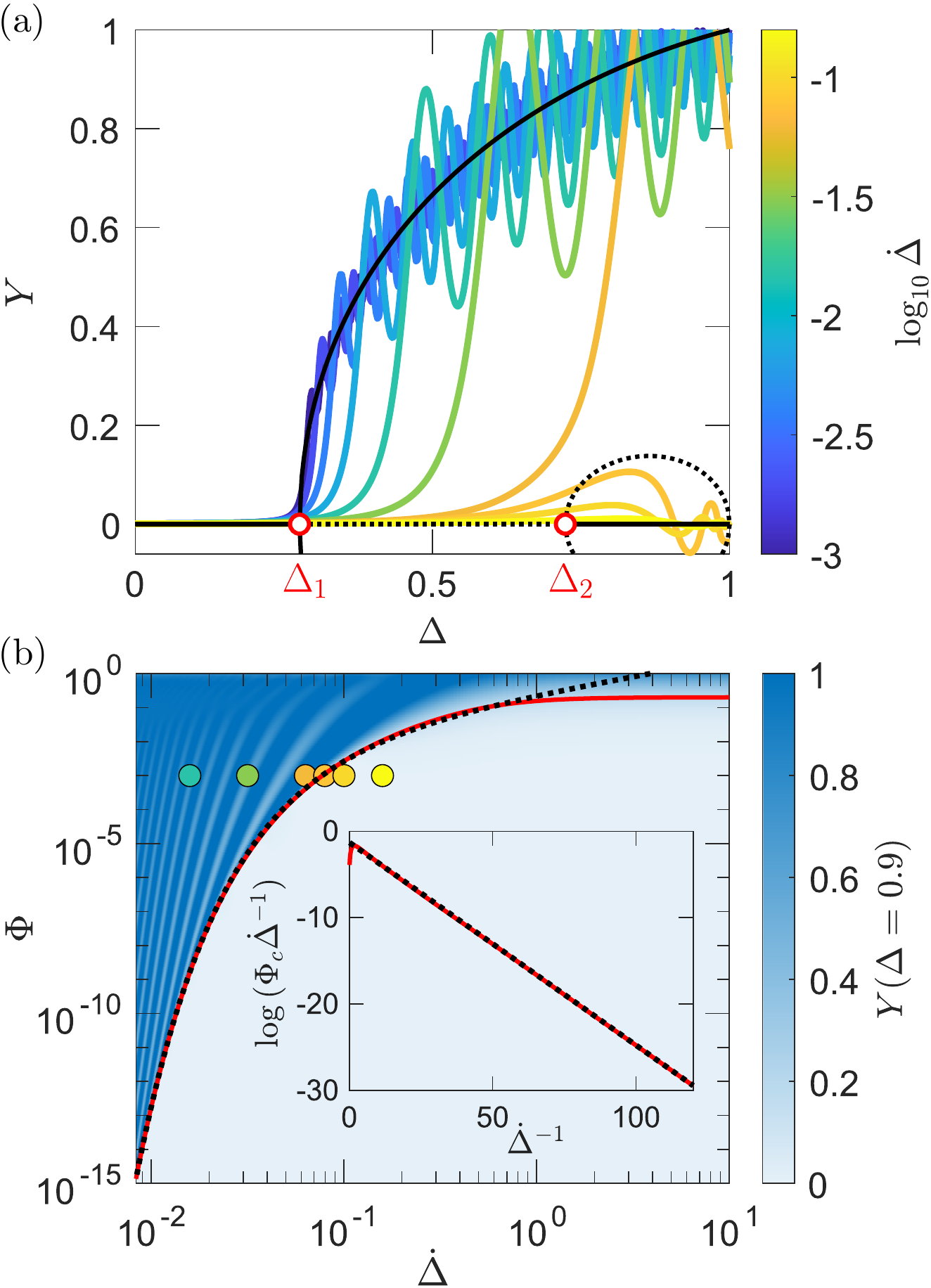}
    \caption{\textbf{Underdamped dynamics and rate-dependent mode selection in the truss model.}
    (a) Numerical trajectories at fixed imperfection angle $\Phi=10^{-3}$ for different loading rates $\dot{\Delta}$ (colored curves; see colorbar). The black curves show the equilibrium solutions of the perfect system ($\Phi=0$), with solid and dotted segments denoting linearly stable and unstable equilibria, respectively; red circles mark the pitchfork bifurcations at $\Delta=\Delta_i$ ($i=1,2$).
    (b) Mode-selection diagram in the $(\dot{\Delta},\Phi)$ plane, colored by the displacement $Y$ at $\Delta=0.9$. Small values of $Y(0.9)$ indicate bridging to the restabilized primary branch, whereas large values indicate departure onto the stable buckled branch. Colored circles mark the parameters used for the trajectories in (a). The solid red curve shows the numerically-determined threshold $\Phi_c(\dot{\Delta})$ separating the two outcomes, while the dotted black curve shows the asymptotic prediction of Eq.~\eqref{eq:Phi_under}. Inset: plot of $\log{(\Phi_c\dot{\Delta}^{-1})}$ against $\dot{\Delta}^{-1}$, showing an approximately linear relationship. In both panels, $\Upsilon=0$ and $\Lambda=0.2$.
    }
    \label{fig:trussunderdamped}
\end{figure}

We first consider the equilibrium solutions of Eq.~\eqref{eq:ramp_ode} satisfying $F(\Delta,Y) = 0$. %; these solutions describe the behavior of the system in the quasi-static limit $\dot{\Delta}\to 0$. 
In the case of zero imperfection angle ($\Phi=0$, the `perfect system'), the system is symmetric about the primary equilibrium branch \(Y=0\), which exists for all \(\Delta\).
Local bifurcations of this branch occur when the linear stiffness \(Q=\partial F/\partial Y|_{Y=0}\) vanishes, i.e., when $\Delta-\Delta^2-\Lambda=0$, giving two critical end-shortenings $\Delta_1 = ({1-\sqrt{1-4\Lambda}})/{2}$ and $\Delta_2 = ({1+\sqrt{1-4\Lambda}})/{2}$; these end-shortenings are real and lie in the physical range of $\Delta$ (with $0<\Delta_1<1/2<\Delta_2<1$) provided \(0<\Lambda<1/4\).
The coefficients $Q(\Delta)$ and $R(\Delta)$ in Eq.~\eqref{eq:force_expansion} can be expanded
in the vicinity of these bifurcation points, yielding
\begin{equation}
F
\sim
2\Delta_i\Phi
-
C_i(\Delta-\Delta_i)Y
+
D_iY^3,
\qquad i=1,2,
\label{eq:pitchfork_normal_form}
\end{equation}
where $C_i=-Q'(\Delta_i)$ and $D_i=-R(\Delta_i)$.
For $0<\Lambda<1/4$, we have $C_{2}>0$, $C_{1}<0$ and $D_{2}>0$, while $D_{1}$ changes sign when $\Lambda=15/64$~\cite{endnoteSM}. We deduce that, when $\Phi=0$, $\Delta = \Delta_{1}$ corresponds to a pitchfork bifurcation (subcritical if $15/64<\Lambda<1/4$ and $D_1>0$; supercritical if $0<\Lambda<15/64$ and $D_1<0$), at which $Y=0$ becomes linearly unstable and buckled equilibrium branches with $Y \sim \pm \sqrt{C_1(\Delta-\Delta_1)/D_1}$ emerge. The second point, $\Delta = \Delta_{2}>\Delta_{1}$, corresponds to a subcritical pitchfork bifurcation, at which the primary branch $Y=0$ regains linear stability and unstable buckled branches with $Y \sim \pm \sqrt{C_2(\Delta-\Delta_2)/D_2}$ emerge. The equilibrium branches of the perfect system are shown in  Fig.~\ref{fig:model}(b) and Fig.~\ref{fig:trussunderdamped}(a), where solid and dotted black curves denote linearly stable and linearly unstable equilibria, respectively. For \(\Phi\neq0\), the pitchforks bifurcations unfold into disconnected equilibrium branches whose stability is inherited from the perfect system~\cite{endnoteSM}.

We next consider the dynamics for a non-zero ramping rate, $\dot{\Delta}>0$, starting the system at rest in the natural configuration. %  when $\Delta=0$.
Numerical integration of Eq.~\eqref{eq:ramp_ode} reveals a dynamic delay in the onset of buckling once the end-shortening exceeds the first bifurcation point $\Delta_1$; see Fig.~\ref{fig:trussunderdamped}(a), which plots trajectories for the case of zero damping ($\Upsilon = 0$).
For sufficiently slow ramps $\dot{\Delta}$, the system reaches the stable buckled branch emerging at $\Delta_1$ and remains buckled until complete compression.
For faster ramps, however, the system traverses the unstable interval \(\Delta_1<\Delta<\Delta_2\) before $Y$ grows appreciably, instead returning to the primary branch beyond \(\Delta_2\).
This second type of response, which we refer to as \emph{bridging}, occurs above a critical loading rate; or equivalently, for a specified $\dot{\Delta}$, below a critical imperfection $\Phi=\Phi_c(\dot{\Delta})$. 
To further quantify this bridging threshold, we perform numerical sweeps over the $(\dot{\Delta},\Phi)$ parameter space, using the displacement near complete compression, $Y(\Delta=0.9)$, to distinguish buckling ($Y(\Delta=0.9) > 0$) from bridging ($Y(\Delta=0.9)\approx 0$)~\cite{endnoteSM}. The resulting mode-selection diagram in Fig.~\ref{fig:trussunderdamped}(b) shows that the critical imperfection $\Phi_c$ decreases rapidly as $\dot{\Delta}$ decreases.

To gain further insight into the bridging behavior, we perform an asymptotic analysis of the dynamics in the limit of small ramping rate, $\dot{\Delta}\ll 1$. We continue to focus on the zero damping case, $\Upsilon = 0$; detailed asymptotic and numerical analyses of both underdamped and overdamped limits are given in the Supplemental Material~\cite{endnoteSM}.
Near the first pitchfork $\Delta_1$, the expansion of $F$ in Eq.~\eqref{eq:pitchfork_normal_form} ($i=1$) applies. 
A scaling analysis \cite{endnoteSM} shows that the cubic term in the expansion is negligible at this stage since $Y$ is still very small, i.e., $F \sim 2\Delta_1\Phi - C_1(\Delta-\Delta_1)Y$. Substituting into Eq.~\eqref{eq:ramp_ode} with $\Upsilon =0$, the remaining terms are balanced by setting $\Delta = \Delta_{1} + (-\dot{\Delta}^2/C_1)^{1/3}\mu$ and $Y = 2\Delta_{1}\Phi(-C_{1}\dot{\Delta})^{-2/3}\mathcal{Y}$.
To leading order, Eq.~\eqref{eq:ramp_ode} in terms of $\mathcal{Y}(\mu)$ becomes
\begin{equation}
    \dd{\mathcal{Y}}{\mu} \sim 1 + \mu\mathcal{Y}. 
    \label{eqn:normalform1}
\end{equation}
With $\dot{\Delta}\ll 1$, entering and leaving the vicinity of the pitchfork corresponds to $\mu\to-\infty$ and $\mu\to+\infty$, respectively.
The solution of Eq.~\eqref{eqn:normalform1} with the correct behavior \cite{endnoteSM} as $\mu\to-\infty$ is the particular integral $\mathcal{Y}(\mu)= \pi \mathrm{Hi}(\mu)$, where $\mathrm{Hi}$ is the Scorer function \cite{scorer1950}. Using $\mathrm{Hi}(\mu)\sim \mathrm{Bi}(\mu)$ for large $\mu$, where $\mathrm{Bi}(\cdot)$ is the Airy function of the second kind, the trajectory grows exponentially as it exits the first pitchfork bifurcation according to $\mathcal{Y}(\mu) \sim \pi\mathrm{Bi}(\mu) \sim \sqrt{\pi}\mu^{-1/4}\exp\left(2\mu^{3/2}/3\right)$.

When the system is between the two pitchforks, the imperfection term is negligible and the displacement remains small, $Y\ll1$ \cite{endnoteSM}. Retaining only the linear term $Q(\Delta)Y$ in the expansion \eqref{eq:force_expansion}, Eq.~\eqref{eq:ramp_ode} becomes
\begin{equation}
    \dot{\Delta}^2\dd{Y}{\Delta} \sim Q(\Delta)Y.
    \label{eqn:betweenpitchforks}
\end{equation}
For $\dot{\Delta}\ll 1$, this equation can be solved asymptotically using the WKB method~\cite{Bender1999}.
The leading-order solution that matches backwards to the exponential growth near the first pitchfork bifurcation is
\begin{align}
    Y(\Delta)&\sim \frac{2\sqrt{\pi}\Delta_{1}\Phi}{(-C_{1}\dot{\Delta})^{1/2}}\frac{\exp\left\{\frac{1}{\dot{\Delta}}\int_{\Delta_{1}}^{\Delta}[Q(\xi)]^{1/2}\,\id\xi\right\}}{\left[Q(\Delta)\right]^{1/4}}. \label{eqn:WKBsol}
\end{align}

This WKB solution breaks down near the second pitchfork $\Delta=\Delta_2$, corresponding to the second root of $Q(\Delta)=0$, at which point the expansion of $F$ in Eq.~\eqref{eq:pitchfork_normal_form} ($i=2$) applies. A scaling analysis \cite{endnoteSM} indicates that only the imperfection term is now negligible. A balance between the terms in $F\sim-C_2(\Delta-\Delta_2)Y+D_2Y^3$ and the inertia term in Eq.~\eqref{eq:ramp_ode} motivates setting $\Delta = \Delta_{2} + (\dot{\Delta}^2/C_{2})^{1/3}\lambda$ and $Y = (C_{2}\dot{\Delta})^{1/3}D_{2}^{-1/2}\mathscr{Y}$, for which Eq.~\eqref{eq:ramp_ode} reduces to
\begin{equation}
    \dd{\mathscr{Y}}{\lambda} \sim -\lambda\mathscr{Y}+\mathscr{Y}^3,
    \label{eqn:normalform2}
\end{equation}
which is the normal form for linear ramping through a subcritical pitchfork.
As $\lambda\to-\infty$, the cubic term in Eq.~\eqref{eqn:normalform2} is negligible and the incoming solution is proportional to the Airy function, $\mathscr{Y}\sim c\mathrm{Ai}(-\lambda)$.
The constant \(c\) is determined by matching backwards to Eq.~\eqref{eqn:WKBsol}, giving
\begin{equation}
    c=\frac{4\pi D_2^{1/2}\Delta_1\Phi}{(-C_1C_2)^{1/2}\dot{\Delta}}\exp\left[\frac{\pi(1-2\sqrt{\Lambda})}{\sqrt{2}\dot{\Delta}}\right]. 
    \label{eqn:solncmatch}
\end{equation}
Unlike at the first pitchfork, the cubic term in Eq.~\eqref{eqn:normalform2} prevents a closed-form solution.
This equation can be rescaled to the homogeneous second Painlev\'e equation~\cite{deift1995asymptotics}, for which the asymptotics have been analysed previously; with the condition $\mathcal{Y}\sim c\mathrm{Ai}(-\lambda)$
as $\lambda\to-\infty$, the threshold for bridging,
separating decaying oscillations from finite-$\lambda$
blow-up, occurs at $c=\sqrt{2}$~\cite{Hastings1980}.
Setting \(c=\sqrt{2}\) and \(\Phi=\Phi_c\) in Eq.~\eqref{eqn:solncmatch} gives the underdamped result (labeled UD):
\begin{equation}
    \Phi_c = A^{\mathrm{UD}}\dot{\Delta}\exp\left(-\frac{B^{\mathrm{UD}}}{\dot{\Delta}}\right),
    \label{eq:Phi_under}
\end{equation}
where $A^{\mathrm{UD}}$ and $B^{\mathrm{UD}}$ are constants that can be expressed in terms of $\Lambda$. While we derived the above by neglecting damping altogether ($\Upsilon = 0$), the asymptotic analysis still holds for non-zero damping provided $\Upsilon\ll\dot{\Delta}^{1/3}$~\cite{endnoteSM}. Similar analysis~\cite{endnoteSM} for overdamping (OD) gives
\begin{equation}
    \Phi_c = A^{\mathrm{OD}}\left(\Upsilon\dot{\Delta}\right)^{3/4}\exp\left(-\frac{B^{\mathrm{OD}}}{\Upsilon\dot{\Delta}}\right), 
    \label{eq:Phi_over}
\end{equation}
which is valid for $\dot{\Delta}^{1/3}\ll\Upsilon\ll\dot{\Delta}^{-1}$.

In Fig.~\ref{fig:trussunderdamped}(b), the asymptotic prediction \eqref{eq:Phi_under} agrees closely with the numerical threshold in the slow-ramping regime without fitting parameters.  The inset of Fig.~\ref{fig:trussunderdamped}(b) confirms that the numerical threshold falls onto a straight line when $\log(\Phi_c\dot{\Delta}^{-1})$ is plotted against $\dot{\Delta}^{-1}$ on linear axes, as predicted by the scaling law \eqref{eq:Phi_under}.

We have shown that the critical imperfection for bridging decreases exponentially as the ramping rate $\dot{\Delta}\to 0$, reflecting the cumulative amplification of symmetry-breaking perturbations over the linearly unstable interval. To test whether the bridging mechanism can be observed in other, more complicated systems, we next consider two continuum elastic systems that exhibit a similar bifurcation structure. In both systems, we consider a uniform elastic rod of length \(l\), width \(w\), thickness \(h\), bending stiffness $B$, and density \(\rho\). The rod is pre-compressed into a planar arch shape by applying an end-shortening  $l/2$ while clamping its ends horizontally; a small end-rotation $\Psi$ is then introduced as a symmetry-breaking imperfection. In what follows, lengths are non-dimensionalized by $l$ and time by the inertial timescale $t^* = \sqrt{\rho h w l^4/B}$, with $\dot{(\cdot)}$ denoting differentiation with respect to dimensionless time. We perform numerical simulations of the equilibrium states and dynamics using a discrete differential geometry framework~\cite{endnoteSM}, again focussing on the underdamped case.

\begin{figure*}[t]
    \centering
    \includegraphics[width=\linewidth]{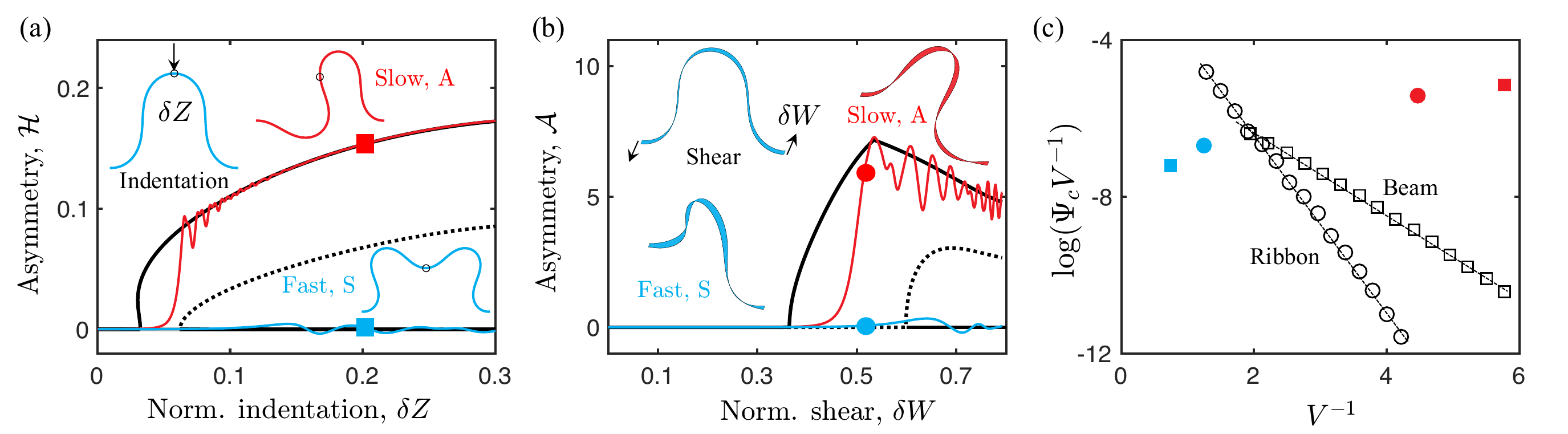}
    \caption{
    \textbf{Rate-dependent mode selection in continuum elastic systems.}
    We plot trajectories of the deformation asymmetry for a pre-compressed rod subject to (a) midpoint indentation and (b) transverse shear, each varied at a constant rate $V$ starting from zero.
    In (a)--(b), for a fixed imperfection angle $\Psi$, slow loading (red curve) allows symmetry-breaking perturbations to direct the system toward an asymmetric state A, whereas fast loading (blue curve) allows the system to bridge the unstable interval and approach the restabilized symmetric state S.
    Symbols mark the configurations illustrated by the corresponding insets.
    (c) Rate--imperfection thresholds for both rod systems.
    Open squares and circles denote the numerically-determined critical imperfection angles $\Psi_c$ for bridging under midpoint indentation and transverse shear, respectively.
    Filled symbols indicate the parameters used for the corresponding trajectories in (a)--(b).
    Plotting $\log(\Psi_c V^{-1})$ against $V^{-1}$ yields approximately linear relationships (dashed lines), consistent with the scaling law \eqref{eq:Phi_under} predicted by the truss model.
    See Movies~S2 and S3 in the Supplemental Material~\cite{endnoteSM} for the corresponding dynamics in (a) and (b), respectively.}
    \label{fig:systemPlot}
\end{figure*}

First, the pre-compressed rod is subject to an in-plane midpoint indentation $\delta Z$, as shown in Fig.~\ref{fig:systemPlot}(a). We measure the asymmetry of the deformation using the difference between the mean heights of the left and right halves of the rod, denoted \(\mathcal{H}\).
Plotting the equilibrium branches reveals two sequential pitchfork bifurcations along the symmetric primary branch (characterized by $\mathcal{H}=0$), which loses linear stability at the first bifurcation and regains it at the second; a linearly stable, asymmetric branch emerges from the first bifurcation \cite{huang2021snap}.
Finite-rate indentation selects between these competing configurations. At low rates $\delta\dot{Z}$, symmetry-breaking perturbations grow appreciably after the first bifurcation and divert the beam onto the asymmetric branch. At sufficiently high rates $\delta\dot{Z}$, the beam traverses the intervening unstable interval and remains close to the symmetric primary branch until stability is recovered.

Similar phenomenology arises if the pre-compressed rod is instead subject to a transverse shear $\delta W$, as seen in Fig.~\ref{fig:systemPlot}(b). 
The deformation asymmetry \(\mathcal{A}\) is now defined as the difference between the total curvatures of the left and right halves of the ribbon. 
The primary branch ($\mathcal{A}=0$) again loses stability at the first pitchfork bifurcation and regains it at the second, while a branch of symmetry-broken configurations emerges from the first bifurcation~\cite{huang2020shear}. 
Accordingly, slow shear rates $\delta\dot{W}$ select the asymmetric branch, whereas rapid rates $\delta\dot{W}$ allow the ribbon to bridge the intervening unstable interval to the restabilized primary state.

Finally, for both continuum systems, we determine the critical imperfection angle for bridging, $\Psi=\Psi_{c}(V)$, where the loading rate $V=\delta\dot{Z}$ (midpoint indentation) or $V=\delta\dot{W}$ (transverse shear). 
As shown in Fig.~\ref{fig:systemPlot}(c), plotting $\log( \Psi_{c}  V^{-1})$ against $V^{-1}$ yields an approximately linear relation for each system, confirming the scaling law \eqref{eq:Phi_under} predicted by the truss model.

We have shown that dynamic loading allows mechanical systems to `bridge' an interval of linear instability and reach the basin of attraction for a restabilized primary state, which would otherwise be inaccessible under quasi-static loading. Asymptotic analysis of a discrete truss model predicts that the critical imperfection amplitude for bridging,  $\Phi_c$, obeys a scaling law of the form $\Phi_c = A\dot{\Delta}^{\gamma}\exp(-B/\dot{\Delta})$, where $\gamma$, $A$ and $B$ are constants. The exponential term in this scaling is to be expected for a linear instability, since symmetry-breaking perturbations grow exponentially during the unstable interval $\Delta_1<\Delta<\Delta_2$ whose time duration is inversely proportional to the ramping rate, $\dot{\Delta}$. The sub-dominant algebraic term $\dot{\Delta}^{\gamma}$ is perhaps less obvious and arises from the non-autonomous nature of the dynamics. The scaling depends delicately on the relative importance of external viscous damping, as measured by the dimensionless ratio $\Upsilon\dot{\Delta}^{-1/3}$; in dimensional variables with $\dot{(\cdot)}=\id/\id t$, the underdamped and overdamped cases correspond to $\eta \ll (m^2 k_s\dot{\delta}/l_0)^{1/3}$ and $\eta \gg  (m^2 k_s\dot{\delta}/l_0)^{1/3}$, respectively. 

In fact, our asymptotic analysis indicates that the value of the exponent $\gamma$ is entirely determined by (i) whether the dynamics are second order (underdamped,  $\gamma = 1$) or first order (overdamped,  $\gamma = 3/4$), and (ii) the cubic nonlinearity in Eq.~\eqref{eqn:normalform2} characteristic of a pitchfork bifurcation.  This observation suggests that the bridging behavior and associated scaling laws \eqref{eq:Phi_under}--\eqref{eq:Phi_over} may hold generically for systems undergoing sequential, symmetry-breaking bifurcations from a primary equilibrium branch, as was confirmed in the underdamped case for two continuum rod systems. Furthermore, our analysis also shows that nonlinear terms of $O(Y^2)$ remain negligible up until the system approaches the second pitchfork bifurcation~\cite{endnoteSM}, as seen by the fact that only the linear term enters Eqs.~\eqref{eqn:normalform1} and \eqref{eqn:betweenpitchforks}. We therefore expect that the scaling laws do not depend on whether the first pitchfork bifurcation is supercritical or subcritical, and that they also apply when the primary branch first loses stability at a transcritical rather than pitchfork bifurcation. More broadly, our results show that functionality can be encoded not only in stable equilibria and their bifurcations, but also in the finite-rate traversal of unstable segments, offering a route to rate-programmable mode selection in deployable structures, soft robots, and mechanical metamaterials.

\bibliography{references}

%TC:ignore
% \onecolumngrid
% \setcounter{equation}{0}
% \renewcommand{\theequation}{A\arabic{equation}}%
% \setcounter{figure}{0}
% \renewcommand{\thefigure}{A\arabic{figure}}%
% \renewcommand{\figurename}{\EDF}%
% \setcounter{tocdepth}{2}
%\tableofcontents
% \newpage

\widetext
\clearpage

%%%%%%%%%% Prefix a "S" to all equations, figures, refs and reset the counter %%%%%%%%%%
\setcounter{secnumdepth}{2}
\setcounter{equation}{0}
\setcounter{figure}{0}
\setcounter{table}{0}
\setcounter{page}{1}
\makeatletter
\renewcommand{\theequation}{S\arabic{equation}}
\renewcommand{\thefigure}{S\arabic{figure}}
\renewcommand{\bibnumfmt}[1]{[S#1]}
\renewcommand{\thesection}{S\arabic{section}}

\newcommand{\WH}[1]{{\emph{\color{magenta}{[#1 ]}}}}

 \begin{center}
\textbf{\large Rate-Enabled Access to Restabilized States through Sequential Bifurcations}\\
\vspace{8pt}
\centerline{\bf \large -- Supplemental Material -- }
\vspace{8pt}
\centerline{\large Weicheng Huang, Michael Gomez, Mingchao Liu}

\end{center}

%%%%%%%%%% Prefix a "S" to all equations, figures, tables and reset the counter %%%%%%%%%%

\vspace{0.5cm}

This Supplemental Material provides further details on the theoretical analyses and numerical methods referred to in the main text. We begin in \S\ref{sec:SM_truss} by presenting the von Mises truss model, including its theoretical formulation, non-dimensionalization, equilibrium solutions, and numerical integration when the end-shortening is ramped linearly in time. In \S\ref{sec:SM_truss_asymp}, we perform a detailed asymptotic analysis of the dynamics in the limit of a small ramping rate, considering the underdamped and overdamped limits separately. The discrete elastic rod (DER) method used to simulate the beam and ribbon systems is described in \S\ref{sec:SM_simulation}. Finally, in \S\ref{sec:SM_numresults}, we present additional dynamic results obtained using the DER method.

\section{von Mises truss model}
\label{sec:SM_truss}

\subsection{Theoretical formulation}
The von Mises truss is shown in Fig.~\ref{fig:model}(a) of the main text. As in the main text, the linear springs have natural length $l_0$, constant stiffness $k_s$, and initial inclination (imperfection) angle $\Phi\geq0$. The torsional springs at the pinned ends have constant stiffness $k_t$, and the vertical position of the central point mass $m$ at time $t$ is $y(t)$. We measure $y$ from the horizontal line joining the pin-jointed ends, so that the undeformed state corresponds to $y=l_0\sin\Phi$. The end-shortening is applied symmetrically by displacing each pin-joined end inwards by a distance $\delta(t)\geq0$. The half-width $w$ of the truss base is then
\begin{equation}
    w(\delta)=l_0\cos\Phi-\delta. \label{eqn:SM_wdef}
\end{equation}
The symmetric loading means that the mass does not move horizontally; the kinematics are entirely described by $y(t)$.

The total elastic energy of the truss, comprising the energy stored in the linear and torsional springs, is
\begin{equation}
    u(\delta,y)= k_s \left[ \sqrt{w(\delta)^2+y^2} - l_0 \right]^2 + k_t \left\{\tan^{-1}\left[\frac{y} {w(\delta)}\right] - \Phi\right\}^2.
    \label{eqn:SM_energydim}
\end{equation}
Incorporating viscous damping with constant coefficient $\eta$, the equation of motion of the point mass is
\begin{equation}
    m\dd{y}{t}+\eta\d{y}{t}=f(\delta,y), \label{eqn:SM_odedim}
\end{equation}
where $f$ is the net force exerted on the mass by the springs, given by the gradient of the elastic energy in Eq.~\eqref{eqn:SM_energydim}:
\begin{equation}
    f(\delta,y) = -\pd{u}{y} = 2k_sy\left[\frac{l_0}{\sqrt{w(\delta)^2+y^2}}-1\right] -\frac{2k_t w(\delta)}{w(\delta)^2+y^2}\left\{\tan^{-1}\left[\frac{y}{w(\delta)}\right]-\Phi\right\}.\label{eqn:SM_forcedim}
\end{equation}
The system is closed by appropriate initial conditions, discussed in \S\ref{sec:SM_truss_dynamics} below.

\subsubsection{Non-dimensionalization} Next, we rescale all variables and make the problem dimensionless. It is natural to scale lengths by the undeformed length $l_0$ of the linear springs, time by the inertial timescale $t^*=\sqrt{m/k_s}$, and force by the typical spring force, $\sim k_s l_0$. Denoting dimensionless quantities using
uppercase variables, we therefore introduce
\begin{equation}
t=t^*T, \qquad (w,y,\delta)=l_0(W,Y,\Delta), \qquad u = k_sl_0^2\,\mathcal{U}, \qquad f = k_s l_0 F. \label{eqn:SM_nondim}
\end{equation}

With these rescalings, we obtain the dimensionless elastic energy reported in the main text:
\begin{equation}
    \mathcal{U}(\Delta,Y)= \left[\sqrt{W(\Delta)^2+Y^2} - 1 \right]^2 + \Lambda \left\{\tan^{-1}\left[\frac{Y} {W(\Delta)}\right] - \Phi\right\}^2,
    \label{eqn:SM_energy}
\end{equation}
where
\begin{equation}
    W(\Delta)=\cos\Phi-\Delta, \qquad \Lambda=\frac{k_t}{l_0^2k_s}. \label{eqn:SM_Wlambdadef}
\end{equation}
The equation of motion \eqref{eqn:SM_odedim} in dimensionless variables is
\begin{equation}
    \dd{Y}{T}+\Upsilon\d{Y}{T}=F(\Delta,Y), \label{eqn:SM_ode}
\end{equation}
where $\Upsilon=\eta/\sqrt{m k_s}$ and the dimensionless elastic force is
\begin{equation}
    F(\Delta,Y)\equiv-\pd{\mathcal{U}}{Y} = 2Y\left[\frac{1}{\sqrt{W(\Delta)^2+Y^2}}-1\right] -\frac{2\Lambda W(\Delta)}{W(\Delta)^2+Y^2}\left\{\tan^{-1}\left[\frac{Y}{W(\Delta)}\right]-\Phi\right\}.\label{eqn:SM_force}
\end{equation}
In general, we solve Eq.~\eqref{eqn:SM_ode} (with relevant initial conditions) for a specified end-shortening $\Delta(T)\geq0$, keeping the other dimensionless parameters ($\Lambda$, $\Phi$ and $\Upsilon$) fixed. We note that the truss is fully compressed when the half-width $W(\Delta)=0$, corresponding to $\Delta=\cos\Phi$.

The parameter $\Lambda$ defined in Eq.~\eqref{eqn:SM_Wlambdadef} is a key dimensionless parameter in the system. Being the ratio of the torsional and linear spring stiffnesses, $\Lambda$ is similar to dimensionless parameters measuring the ratio of bending to stretching energies in various other elastic systems, such as pre-buckled arches~\cite{brinkmeyer2013,gomez2017critical,gomez2018} and spherical shells \cite{brodland1987,brinkmeyer2012,knoche2014,taffetani2018}. For these systems, it has been shown that the parameter governs the multistability of equilibrium states and the onset of elastic instabilities such as buckling or snap-through. We will show that $\Lambda$ plays a similar role here for the truss.

\subsection{Equilibrium solutions and linear stability}
\label{sec:SM_truss_eqm}

We now consider the equilibrium states and their linear stability as the end-shortening $\Delta$ is quasi-statically varied. Neglecting time derivatives in Eq.~\eqref{eqn:SM_ode}, equilibrium solutions satisfy
\begin{equation}
    0 = F(\Delta,Y). \label{eqn:SM_eqm}
\end{equation}
Due to the non-linear terms in the expression \eqref{eqn:SM_force} for $F(\Delta,Y)$, it is generally not possible to solve Eq.~\eqref{eqn:SM_eqm} analytically to determine $Y=Y(\Delta)$, even when the imperfection angle $\Phi$ is zero. Numerically, we can readily generate branches of equilibrium solutions by plotting contours of $F(\Delta,Y)=0$ on the $(\Delta,Y)$-plane; this is achieved in \textsc{mathematica} using the routine \texttt{ContourPlot}. These equilibrium branches are plotted in Figs.~\ref{fig:SM_eqm_varyLambda}--\ref{fig:SM_eqm_varyPhi} discussed below.

\subsubsection{Perfect case: $\Phi=0$}
\begin{figure}
\centering
\includegraphics[width=0.9\linewidth]{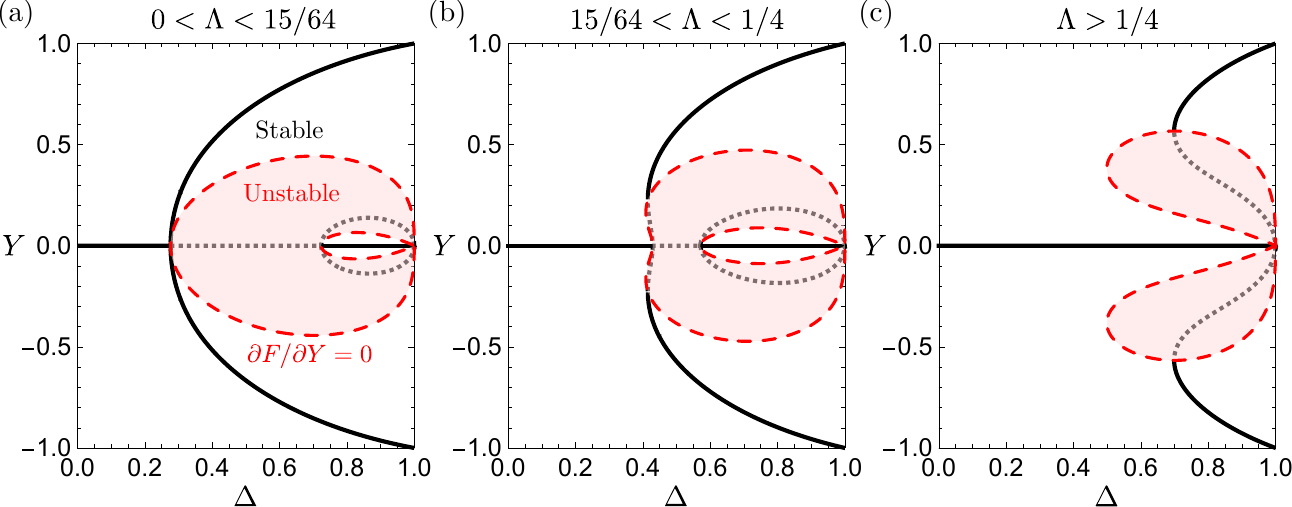}
\caption{Bifurcation diagrams of equilibrium solutions of the truss for zero imperfection angle ($\Phi=0$) and different values of the dimensionless parameter $\Lambda$ (defined in Eq.~\ref{eqn:SM_Wlambdadef}): (a) $\Lambda=0.2$, (b) $\Lambda=0.245$, and (c) $\Lambda=0.4$. These values are representative of the parameter ranges given above the panels, as discussed below Eq.~\eqref{eqn:SM_defCiDi}. In each panel, the light red region (bounded by the marginal stability curve $\partial F/\partial Y|_{\Phi=0}=0$) corresponds to where the second variation $-\partial F/\partial Y|_{\Phi=0}=\partial^2 \mathcal{U}/\partial Y^2|_{\Phi=0}<0$: equilibrium solutions inside/outside this region are linearly unstable/stable (indicated by dotted/solid curves), respectively.}
\label{fig:SM_eqm_varyLambda}
\end{figure}

We first analyse the `perfect' case in which the imperfection angle $\Phi$ is zero. In Fig.~\ref{fig:SM_eqm_varyLambda}, we plot equilibrium branches on the $(\Delta,Y)$-plane as $\Delta$ varies over the physical range $0\leq\Delta<1$, where $\Delta=0$ corresponds to the undeformed configuration and $\Delta=1$ corresponds to complete compression (the truss base has zero width). Curves are shown for three different values of $\Lambda$: $\Lambda=0.2$ (Fig.~\ref{fig:SM_eqm_varyLambda}a), $\Lambda=0.245$ (Fig.~\ref{fig:SM_eqm_varyLambda}b), and $\Lambda=0.4$ (Fig.~\ref{fig:SM_eqm_varyLambda}c). In addition, in each panel we superpose the region where $\partial F/\partial Y|_{\Phi=0}>0$ (highlighted light red); recalling that $F=-\partial \mathcal{U}/\partial Y$ (Eq.~\ref{eqn:SM_force}), this region corresponds to where $\partial^2 \mathcal{U}/\partial Y^2|_{\Phi=0} <0$, i.e., where the second variation of the total energy is negative. Thus, equilibrium branches within the region correspond to local energy maxima and are linearly unstable (indicated by dotted curves), while equilibrium branches outside the region are linearly stable (solid curves). The boundary of the region (dashed red curve) corresponds to marginal stability where $\partial F/\partial Y|_{\Phi=0}=0$. 

Figs.~\ref{fig:SM_eqm_varyLambda}(a)--(c) reveal how the bifurcation behavior of the system depends on $\Lambda$. Each set of curves is symmetric as $Y \to -Y$, as required by Eq.~\eqref{eqn:SM_energy} when $\Phi = 0$. We see that the straight, unbuckled state $Y = 0$ is an equilibrium solution for any $\Delta$, as confirmed by setting $\Phi  = 0$ and $Y=0$ in Eq.~\eqref{eqn:SM_force}. We refer to $Y=0$ as the `primary' equilibrium branch. For the case $\Lambda=0.4$ (Fig.~\ref{fig:SM_eqm_varyLambda}c), this solution remains linearly stable up until complete compression at $\Delta=1$; while buckled solutions with non-zero $Y$ exist for $\Delta\gtrsim0.7$, these remain disconnected from the primary branch for $\Delta<1$. Figs.~\ref{fig:SM_eqm_varyLambda}(a)--(b) show qualitatively different behavior for smaller $\Lambda$, in which the $Y=0$ solution undergoes two pitchfork bifurcations. In particular, when $\Lambda=0.2$ (Fig.~\ref{fig:SM_eqm_varyLambda}a), the first pitchfork bifurcation is supercritical: as $\Delta$ increases, the primary branch becomes linearly unstable at the point where a pair of stable buckled solutions emerge. When $\Lambda$ is increased slightly to $\Lambda=0.245$ (Fig.~\ref{fig:SM_eqm_varyLambda}b), this pitchfork bifurcation is instead subcritical: unstable branches of buckled solutions emerge to the left (i.e., $\Delta\leq\Delta_1$), which bend back round to the right after reaching a vertical fold point (saddle-node bifurcation) and becoming linearly stable. For both  $\Lambda=0.2$ and $\Lambda=0.245$, the second pitchfork bifurcation is evidently subcritical: as $\Delta$ increases, the primary branch becomes linearly stable again at the point where a pair of unstable buckled branches emerge.

To determine when these different bifurcations occur, we note that the primary equilibrium branch undergoes local bifurcations when the line $Y=0$ intersects the marginal stability curve $\partial F/\partial Y|_{\Phi=0}=0$. From Eq.~\eqref{eqn:SM_force}, we calculate
\begin{equation}
    \pd{F}{Y}(\Delta,0)\bigg\lvert_{\Phi=0} = -\frac{2\left(\Delta^2-\Delta+\Lambda\right)}{\left(1-\Delta\right)^2}. \label{eqn:SM_margstabzero}
\end{equation}
Solving for the roots of the numerator, we find that local bifurcations occur at $\Delta=\Delta_i$ ($i=1,2$) where
\begin{equation}
    \Delta_1 = \frac{1-\sqrt{1-4\Lambda}}{2}, \qquad \Delta_2 = \frac{1+\sqrt{1-4\Lambda}}{2}. \label{eqn:SM_defDeltai}
\end{equation}
These roots are real and satisfy $0<\Delta_1<1/2<\Delta_2<1$ provided $0<\Lambda<1/4$. If $\Lambda>1/4$, the roots are complex and so are not physical; this confirms the observation in Fig.~\ref{fig:SM_eqm_varyLambda}(c) that for $\Lambda=0.4$ the primary branch remains linearly stable without bifurcation up to $\Delta=1$. To determine the bifurcation type when $0<\Lambda<1/4$, we consider the expansion of $F$ about $\Delta=\Delta_i$ for $i=1,2$. Using Eq.~\eqref{eqn:SM_force}, we obtain the following expansions, formally valid for $|\Delta-\Delta_i|\ll 1$, $\Phi\ll1$ and $Y\ll1$: 
\begin{equation}
   F \sim 2\Delta_i\Phi-C_i(\Delta-\Delta_i)Y+D_iY^3, \qquad i=1,2, \label{eqn:SM_expandF} 
\end{equation}
where $C_i$ and $D_i$ ($i=1,2$) are constants that depend only on $\Lambda$:
\begin{align}
    C_1 = -\frac{8\sqrt{1-4\Lambda}}{\left(1+\sqrt{1-4\Lambda}\right)^2},  \quad D_1 = \frac{8\left(1-4\sqrt{1-4\Lambda}\right)}{3\left(1+\sqrt{1-4\Lambda}\right)^3}, \quad
    C_2 =  +\frac{8\sqrt{1-4\Lambda}}{\left(1-\sqrt{1-4\Lambda}\right)^2}, \quad  D_2 = \frac{8\left(1+4\sqrt{1-4\Lambda}\right)}{3\left(1-\sqrt{1-4\Lambda}\right)^3}.  \label{eqn:SM_defCiDi}
\end{align}
The expansions in Eq.~\eqref{eqn:SM_expandF} are the canonical form for a pitchfork bifurcation (up to numerical pre-factors) with imperfection parameter $\Phi$. From the expressions in Eq.~\eqref{eqn:SM_defCiDi}, we always have $C_{1}<0$, $C_{2}>0$ and $D_{2}>0$, while $D_{1}$ changes sign when $1-4\sqrt{1-4\Lambda}=0$, i.e., when $\Lambda=15/64\approx 0.234$. We deduce that, in the perfect case $\Phi=0$ with $0<\Lambda<1/4$,
\begin{itemize}
    \item $\Delta=\Delta_1\in(0,1/2)$ corresponds to a pitchfork bifurcation, in which the primary equilibrium branch $Y=0$ becomes linearly unstable as $\Delta$ increases. 
    \begin{itemize}
        \item When $0<\Lambda<15/64$, we have $D_1<0$ and the pitchfork bifurcation is supercritical: from Eq.~\eqref{eqn:SM_expandF}, (real) buckled equilibrium solutions exist for $\Delta>\Delta_1$. These buckled solutions are stable and are given by
        $Y \sim \pm \sqrt{C_1(\Delta-\Delta_1)/D_1}$ as $\Delta \searrow\Delta_1$.
        \item When $15/64<\Lambda<1/4$, we have $D_1>0$ and the pitchfork bifurcation is subcritical: (real)  buckled solutions exist for $\Delta<\Delta_1$. These buckled solutions are unstable and are given by $Y \sim \pm \sqrt{-C_1(\Delta_1-\Delta)/D_1}$ as $\Delta \nearrow\Delta_1$.
    \end{itemize}
    \item $\Delta=\Delta_2\in(1/2,1)$ always corresponds to a subcritical pitchfork bifurcation, in which the primary equilibrium branch $Y=0$ becomes linearly stable as $\Delta$ increases. From Eq.~\eqref{eqn:SM_expandF}, the pair of (unstable) buckled equilibrium solutions that bifurcate from $Y=0$ are given by $Y \sim \pm \sqrt{C_2(\Delta-\Delta_2)/D_2}$ as $\Delta \searrow\Delta_2$. 
\end{itemize}
Together, this analysis justifies our earlier observations and the parameter ranges reported above panels (a)--(c) in  Fig.~\ref{fig:SM_eqm_varyLambda}.

\subsubsection{Imperfect case: $\Phi>0$}
\begin{figure}
\centering
\includegraphics[width=0.65\linewidth]{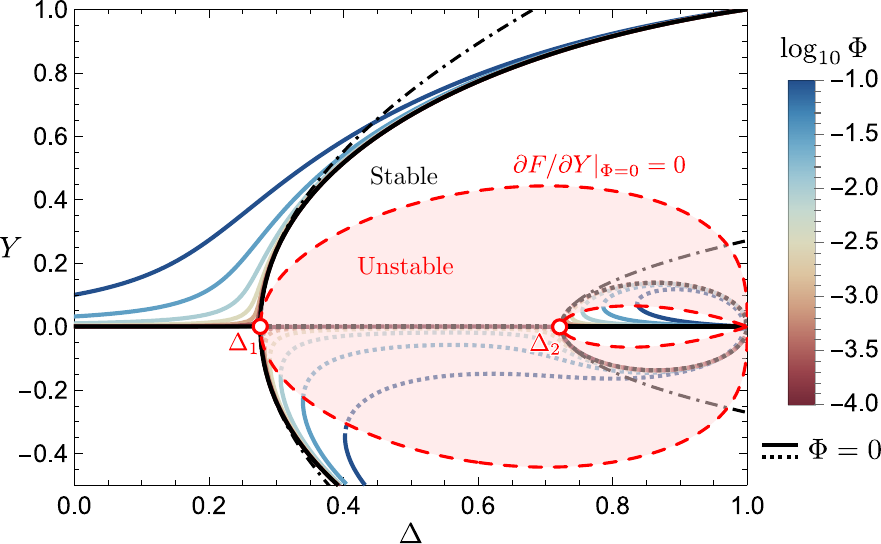}
\caption{Equilibrium solutions of the truss for different imperfection angles $\Phi>0$ (colored curves; see colorbar), as well as for the `perfect' case $\Phi=0$ (black curves). Solid/dotted curves indicate linearly stable/unstable solutions, respectively. The light red region corresponds to where $-\partial F/\partial Y|_{\Phi=0}=\partial^2 \mathcal{U}/\partial Y^2|_{\Phi=0}<0$, i.e., where equilibrium solutions for $\Phi=0$ are linearly unstable; this is also approximately the region where solutions for small, non-zero $\Phi$ are linearly unstable. Also shown are the curves $Y = \pm \sqrt{C_i(\Delta-\Delta_i)/D_i}$ for $i=1,2$ (dash-dotted black curves); as discussed below Eq.~\eqref{eqn:SM_defCiDi}, these are the expansions of the buckled branches near the pitchfork bifurcations at $\Delta=\Delta_i$ when $\Phi=0$. (Note that curves are plotted up to $\Delta=1$; for $\Phi>0$, there is a small interval around $\Delta=1$ where $\Delta>\cos\Phi$ and the dimensionless half-width $W(\Delta)=\cos\Phi-\Delta$ is negative, which is not physical). 
}
\label{fig:SM_eqm_varyPhi}
\end{figure}

We next consider the `imperfect' case in which the imperfection angle $\Phi > 0$. Equilibrium branches are plotted in Fig.~\ref{fig:SM_eqm_varyPhi} for several different imperfection angles $\Phi$ in the range $\Phi\in[10^{-4},10^{-1}]$ (solid/dotted colored curves); here we have fixed $\Lambda=0.2<15/64$, so that the first pitchfork bifurcation at $\Delta=\Delta_1$ is supercritical. For comparison, we have plotted the equilibrium branches for the perfect case $\Phi  = 0$ (solid/dotted black curves), together with corresponding expansions of the buckled branches near the pitchfork bifurcations (obtained using Eq.~\ref{eqn:SM_expandF}): $Y \sim \pm \sqrt{C_i(\Delta-\Delta_i)/D_i}$ as $\Delta \searrow\Delta_i$ for $i=1,2$ (dash-dotted black curves). We also show the associated region of instability (highlighted light red) where $\partial F/\partial Y|_{\Phi=0}>0$. While this does not correspond exactly to the region where equilibrium solutions for non-zero $\Phi$ are linearly unstable, it provides a good approximation for $\Phi\ll 1$.

Figure~\ref{fig:SM_eqm_varyPhi} shows the characteristic breaking of symmetry and unfolding of the pitchfork bifurcations as the imperfection size increases. In particular, near $\Delta=\Delta_1$, the perfect pitchfork shape becomes `smoothed' out for non-zero $\Phi$: the equilibrium solution with $Y > 0$ smoothly transitions from an unbuckled state where $Y\approx 0$ to a buckled state as $\Delta$ increases. The buckled branch with $Y<0$ now joins the unstable portion of the unbuckled branch at a fold point, with both branches disconnected from the branches with $Y > 0$. At the second pitchfork bifurcation, we observe similar behavior, though with the directions inverted: the stable unbuckled branch for $\Delta>\Delta_2$ connects to the unstable buckled branch with $Y > 0$ at a fold point, while the buckled branch with $Y < 0$ smoothly connects to the unstable portion of the unbuckled branch for $\Delta<\Delta_2$.

\subsubsection{Relevance for bridging behavior}
To observe the bridging behavior that is the focus of this manuscript, we require that the primary branch $Y=0$ undergoes successive local bifurcations as $\Delta$ increases quasi-statically, becoming linearly unstable before re-stabilizing at higher $\Delta$. This restricts the dimensionless parameter $\Lambda$ to the range $0<\Lambda<1/4$. In addition, because the first pitchfork bifurcation is subcritical only within a narrow parameter range ($0.234\approx15/64<\Lambda<1/4$), we focus on the case $0<\Lambda < 15/64$, for which the bifurcation is supercritical (as explained below Eq.~\ref{eqn:SM_defCiDi}, the second pitchfork bifurcation is always subcritical). The baseline value that we use here and in the main text is $\Lambda=0.2$. To show that our conclusions are robust to different value of $\Lambda$, in this Supplemental Material we also report results for $\Lambda=0.15$ and $\Lambda = 0.23$. In addition, for ramping dynamics, we focus on small imperfections $\Phi\ll1$. This means that the equilibrium curves are close to the corresponding perfect curves for $\Phi = 0$ (Fig.~\ref{fig:SM_eqm_varyPhi}); in particular, we can still identify an `unbuckled' solution characterized by $Y\approx 0$.

\subsection{Ramping dynamics}
\label{sec:SM_truss_dynamics}

Having characterized the equilibrium solutions and their linear stability in \S\ref{sec:SM_truss_eqm}, we turn to the dynamic behavior of the system when the end-shortening $\Delta$ is ramped in time. Here, and in the main text, we consider linear ramping from $\Delta =0$:
\begin{equation}
    \Delta(T)=\dot{\Delta}T, \qquad T\geq0, \label{eqn:SM_Deltafun}
\end{equation}
where $\dot{\Delta}>0$ is constant. We then solve the equation of motion \eqref{eqn:SM_ode} with this end-shortening $\Delta=\Delta(T)$. For initial conditions, we suppose that the system starts at rest in the natural configuration at $T = 0$:
\begin{equation}
    Y(0)=\sin\Phi, \quad \d{Y}{T}(0)=0. \label{eqn:SM_ICs}
\end{equation}

\subsubsection{Numerical procedure}
In general, it is not possible to solve Eq.~\eqref{eqn:SM_ode} analytically to determine $Y=Y(T)$. Instead, we numerically integrate Eq.~\eqref{eqn:SM_ode} with end-shortening \eqref{eqn:SM_Deltafun} and initial conditions \eqref{eqn:SM_ICs} in \textsc{matlab} using the solver \texttt{ode45} (error tolerances $\texttt{RelTol}=10^{-12}$ and $\texttt{AbsTol}=10^{-12}$, maximum step size $\texttt{MaxStep}=2\times10^{-5}/\dot{\Delta}$). The dimensionless constants that are input to the numerical solver are the ramping rate $\dot{\Delta}$, imperfection angle $\Phi$, torsional--linear spring stiffness ratio $\Lambda$, and dimensionless damping coefficient $\Upsilon$. Once the trajectory $Y(T)$ is determined, we typically plot $Y$ as a function of $\Delta$ so that curves for different $\dot{\Delta}$ can be compared with each other and the equilibrium solutions at each end-shortening. Trajectories for the undamped case $\Upsilon = 0$ obtained in this way are shown in Fig.~\ref{fig:trussunderdamped}(a) of the main text.

To generate mode-selection diagrams like that shown in Fig.~\ref{fig:trussunderdamped}(b) of the main text, we run a large number ($\geq2\times10^5$) of simulations across the $(\dot{\Delta},\Phi)$ parameter space; we use such a large number to accurately resolve the boundary separating bridging and non-bridging behavior. Specifically, for fixed $\Upsilon$ and $\Lambda$, we employ the following steps:
\begin{enumerate}
    \item We generate a uniform mesh in $\dot{\Delta}^{-1}$ and $\log\Phi$ (base $e$): $200$ equally-spaced values of $\log\Phi$ between $-35$ ($\Phi\approx 6.3\times10^{-16}$) and $0$ ($\Phi = 1$), and at least $1000$ equally-spaced values of $\dot{\Delta}^{-1}$. The precise range used for $\dot{\Delta}^{-1}$ depends on $\Lambda$ and $\Upsilon$; all simulated values lie in $0.05\leq\dot{\Delta}^{-1}\leq4000$.
    \item For each combination of $\dot{\Delta}$ and $\Phi$, we numerically integrate $Y(T)$ (as described above) from $T = 0$ up to $T=0.9/\dot{\Delta}$ (when $\Delta=0.9$) and output the corresponding displacement, $Y$. The value of $Y(\Delta=0.9)$ serves as a simple metric to determine whether bridging behavior has occurred; using $\Delta=0.9$ rather than $\Delta=1$ avoids integrating past the point when the truss half-width $W(\Delta)=\cos\Phi-\Delta$ becomes negative for all but the largest values of $\Phi$ (stopping at $\Delta=0.9$ ensures $W>0$ for $\Phi < \cos^{-1}0.9\approx0.45$).
    \item Once all simulations have completed, for each $\dot{\Delta}$ we determine upper and lower bounds for the threshold imperfection for bridging behavior, $\Phi_c$; for this purpose, bridging to the re-stabilized primary branch is deemed to occur provided $Y(\Delta=0.9)\leq0.2$.
    \item Finally, we run a set of simulations using the same values of $\dot{\Delta}$ as before, though now with $100$ equally-spaced values of $\log\Phi$ between the upper and lower bounds determined in step 3 above. For each $\dot{\Delta}$, we then approximate $\Phi_c$ using the average of the upper and lower bounds on this finer mesh.
\end{enumerate}
In this way, we are able to construct curves of $\Phi_c$ as a function of $\dot{\Delta}$ with high resolution (at least 1000 values of $\dot{\Delta}$) and high accuracy: the relative error in $\Phi_c$, approximated using the difference between the determined upper and lower bounds, is smaller than $10^{-3}$. We note that such high resolution and accuracy is needed to verify the different scaling laws that we predict in the underdamped and overdamped limits (Eqs.~\ref{eq:Phi_under} and \ref{eq:Phi_over} in the main text); further verification is presented below. 

\subsubsection{Further numerical results}
\begin{figure}
\centering
\includegraphics[width=0.95\linewidth]{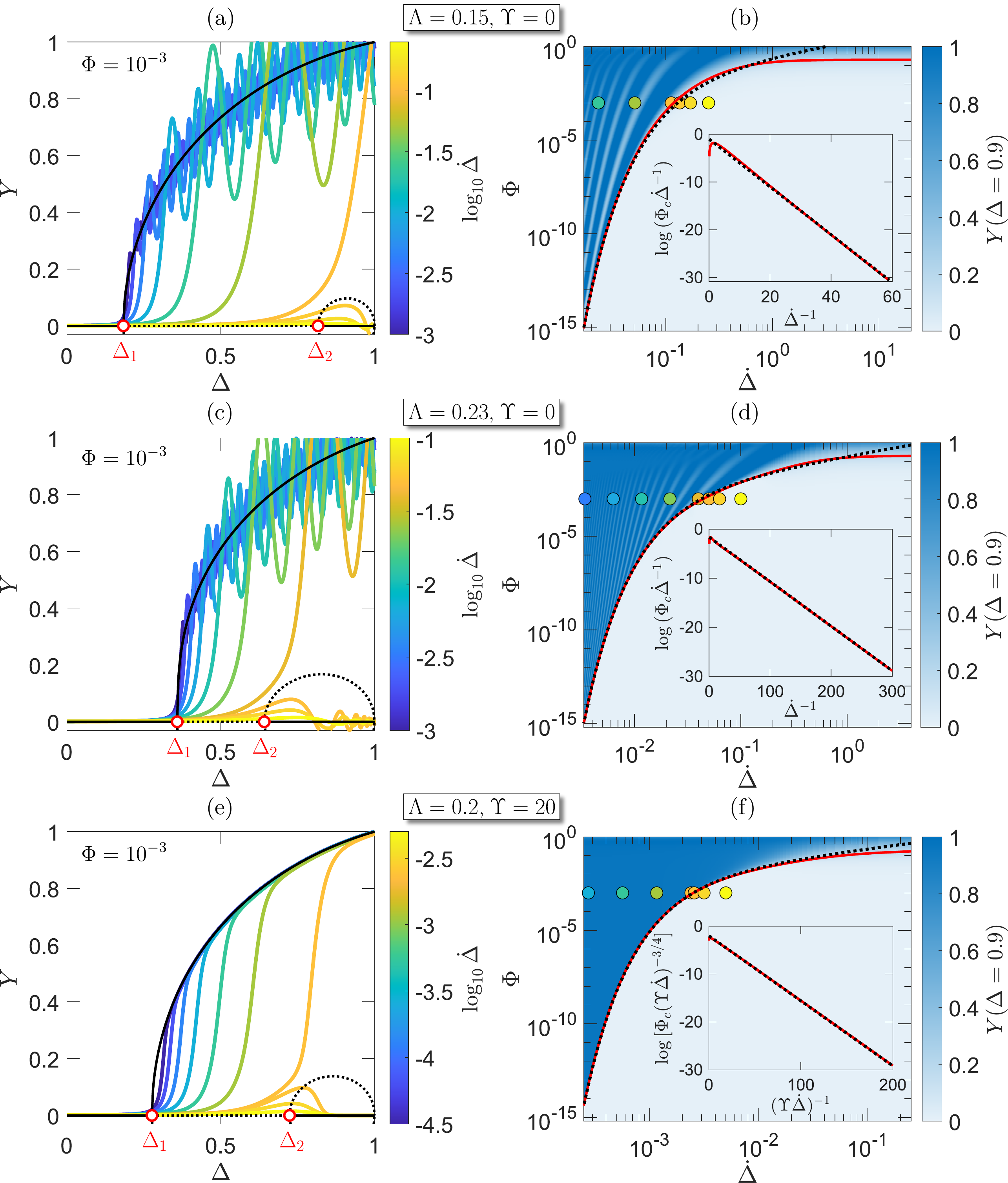}
\caption{Numerical results for undamped dynamics with $\Upsilon=0$ (top and middle rows) and overdamped dynamics with $\Upsilon=20$ (bottom row). Top row: (a) Trajectories for $\Upsilon=0$, $\Lambda=0.15$, $\Phi=10^{-3}$ and various ramping rates $\dot{\Delta}$ (colored curves; see colorbar). Also shown are the equilibrium solutions for $\Phi=0$ (solid/dotted black curves) and the location of the pitchfork bifurcations $\Delta=\Delta_i$ ($i=1,2$) (red circles). (b) Corresponding `heatmap' of $Y(\Delta=0.9)$ on the $(\dot{\Delta},\Phi)$-plane (see colorbar). Superimposed are the numerically-determined bridging threshold $\Phi_c(\dot{\Delta})$ (solid red curve) and the asymptotic prediction in Eq.~\eqref{eq:Phi_under} (black dotted curve); these curves are plotted in re-scaled form in the inset. The colored circles on the heatmap correspond to the parameter values used to plot the trajectories in panel (a). Middle row, (c)--(d): As in panels (a)--(b) but with $\Lambda=0.23$. Bottom row, (e)--(f): As in panels (a)--(b) but with $\Upsilon=20$ and $\Lambda=0.2$. In panel (f), the black dotted curve is the asymptotic prediction in Eq.~\eqref{eq:Phi_over}.}
\label{fig:SM_trussunderoverdamped}
\end{figure}

% \paragraph{Underdamped dynamics}
Figure~\ref{fig:trussunderdamped} of the main text presents numerical results for undamped dynamics ($\Upsilon=0$) with the baseline value $\Lambda = 0.2$. To verify that the behavior we observe is not specific to this value of $\Lambda$, we generate similar plots for two other values of $\Lambda$ in the range $0<\Lambda < 15/64$: $\Lambda = 0.15$ and $\Lambda=0.23$. These plots are shown in Fig.~\ref{fig:SM_trussunderoverdamped}(a)--(d) (top and middle rows). For each value of $\Lambda$, we observe excellent agreement between the numerically-determined boundary $\Phi_c(\dot{\Delta})$ (solid red curve) and the asymptotic prediction for $\dot{\Delta}\ll1$ given in Eq.~\eqref{eq:Phi_under} of the main text (black dotted curve). The insets in Fig.~\ref{fig:SM_trussunderoverdamped}(b),(d) confirm the scaling law in Eq.~\eqref{eq:Phi_under}, showing that each numerically-determined boundary obeys a straight line when $\log{(\Phi_c\dot{\Delta}^{-1})}$ is plotted against $\dot{\Delta}^{-1}$ on linear axes.

For $\Lambda = 0.15$ (Fig.~\ref{fig:SM_trussunderoverdamped}a--b), the pitchfork bifurcations are spaced more widely apart compared to the cases $\Lambda=0.2$ and $\Lambda = 0.23$: from Eq.~\eqref{eqn:SM_defDeltai}, $\Delta_2-\Delta_1=\sqrt{1-4\Lambda}$ increases as $\Lambda$ decreases. Comparing Fig.~\ref{fig:SM_trussunderoverdamped}(a)--(b) with Fig.~\ref{fig:trussunderdamped} of the main text, this increased spacing has the effect that, for a given ramping rate $\dot{\Delta}$, the bridging threshold $\Phi_c(\dot{\Delta})$ is much smaller. Similarly, for $\Lambda = 0.23$ (Fig.~\ref{fig:SM_trussunderoverdamped}c--d), the pitchfork bifurcations are spaced more closely together and $\Phi_c(\dot{\Delta})$ is much larger. This behavior is to be expected: the more widely spaced the bifurcations are, the longer the system has to grow in amplitude and velocity between them (for fixed $\dot{\Delta}$), so that the imperfection $\Phi$ must be smaller to ensure that $Y$ remains near zero for bridging to occur.

% \paragraph{Overdamped dynamics}
Similar plots for overdamped dynamics are shown in Fig.~\ref{fig:SM_trussunderoverdamped}(e)--(f) (bottom row); here we have taken $\Upsilon = 20$ together with the baseline value $\Lambda=0.2$. Compared with the undamped trajectories, the trajectories in Fig.~\ref{fig:SM_trussunderoverdamped}(e) exhibit a distinct lack of oscillations characteristic of overdamped dynamics. For fixed $\Phi$, we observe a clear threshold ramping rate above which bridging occurs. Figure~\ref{fig:SM_trussunderoverdamped}(f) presents the corresponding diagram of $Y(\Delta=0.9)$, showing that the numerically-determined boundary $\Phi_c(\dot{\Delta})$ and the asymptotic prediction for $\Upsilon\dot{\Delta}\ll1$ (Eq.~\ref{eq:Phi_over} in the main text) lie closely on top of each other. In particular, the inset shows that the numerical boundary follows a straight line when $\log{[\Phi_c(\Upsilon\dot{\Delta})^{-3/4}]}$ is plotted as a function of $(\Upsilon\dot{\Delta})^{-1}$ on linear axes, confirming the predicted scaling law (Eq.~\ref{eq:Phi_over}) in the overdamped limit. Compared with the corresponding undamped results, we observe minimal variation of $Y(\Delta=0.9)$ away from the bridging boundary due to the absence of oscillations in the trajectories.

\subsubsection{Further verification of scaling laws for the bridging threshold} The asymptotic analysis in \S\ref{sec:SM_truss_asymp} predicts that, in the underdamped ($\Upsilon\ll\dot{\Delta}^{1/3}\ll1$) and overdamped ($\dot{\Delta}^{1/3}\ll\Upsilon\ll\dot{\Delta}^{-1}$) limits, the critical imperfection $\Phi_c(\dot{\Delta})$ for bridging obeys a scaling law of the form
\begin{equation}
    \Phi_c = A\dot{\Delta}^{\gamma}\exp\left(-\frac{B}{\dot{\Delta}}\right),
    \label{eq:SM_Phi_scaling_general}
\end{equation}
where the exponent $\gamma=1$ (underdamped dynamics) or $\gamma=3/4$ (overdamped dynamics), and $A$ and $B$ are constants that depend only on $\Lambda$ and $\Upsilon$. This scaling law, and the predicted values of $A$ and $B$, are verified above and in the main text through excellent agreement with the numerically-determined values of $\Phi_c(\dot{\Delta})$. However, this agreement is relatively insensitive to the precise value of the exponent $\gamma$, as we now explain. As $\dot{\Delta}$ decreases to zero, the $\exp{(-B/\dot{\Delta})}$ term in Eq.~\eqref{eq:SM_Phi_scaling_general} decreases exponentially fast while $\dot{\Delta}^{\gamma}$ decreases only algebraically. This means that we can only use moderately small values of $\dot{\Delta}$ in our numerics, since $\Phi_c$ very quickly becomes on the order of machine precision. Over a limited range of $\dot{\Delta}$, the exponential term tends to dominate the decay behavior compared to the algebraic term. More specifically, taking the natural logarithm of Eq.~\eqref{eq:SM_Phi_scaling_general} gives
\begin{equation}
    \log\Phi_c = \log A+\gamma\log\dot{\Delta}-\frac{B}{\dot{\Delta}},
\end{equation}
which, over a limited range of $\dot{\Delta}$, is approximately $\log\Phi_c \approx \mathrm{constant}-B/\dot{\Delta}$. 

\begin{figure}
\centering
\includegraphics[width=0.67\linewidth]{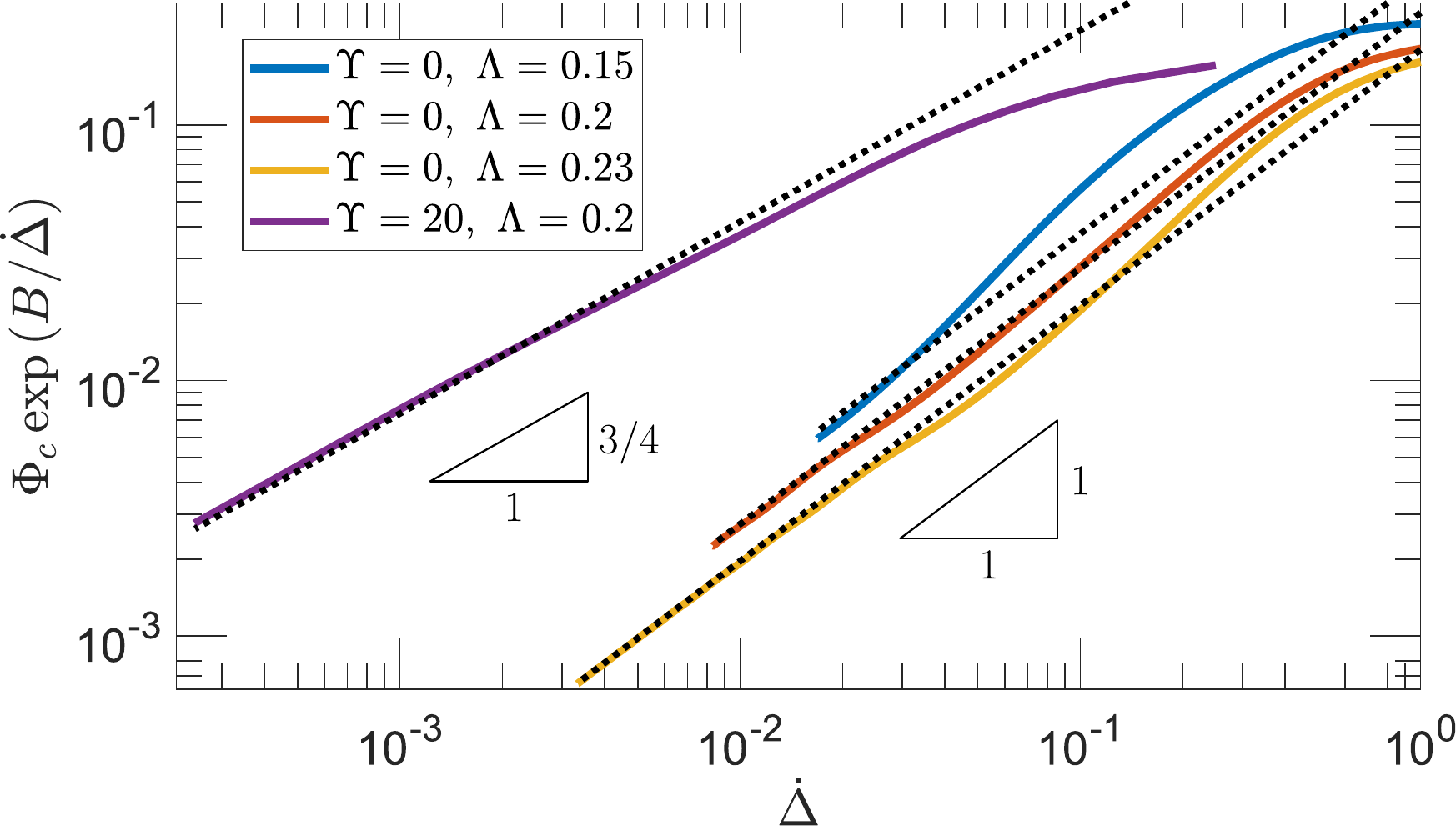}
\caption{Scaling analysis of the threshold imperfection angle for bridging. We plot $\Phi_c\exp{(B/\dot{\Delta})}$ as a function of $\dot{\Delta}$, using the numerically determined value of $\Phi_c(\dot{\Delta})$ and the theoretical value of the constant $B$ from \S\ref{sec:SM_truss_asymp} (colored curves; see legend). Also shown are the corresponding asymptotic predictions (black dotted lines) based on the scaling law \eqref{eq:SM_Phi_scaling_general}: these are $A\dot{\Delta}^{\gamma}=A^{\mathrm{UD}}\dot{\Delta}$ for underdamped dynamics and $A\dot{\Delta}^{\gamma}=A^{\mathrm{OD}}(\Upsilon\dot{\Delta})^{3/4}$ for overdamped dynamics, where $A^{\mathrm{UD}}$ and $A^{\mathrm{OD}}$ are defined in Eqs.~\eqref{eqn:SM_AB_UD} and \eqref{eqn:SM_AB_OD}, respectively.}
\label{fig:SM_comparescaling}
\end{figure}

To verify that the sub-exponential term is of the form $A\dot{\Delta}^\gamma$ with $\gamma = 1$ or $3/4$, we note from Eq.~\eqref{eq:SM_Phi_scaling_general} that 
$\Phi_c\exp{(B/\dot{\Delta})}=A\dot{\Delta}^{\gamma}$; thus, plotting $\Phi_c\exp{(B/\dot{\Delta})}$ as a function of $\dot{\Delta}$ on log-log axes should yield a straight line with slope $\gamma$. These plots are shown in Fig.~\ref{fig:SM_comparescaling}, using the numerically-determined values of $\Phi_c(\dot{\Delta})$ for all four sets of parameter values used in Fig.~\ref{fig:SM_trussunderoverdamped} and Fig.~\ref{fig:trussunderdamped} of the main text. In each case, we use the predicted value of the constant $B$ from the asymptotic analysis in \S\ref{sec:SM_truss_asymp}, namely $B=B^{\mathrm{UD}}$ (Eq.~\ref{eqn:SM_AB_UD}) for underdamped dynamics and $B=B^{\mathrm{OD}}/\Upsilon$ (Eq.~\ref{eqn:SM_AB_OD}) for overdamped dynamics, to evaluate $\Phi_c\exp{(B/\dot{\Delta})}$. Figure~\ref{fig:SM_comparescaling} confirms that the expected scalings are obeyed for sufficiently small $\dot{\Delta}$, with excellent agreement between the numerical results and the theoretical predictions for $A\dot{\Delta}^{\gamma}$. To be more quantitative, for the undamped data sets ($\Upsilon = 0$), the best-fit line over the 200 smallest values of $\dot{\Delta}$ yields values of $\gamma \approx 1.0040$ ($\Lambda = 0.15$),  $\gamma \approx 0.9760$ ($\Lambda = 0.2$) and $\gamma \approx 0.9964$ ($\Lambda = 0.23$), in excellent agreement with the predicted value $\gamma=1$. For the overdamped data ($\Upsilon = 20$, $\Lambda=0.2$), for which the theoretical prediction is $\gamma=3/4$, the corresponding best-fit line yields $\gamma\approx 0.7355$.

\section{Asymptotic analysis of ramping dynamics}
\label{sec:SM_truss_asymp}

In this section, we perform an asymptotic analysis of the dynamics of the von Mises truss in the limit of a small ramping rate. In the underdamped limit, for which the damping term in the equation of motion \eqref{eqn:SM_ode} is negligible, `small ramping rate' simply means $\dot{\Delta}\ll1$. In the overdamped limit, for which the inertia term in Eq.~\eqref{eqn:SM_ode} is instead negligible, the timescale over which the system evolves is no longer the inertial timescale $t^*=\sqrt{m/k_s}$ used in the non-dimensionalization \eqref{eqn:SM_nondim}, but rather the damping timescale $[t]=\eta/k_s$. In dimensionless variables, with $\dot{\Delta}$ denoting $\id\Delta/\id T$ as before, the relevant ramping rate is then $([t]/t^*)\dot{\Delta}=\Upsilon\dot{\Delta}$, so that `small ramping rate' corresponds to $\Upsilon\dot{\Delta}\ll1$.

We fix $\Lambda$, $\dot{\Delta}$ and $\Upsilon$ and calculate the critical imperfection angle, $\Phi_c$, that separates bridging and non-bridging behaviors. Unless otherwise stated, the relevant asymptotic limit that we consider is $\dot{\Delta}\to 0$ for underdamped dynamics, and $\Upsilon\dot{\Delta}\to 0$ for overdamped dynamics. In this asymptotic limit, we use `big $O$', `little $o$' and asymptotic equivalence ($\sim$) notations in the usual way: for functions $f$ and $g$, $f=O(g)$ means $|f/g|\leq C$ for some constant $C>0$, $f = o(g)$ means $f/g\to 0$, and $f\sim g$ means $f/g\to 1$. We make the key assumption that $\Phi_c$ is \textit{exponentially small}: $\Phi_c=o(\dot{\Delta}^n)$ for all $n$ (underdamped dynamics) or $\Phi_c=o[(\Upsilon\dot{\Delta})^n]$ for all $n$ (overdamped dynamics). We also suppose that $\Phi$ is near $\Phi_c$ so that $\Phi$ is also exponentially small. This assumption allows us to estimate the size of various terms involving $\Phi$ in the equations, and can be verified \textit{a posteriori} once $\Phi_c$ is determined. We focus on the case $0<\Lambda<1/4$, in which pitchfork bifurcations occur at $\Delta=\Delta_i$ ($i=1,2$) with $0<\Delta_1<1/2<\Delta_2<1$ (\S\ref{sec:SM_truss_eqm}). 

The numerical trajectories in Fig.~\ref{fig:SM_trussunderoverdamped} indicate that bridging behavior generally requires that $Y\ll1$ until $\Delta$ passes the second pitchfork bifurcation at $\Delta=\Delta_2$. We therefore use the expansion of the dimensionless elastic force $F$ for small imperfection angle $\Phi$ and displacement $Y$. Using Eq.~\eqref{eqn:SM_force}, we obtain
\begin{align}
F(\Delta,Y) =
\frac{2\Lambda\Phi}{1-\Delta}+Q(\Delta)Y-R(\Delta)Y^3 + O\left(\Phi^2,\Phi Y^2,Y^5\right), \nonumber \\
\mathrm{where} \qquad Q(\Delta) =
\frac{2\left(\Delta-\Delta^2-\Lambda\right)}{(1-\Delta)^2},\quad
R(\Delta) =
\frac{3-3\Delta-8\Lambda}{3(1-\Delta)^4},
\label{eq:SM_force_expansion}
\end{align}
as reported in Eq.~\eqref{eq:force_expansion} in the main text. We note that $Q=\partial F/\partial Y|_{Y=0}$ can be interpreted as the (negative) stiffness of the system around the primary branch, $Y=0$. The pitchfork bifurcations $\Delta=\Delta_i$ ($i=1,2$) are precisely the roots of $Q(\Delta)$; recall Eqs.~\eqref{eqn:SM_margstabzero}--\eqref{eqn:SM_defDeltai} in \S\ref{sec:SM_truss_eqm}. In particular,  $Q(\Delta) < 0$ for $0\leq\Delta<\Delta_1$ or $\Delta_2<\Delta<1$, and $Q(\Delta) > 0$ for $\Delta_1<\Delta<\Delta_2$. For later reference, we also give the expansions of $Q(\Delta)$ and $R(\Delta)$ about $\Delta=\Delta_i$ here:
\begin{equation}
    Q(\Delta) = -C_i(\Delta-\Delta_i)+O\left(\Delta-\Delta_i\right)^2, \quad R(\Delta) = -D_i+O\left(\Delta-\Delta_i\right) \quad \mathrm{as} \quad \Delta\to\Delta_i \qquad (i=1,2), \label{eqn:SM_expandQR}
\end{equation}
where the constants $C_i$ and $D_i$ are defined in Eq.~\eqref{eqn:SM_defCiDi}.

In what follows, it is convenient to re-formulate the equation of motion \eqref{eqn:SM_ode} so that the dimensionless end-shortening $\Delta$, rather than time $T$, is the independent variable. The chain rule with $\Delta=\dot{\Delta}T$ (Eq.~\ref{eqn:SM_Deltafun}) gives
\begin{equation*}
    \d{}{T}=\dot{\Delta}\d{}{\Delta}, \qquad \dd{}{T}=\dot{\Delta}^2\dd{}{\Delta}.
\end{equation*}
Substituting the force expansion \eqref{eq:SM_force_expansion} into Eq.~\eqref{eqn:SM_ode}, and applying the chain rule above, we obtain
\begin{equation}
    \dot{\Delta}^2\dd{Y}{\Delta}+\Upsilon\dot{\Delta}\d{Y}{\Delta}=\frac{2\Lambda\Phi}{1-\Delta}+Q(\Delta)Y-R(\Delta)Y^3 + O\left(\Phi^2,\Phi Y^2,Y^5\right).\label{eqn:SM_rampode_expandF}
\end{equation}
With $\Phi\ll1$, the initial conditions \eqref{eqn:SM_ICs} in terms of $Y(\Delta)$ become
\begin{equation}
    Y(0)\sim\Phi, \quad \dot{\Delta}\d{Y}{\Delta}(0)=0. \label{eqn:SM_ICs_expand}
\end{equation}

We will show that the expanded equation \eqref{eqn:SM_rampode_expandF} is sufficient to asymptotically solve for the dynamics as $\Delta$ varies: the neglected terms of $O\left(\Phi^2,\Phi Y^2,Y^5\right)$ remain uniformly small compared to retained terms.  The cases of underdamped and overdamped dynamics are analysed separately in the subsections below. In each case, we show that the trajectory $Y(\Delta)$ evolves through a series of five asymptotic regions as $\Delta$ increases, featuring different dominant balances between terms in Eq.~\eqref{eqn:SM_rampode_expandF}. In each region, we solve for the leading order dynamics using matching conditions from the previous region (i.e., smaller $\Delta$). The bridging threshold can be determined by analysing the solution as it leaves the vicinity of the second pitchfork bifurcation at $\Delta=\Delta_2$.

\subsection{Underdamped limit: $\Upsilon\ll\dot{\Delta}^{1/3}\ll1$}
\label{sec:SM_truss_asymp_UD}

\begin{figure}
\centering
\includegraphics[width=0.575\linewidth]{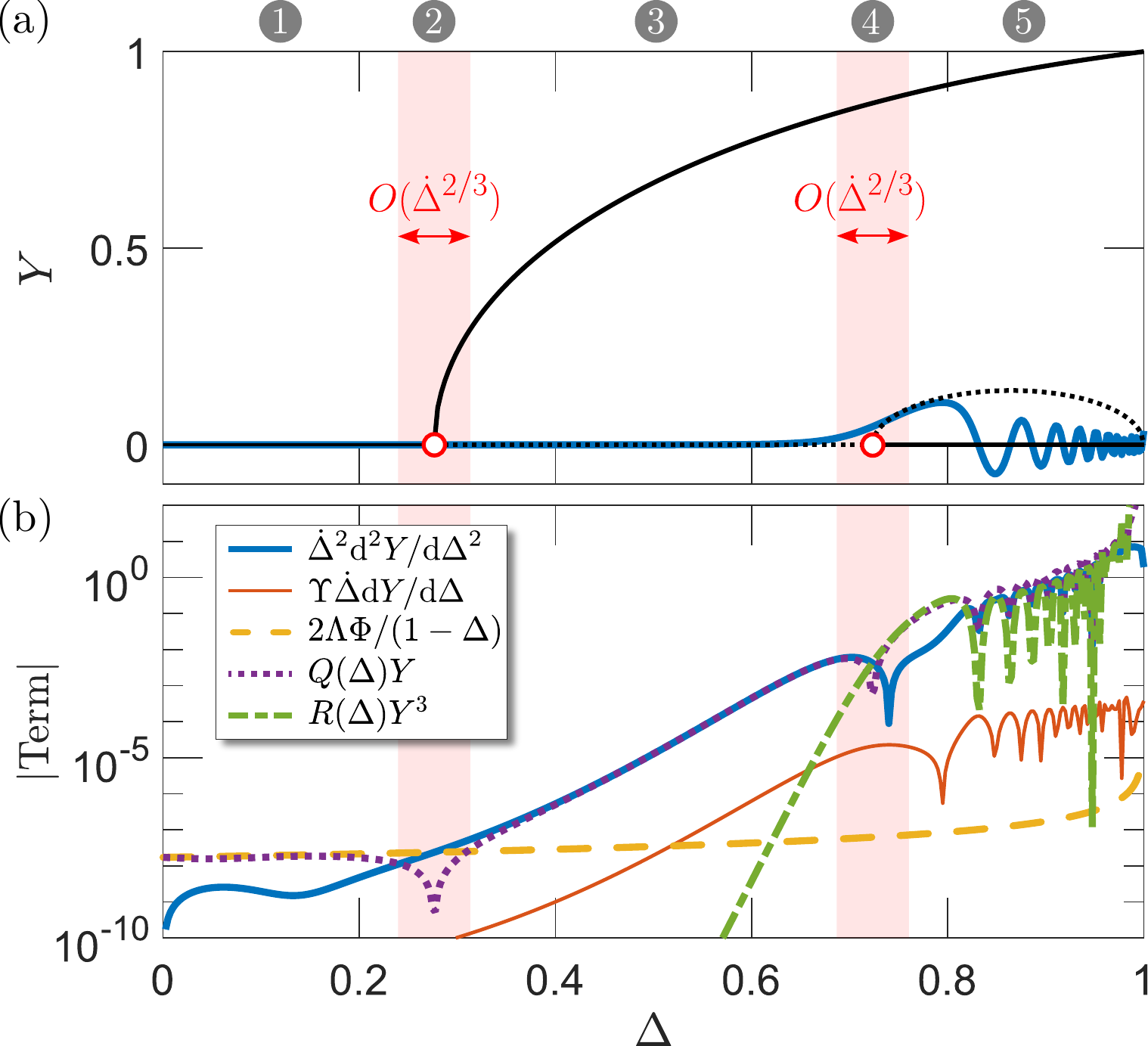}
\caption{Solution structure for small ramping rate $\dot{\Delta} \ll 1$ (underdamped dynamics); the horizontal axis in panel (b) applies to both panels. (a) Typical numerical trajectory just below the bridging threshold (blue curve); here $\Lambda=0.2$, $\Upsilon=10^{-3}$, $\dot{\Delta}=0.02$ and $\Phi=4.3\times10^{-8}$ ($\Phi_c\approx4.3470\times10^{-8}$). Also shown are the equilibrium solutions for $\Phi=0$ (solid/dotted black curves) and the location of the pitchfork bifurcations $\Delta=\Delta_i$ ($i=1,2$) (red circles). (b) Corresponding absolute values of the individual terms in Eq.~\eqref{eqn:SM_rampode_expandF} (colored curves; see legend). The interior layers of width $O(\dot{\Delta}^{2/3})$ around each pitchfork bifurcation are highlighted (light red); these separate the interval $0\leq\Delta<1$ into five regions (top labels).}
\label{fig:SM_underdamped_terms}
\end{figure}

We first consider underdamped dynamics with small damping coefficient; we will show that damping remains uniformly small provided $\Upsilon\ll\dot{\Delta}^{1/3}\ll1$. Before proceeding, it is instructive to consider the numerical solution of the full system (Eq.~\ref{eqn:SM_ode} with end-shortening \ref{eqn:SM_Deltafun} and initial conditions \ref{eqn:SM_ICs}) as described in \S\ref{sec:SM_truss_dynamics}. A typical underdamped trajectory $Y(\Delta)$ with $\Phi$ just below $\Phi_c$ is shown in Fig.~\ref{fig:SM_underdamped_terms}(a). Directly below, in  Fig.~\ref{fig:SM_underdamped_terms}(b), we have plotted the corresponding magnitude of the individual terms in Eq.~\eqref{eqn:SM_rampode_expandF}. 

Figure \ref{fig:SM_underdamped_terms} reveals a complex solution structure, with several different dominant balances between two or more terms in Eq.~\eqref{eqn:SM_rampode_expandF} as $\Delta$ varies. We identify five distinct regions, labelled as $1$--$5$, which are described as follows. Region 1 features a dominant balance between the imperfection term $2\Lambda\Phi/(1-\Delta)$ and the linear term $Q(\Delta)Y$, and extends from $\Delta = 0$ up to near the first pitchfork bifurcation at $\Delta=\Delta_1$. Region 2 corresponds to the vicinity of the first pitchfork bifurcation, and features a balance between the imperfection term, linear term and inertia term $\dot{\Delta}^2\id^2Y/\id\Delta^2$. Region 3 is characterized by a balance between the inertia and linear terms, and occupies the interval between the two pitchfork bifurcations. Region 4 corresponds to the vicinity of the second pitchfork bifurcation $\Delta=\Delta_2$; here the inertia term, linear term and cubic term $R(\Delta)Y^3$ are all in balance. Finally, Region 5 extends from the second pitchfork bifurcation up until complete compression ($\Delta\approx1$). This final region can be broken down into further sub-regions, with the precise balances depending on whether bridging occurs; however, we will demonstrate that it is possible to predict the threshold for bridging based on the behavior as the solution leaves Region 4, so that we do not need to consider the detailed structure of Region 5. In doing so, we will justify the existence of each of these different regions and their location as indicated on Fig.~\ref{fig:SM_underdamped_terms}; in particular, we show that Regions 2 and 4 are interior layers of width $O(\dot{\Delta}^{2/3})\ll1$ centered on each pitchfork bifurcation.

\subsubsection{\emph{\textbf{\uline{Region 1}:}}~~$0\leq\Delta<\Delta_1$,~\:$|\Delta-\Delta_1|\gg\dot{\Delta}^{2/3}$}

Because the system starts at rest in the natural configuration when $\Delta=0$ (Eq.~\ref{eqn:SM_ICs_expand}), we expect that the inertia and damping terms in Eq.~\eqref{eqn:SM_rampode_expandF} are negligible for small values of $\Delta$: the solution evolves approximately quasi-statically. In addition, since $Y(0)\sim\Phi$ is exponentially small, we also anticipate that $Y$ is exponentially small. Neglecting the cubic term in $Y$, to leading order Eq.~\eqref{eqn:SM_rampode_expandF} reduces to a balance between the imperfection term $2\Lambda\Phi/(1-\Delta)$ and the linear term $Q(\Delta)Y$, giving
\begin{equation}
    Y(\Delta)\sim-\frac{2\Lambda\Phi}{(1-\Delta)Q(\Delta)}. \label{eqn:SM_sol1} 
\end{equation}
This expression is positive over the interval $0\leq\Delta<\Delta_1$ where $Q(\Delta)<0$. 

Using $Q(0)=-2\Lambda$, we see that the leading order solution \eqref{eqn:SM_sol1} satisfies the initial condition $Y(0)\sim\Phi$. However, this solution predicts $\id Y/\id\Delta(0)\neq 0$, so does not satisfy the second initial condition in Eq.~\eqref{eqn:SM_ICs_expand}; this initial condition effectively enters at higher order due to the factor of $\dot{\Delta}$ in front of $\id Y/\id\Delta(0)$. To satisfy both initial conditions in Eq.~\eqref{eqn:SM_ICs_expand}, it is necessary to determine the first order correction to \eqref{eqn:SM_sol1}. Writing $Y=-2\Lambda\Phi/[(1-\Delta)Q(\Delta)]+Y^{(1)}(\Delta)$, substituting into Eq.~\eqref{eqn:SM_rampode_expandF}, and keeping only linear terms in $Y^{(1)}$, the solution for $Y^{(1)}$ can be found analytically. This solution consists of two parts: a part which balances the $\Delta$ derivatives of the leading order solution, and a second part which can be found using a WKB-like ansatz. Both of these parts can be shown to be asymptotically small compared to the leading order solution \eqref{eqn:SM_sol1} across Region 1, and so are of no consequence for the analysis below; we therefore do not discuss them further.

The leading order solution \eqref{eqn:SM_sol1} breaks down near the first pitchfork bifurcation $\Delta=\Delta_1$ where $Q(\Delta_1)=0$. Using the expansion $Q(\Delta)\sim C_1(\Delta_1-\Delta)$ (setting $i=1$ in Eq.~\ref{eqn:SM_expandQR}), together with the following identity (which follows from Eqs.~\ref{eqn:SM_margstabzero}--\ref{eqn:SM_defDeltai})
\begin{equation}
    \Delta_i^2-\Delta_i+\Lambda=0\implies \frac{\Lambda}{1-\Delta_i}\equiv\Delta_i \qquad (i=1,2), \label{eqn:SM_Deltaidentity}
\end{equation}
we obtain the asymptotic behavior
\begin{equation}
    Y(\Delta)\sim \frac{2\Delta_1\Phi}{-C_1(\Delta_1-\Delta)} \quad \mathrm{as} \quad \Delta\nearrow\Delta_1. \label{eqn:SM_sol1_asymp}
\end{equation}
We then calculate the ratio of the inertia term to the linear term in Eq.~\eqref{eqn:SM_rampode_expandF}; after simplifying, this becomes
\begin{equation}
    \frac{\dot{\Delta}^2(\id^2Y/\id\Delta^2)}{Q(\Delta)Y} \sim -\frac{2\dot{\Delta}^2}{-C_1(\Delta_1-\Delta)^3}. \label{eqn:SM_sol1_asymp_ratios1}
\end{equation}
This ratio becomes $O(1)$, and the inertia term is no longer negligible, when $\Delta_1-\Delta=O(\dot{\Delta}^{2/3})\ll1$. 

To verify that the solution \eqref{eqn:SM_sol1} \textit{first} breaks down when $\Delta_1-\Delta=O(\dot{\Delta}^{2/3})$, we show that the other neglected terms remain asymptotically small. Using Eq.~\eqref{eqn:SM_sol1_asymp} and the expansions in Eq.~\eqref{eqn:SM_expandQR} for $i=1$, we calculate the relative sizes of the cubic and damping terms in Eq.~\eqref{eqn:SM_rampode_expandF}:
\begin{equation}
    \frac{R(\Delta)Y^3}{Q(\Delta)Y} \sim -\frac{4D_1\Delta_1^2\Phi^2}{C_1^3(\Delta_1-\Delta)^3}, \qquad \frac{\Upsilon\dot{\Delta}(\id Y/\id\Delta)}{Q(\Delta)Y} \sim \frac{\Upsilon\dot{\Delta}}{C_1(\Delta_1-\Delta)^2}  \qquad \mathrm{as} \quad \Delta\nearrow\Delta_1. \label{eqn:SM_sol1_asymp_ratios2}
\end{equation}
These ratios increase monotonically as $\Delta\nearrow\Delta_1$. In particular, when $\Delta_1-\Delta=O(\dot{\Delta}^{2/3})$, we estimate
\begin{equation}
    \frac{R(\Delta)Y^3}{Q(\Delta)Y} = O(\Phi^2\dot{\Delta}^{-2}), \qquad \frac{\Upsilon\dot{\Delta}(\id Y/\id\Delta)}{Q(\Delta)Y} = O(\Upsilon\dot{\Delta}^{-1/3}). \label{eqn:SM_sol1_asymp_ratios3}
\end{equation}
Because $\Phi$ is exponentially small as $\dot{\Delta}\to0$, the first ratio in Eq.~\eqref{eqn:SM_sol1_asymp_ratios3} is also exponentially small and hence the cubic term remains negligible compared to the linear term. Similarly, the neglected terms of $O\left(\Phi^2,\Phi Y^2,Y^5\right)$ in Eq.~\eqref{eqn:SM_rampode_expandF} are also exponentially small compared to the retained terms. From the second ratio in Eq.~\eqref{eqn:SM_sol1_asymp_ratios3}, we see that damping is negligible provided
\begin{equation}
    \Upsilon \ll \dot{\Delta}^{1/3} \ll 1. \label{eqn:SM_dampassum}
\end{equation}
We deduce that Region 1 corresponds to $0\leq\Delta<\Delta_1$ and $|\Delta-\Delta_1|\gg\dot{\Delta}^{2/3}$, as reported above and indicated in Fig.~\ref{fig:SM_underdamped_terms}.

\subsubsection{\emph{\textbf{\uline{Region 2}:}}~~$|\Delta-\Delta_1|=O(\dot{\Delta}^{2/3})$}
% \vspace{5pt}
% \noindent\uline{\textbf{Region 2}}: $|\Delta-\Delta_1|=O(\dot{\Delta}^{2/3})$\\[0.2em]
Region $2$ corresponds to the vicinity of the first pitchfork bifurcation. Inserting the local expansions of $Q(\Delta)$ and $R(\Delta)$ (Eq.~\ref{eqn:SM_expandQR} with $i=1$) into Eq.~\eqref{eqn:SM_rampode_expandF}, and also expanding the imperfection term as $2\Lambda\Phi/(1-\Delta) = 2\Delta_1\Phi+O[(\Delta-\Delta_1)\Phi]$ (making use of the identity in Eq.~\ref{eqn:SM_Deltaidentity}), we obtain
\begin{equation}
    \dot{\Delta}^2\dd{Y}{\Delta}+\Upsilon\dot{\Delta}\d{Y}{\Delta} \sim 2\Delta_1\Phi-C_1(\Delta-\Delta_1)Y+D_1Y^3,
    \label{eqn:SM_rampode_expand2} 
\end{equation}
where the neglected terms are
\begin{equation}
    O\left[\Phi^2,\Phi Y^2,Y^5,(\Delta-\Delta_1)\Phi,(\Delta-\Delta_1)Y^3,(\Delta-\Delta_1)^2Y\right].  \label{eqn:SM_rampode_neglected2} 
\end{equation}

From the asymptotic behavior as the solution leaves Region $1$ (discussed above), or from the size of terms illustrated in Fig.~\ref{fig:SM_underdamped_terms}(b), we expect a dominant balance between the inertia, imperfection and linear terms in Eq.~\eqref{eqn:SM_rampode_expand2}. These terms can be balanced by setting (noting that $C_1<0$)
\begin{equation}
    \Delta = \Delta_{1} + \left(\frac{\dot{\Delta}^2}{-C_1}\right)^{1/3}\mu, \qquad Y = \frac{2\Delta_{1}\Phi}{(-C_{1}\dot{\Delta})^{2/3}}\mathcal{Y}, \label{eqn:SM_defn_muYcal}
\end{equation}
where $\mu$ and $\mathcal{Y}$ are $O(1)$.  Making the change of variables $(\Delta,Y)\to(\mu,\mathcal{Y})$ in Eq.~\eqref{eqn:SM_rampode_expand2}, we obtain, after dividing through by $2\Delta_1\Phi$,
\begin{equation}
    \dd{\mathcal{Y}}{\mu}+\frac{\Upsilon}{(-C_1\dot{\Delta})^{1/3}}\d{\mathcal{Y}}{\mu}=1+\mu\mathcal{Y}+\frac{4D_1\Delta_1^2\Phi^2}{C_1^2\dot{\Delta}^2}\mathcal{Y}^3+O\left(\dot{\Delta}^{2/3},\Phi,\Phi^2\dot{\Delta}^{-4/3},\Phi^4\dot{\Delta}^{-10/3}\right), \label{eqn:SM_rampode_expand2_rescale} 
\end{equation}
where the terms within the big $O$ are the neglected terms in Eq.~\eqref{eqn:SM_rampode_neglected2}. The relative size of the damping and cubic terms are therefore $O(\Upsilon\dot{\Delta}^{-1/3})$ and $O(\Phi^2\dot{\Delta}^{-2})$ (the constants $C_i$, $D_i$ and $\Delta_i$ depend only on $\Lambda$ so are $O(1)$ as $\dot{\Delta}\to0$), in agreement with our earlier estimate~\eqref{eqn:SM_sol1_asymp_ratios3} when Region 1 breaks down; these terms are negligible under the assumptions that $\Phi$ is exponentially small and $\Upsilon \ll \dot{\Delta}^{1/3}$ (recall Eq.~\ref{eqn:SM_dampassum}). In addition, with $\Phi$ exponentially small, the neglected terms in Eq.~\eqref{eqn:SM_rampode_expand2_rescale} are all $O(\dot{\Delta}^{2/3})$ or smaller, so are indeed smaller than the retained terms.
To leading order, Eq.~\eqref{eqn:SM_rampode_expand2_rescale}  then reduces to
\begin{equation}
    \dd{\mathcal{Y}}{\mu} \sim 1+\mu\mathcal{Y}. \label{eqn:SM_rampode_expand2_red}
\end{equation}

To solve Eq.~\eqref{eqn:SM_rampode_expand2_red} we need initial conditions, for example the values of $\mathcal{Y}$ and $\id\mathcal{Y}/\id\mu$ at $\mu=0$. The requirement that the solution matches backwards in $\Delta$ specifies these values, as we now show. The asymptotic behavior \eqref{eqn:SM_sol1_asymp} as the solution leaves Region $1$, re-written in terms of $(\mu,\mathcal{Y})$ using Eq.~\eqref{eqn:SM_defn_muYcal}, gives the matching condition
\begin{equation}
    \mathcal{Y}(\mu) \sim -\frac{1}{\mu} \quad \mathrm{as} \quad \mu\to-\infty. \label{eqn:SM_matching2}
\end{equation}
It follows that the relevant solution of Eq.~\eqref{eqn:SM_rampode_expand2_red} must be the particular integral which has a dominant balance between the constant (imperfection) term $1$ and the linear term $\mu\mathcal{Y}$ as $\mu\to-\infty$; in particular, the coefficients of the Airy functions $\mathrm{Ai}(\mu)$ and $\mathrm{Bi}(\mu)$, which satisfy the homogeneous version of Eq.~\eqref{eqn:SM_rampode_expand2_red}, must be zero. (The Airy functions exhibit decaying oscillatory behavior as $\mu\to-\infty$ so cannot satisfy the matching condition in Eq.~\ref{eqn:SM_matching2}. We also do not observe such oscillatory behavior in numerical trajectories.) This particular integral is proportional to the Scorer function $\mathrm{Hi}$
\cite{scorer1950}:
\begin{equation}
    \mathcal{Y}(\mu)= \pi \mathrm{Hi}{(\mu)}, \label{eqn:SM_sol2}
\end{equation}
as reported in the main text. Using standard properties of the Scorer function, Eq.~\eqref{eqn:SM_sol2} implies the following values at the pitchfork bifurcation, corresponding to $\mu=0$:
\begin{equation*}
    \mathcal{Y}(0)= 3^{-2/3}\Gamma\left(1/3\right), \qquad \d{\mathcal{Y}}{\mu}(0)= 3^{-1/3}\Gamma\left(2/3\right).
\end{equation*}

As $\mu \to +\infty$ and the solution exists the neighborhood of the pitchfork to the right, Eq.~\eqref{eqn:SM_sol2} implies the asymptotic behavior:
\begin{equation}
    \mathcal{Y}(\mu) \sim \pi\mathrm{Bi}(\mu) \sim \sqrt{\pi}\mu^{-1/4}\exp\left(\frac{2}{3}\mu^{3/2}\right) \quad \mathrm{as} \quad \mu\to\infty,  \label{eqn:SM_sol2_asymp}
\end{equation}
which can be seen to arise from a dominant balance between the inertia term $\id^2\mathcal{Y}/\id\mu^2$ and linear term $\mu\mathcal{Y}$ in Eq.~\eqref{eqn:SM_rampode_expand2_red}. 
Undoing the change of variables in Eq.~\eqref{eqn:SM_defn_muYcal}, in terms of original dimensionless variables $(\Delta,Y)$ this becomes
\begin{equation}
    Y(\Delta) \sim \frac{2\sqrt{\pi}\Delta_1\Phi}{(-C_1)^{3/4}\dot{\Delta}^{1/2}}\left(\Delta-\Delta_1\right)^{-1/4}\exp\left[\frac{2(-C_1)^{1/2}}{3\dot{\Delta}}\left(\Delta-\Delta_1\right)^{3/2}\right]  \quad \mathrm{as} \quad \dot{\Delta}^{-2/3}\left(\Delta-\Delta_1\right)\to\infty.
    \label{eqn:SM_exitpitchfork1}
\end{equation}
Analysing the size of the neglected terms \eqref{eqn:SM_rampode_neglected2}, we find that these first become significant when the $O\left[(\Delta-\Delta_1)^2Y\right]$ term becomes comparable to the retained imperfection term, $2\Delta_1\Phi$. (In fact, since Eq.~\ref{eqn:SM_rampode_expand2_red} reduces to a dominant balance between the $\id^2\mathcal{Y}/\id\mu^2$ and $\mu\mathcal{Y}$ terms, the solution \eqref{eqn:SM_sol2} is still asymptotically valid at this stage. However, it is convenient to define Region 2 as the region where the imperfection term is in balance with the inertia and linear terms.) Using Eq.~\eqref{eqn:SM_exitpitchfork1}, we calculate the ratio
\begin{equation*}
    \frac{(\Delta-\Delta_1)^2Y}{2\Delta_1\Phi} \sim \frac{\sqrt{\pi}}{(-C_1)^{3/4}\dot{\Delta}^{1/2}}\left(\Delta-\Delta_1\right)^{7/4}\exp\left[\frac{2(-C_1)^{1/2}}{3\dot{\Delta}}\left(\Delta-\Delta_1\right)^{3/2}\right]  \quad \mathrm{as} \quad \dot{\Delta}^{-2/3}\left(\Delta-\Delta_1\right)\to\infty.
\end{equation*}
This ratio first becomes $O(1)$ or larger when the argument of the exponential term becomes much larger than unity, i.e., when
$(\Delta-\Delta_1) \gg \dot{\Delta}^{2/3}$.
For $|\Delta-\Delta_1|=O(\dot{\Delta}^{2/3})$, we have already shown that the neglected terms are indeed asymptotically small (recall the discussion below Eq.~\ref{eqn:SM_rampode_expand2_rescale}). We conclude that Region 2, in which the solution is given to leading order by Eq.~\eqref{eqn:SM_sol2}, is the interior layer defined by $|\Delta-\Delta_1|=O(\dot{\Delta}^{2/3})$ as $\dot{\Delta}\to0$ (as sketched in Fig.~\ref{fig:SM_underdamped_terms} and reported above).

\subsubsection{\emph{\textbf{\uline{Region 3}:}}~~$\Delta_1<\Delta<\Delta_2$,~\:$|\Delta-\Delta_i|\gg\dot{\Delta}^{2/3}\ (i=1,2)$}
% \vspace{5pt}
% \noindent\uline{\textbf{Region 3}}: $\Delta_1<\Delta<\Delta_2$, $|\Delta-\Delta_i|\gg\dot{\Delta}^{2/3}\ (i=1,2)$\\[0.2em]
As the solution leaves the vicinity of the first pitchfork and moves into Region 3, based on the discussion below Eq.~\eqref{eqn:SM_sol2_asymp} and the numerical results in Fig.~\ref{fig:SM_underdamped_terms}(b), we anticipate a dominant balance in Eq.~\eqref{eqn:SM_rampode_expandF} between the inertia and linear terms:
\begin{equation}
    \dot{\Delta}^2\dd{Y}{\Delta} \sim Q(\Delta)Y.\label{eqn:SM_rampode_expand3}
\end{equation}
From Eq.~\eqref{eqn:SM_rampode_expandF}, and using $1/(1-\Delta)=O(1)$ and $R(\Delta)=O(1)$, the neglected terms are
\begin{equation} O\left(\Upsilon\dot{\Delta}\d{Y}{\Delta},\Phi,Y^3,\Phi Y^2,Y^5\right). \label{eqn:SM_rampode_neglected3}
\end{equation}

For $\dot{\Delta}\ll1$, Eq.~\eqref{eqn:SM_rampode_expand3} can be solved asymptotically using the WKB method~\cite{Bender1999}. Taking the solution that increases with $\Delta$ as the relevant solution, we obtain
\begin{equation}
    Y(\Delta)\sim b\left[Q(\Delta)\right]^{-1/4}\exp\left\{\frac{1}{\dot{\Delta}}\int_{\Delta_1}^{\Delta}\left[Q(\xi)\right]^{1/2}\id\xi\right\},  \label{eqn:SM_sol3_general}
\end{equation}
where $b$ is a constant to be determined by matching. Substituting for $\Delta_1$ and $Q(\Delta)$ using Eqs.~\eqref{eqn:SM_defDeltai} and \eqref{eq:SM_force_expansion}, we can evaluate the integral appearing in the exponential term: 
\begin{align*}
    &\int_{\Delta_1}^{\Delta}\left[Q(\xi)\right]^{1/2}\id\xi = \int_{\left(1-\sqrt{1-4\Lambda}\right)/2}^{\Delta}\frac{\sqrt{2\left(\xi-\xi^2-\Lambda\right)}}{1-\xi}\,\id\xi \nonumber \\
    & \qquad\qquad\qquad = \frac{1}{\sqrt{2}}\left\{\frac{\pi}{2}-\tan ^{-1}\left(\frac{1-2\Delta }{2\sqrt{\Delta-\Delta^2-\Lambda }}\right)-2\sqrt{\Lambda} \left[\frac{\pi}{2}-\tan ^{-1}\left(\frac{1-2\Lambda-\Delta}{2\sqrt{\Lambda}\sqrt{\Delta-\Delta^2-\Lambda}}\right)\right]-2\sqrt{\Delta-\Delta^2-\Lambda}\right\}.
    % \label{eqn:SM_intQ_indef}
\end{align*}
As $\Delta$ varies over the interval $\Delta_1<\Delta<\Delta_2$, the argument of each $\tan^{-1}(\cdot)$ term in this expression decreases monotonically from $+\infty$ to $-\infty$ (since $\Delta-\Delta^2-\Lambda\to0$ as $\Delta\to\Delta_i$, and $\Delta_1<1/2<\Delta_2$ for $0<\Lambda<1/4$), so that $\pi/2-\tan^{-1}(\cdot)$ increases from $0$ up to $\pi$. In particular, taking the limit $\Delta\nearrow\Delta_2$ yields
\begin{equation}
    \int_{\Delta_{1}}^{\Delta_{2}}\left[Q(\xi)\right]^{1/2}\,\id\xi = \frac{\pi\left(1-2\sqrt{\Lambda}\right)}{\sqrt{2}}.
    \label{eqn:SM_intQ_def}
\end{equation}
Even though the integral in Eq.~\eqref{eqn:SM_sol3_general} can be evaluated exactly, what is more useful is its expansion near each pitchfork bifurcation. As we now show, the expansion near $\Delta_1$ allows us to evaluate the constant $b$ by matching, while the expansion near $\Delta_2$ allows us to determine when asymptotic validity of the WKB solution is lost. 

For $\Delta$ near $\Delta_1$, using the expansion of $Q(\Delta)$ in \eqref{eqn:SM_expandQR} ($i=1$), we evaluate
\begin{equation*}
    \left[Q(\Delta)\right]^{-1/4}\sim(-C_1)^{-1/4}(\Delta-\Delta_1)^{-1/4}, \qquad \int_{\Delta_1}^{\Delta}\left[Q(\xi)\right]^{1/2}\,\id\xi \sim \frac{2(-C_1)^{1/2}}{3}(\Delta-\Delta_1)^{3/2}.
\end{equation*}
Substituting into Eq.~\eqref{eqn:SM_sol3_general} gives
\begin{equation*}
    Y(\Delta)\sim \frac{b}{(-C_1)^{1/4}}\left(\Delta-\Delta_1\right)^{-1/4}\exp\left[\frac{2(-C_1)^{1/2}}{3\dot{\Delta}}\left(\Delta-\Delta_1\right)^{3/2}\right] \quad \mathrm{as} \quad \Delta\searrow\Delta_1.
\end{equation*}
Comparing with the asymptotic behavior as the solution leaves Region $2$, Eq.~\eqref{eqn:SM_exitpitchfork1}, we see that perfect matching occurs when
\begin{equation*}
    b = \frac{2\sqrt{\pi}\Delta_1\Phi}{(-C_1\dot{\Delta})^{1/2}}.
\end{equation*}
Inserting into Eq.~\eqref{eqn:SM_sol3_general}, we arrive at the leading order solution
\begin{equation}
    Y(\Delta)\sim \frac{2\sqrt{\pi}\Delta_1\Phi}{(-C_1\dot{\Delta})^{1/2}}\left[Q(\Delta)\right]^{-1/4}\exp\left\{\frac{1}{\dot{\Delta}}\int_{\Delta_1}^{\Delta}\left[Q(\xi)\right]^{1/2}\,\id\xi\right\},  \label{eqn:SM_sol3}
\end{equation}
as reported in Eq.~\eqref{eqn:WKBsol} in the main text.

The WKB solution breaks down in the vicinity of the second pitchfork bifurcation $\Delta=\Delta_2$, corresponding to the second root of $Q(\Delta)=0$ (known as a `turning point' in the context of the WKB method~\cite{Bender1999}). For $\Delta$ near $\Delta_2$, using Eq.~\eqref{eqn:SM_intQ_def} and the expansion $Q(\Delta)\sim C_2(\Delta_2-\Delta)$ (Eq.~\ref{eqn:SM_expandQR} with $i=2$), we have 
\begin{align*}
    \int_{\Delta_1}^{\Delta}\left[Q(\xi)\right]^{1/2}\,\id\xi & = \int_{\Delta_1}^{\Delta_2}\left[Q(\xi)\right]^{1/2}\,\id\xi - \int_{\Delta}^{\Delta_2}\left[Q(\xi)\right]^{1/2}\,\id\xi \\
    &\sim \frac{\pi\left(1-2\sqrt{\Lambda}\right)}{\sqrt{2}} - \frac{2C_2^{1/2}}{3}(\Delta_2-\Delta)^{3/2}.
\end{align*}
Substituting into Eq.~\eqref{eqn:SM_sol3}, we obtain the asymptotic behavior at the edge of Region 3:
\begin{equation}
    Y(\Delta)\sim \frac{2\sqrt{\pi}\Delta_1\Phi}{(-C_1\dot{\Delta})^{1/2}C_2^{1/4}}\left(\Delta_2-\Delta\right)^{-1/4}\exp\left[\frac{\pi\left(1-2\sqrt{\Lambda}\right)}{\sqrt{2}\dot{\Delta}} - \frac{2C_2^{1/2}}{3\dot{\Delta}}(\Delta_2-\Delta)^{3/2}\right]  \quad \mathrm{as} \quad \Delta\nearrow\Delta_2.  \label{eqn:SM_sol3_asymp}
\end{equation}
We assume that, in the vicinity of $\Delta=\Delta_2$, the displacement $Y(\Delta)$ is much smaller than unity but not exponentially small as $\dot{\Delta}\to 0$. Such an assumption is reasonable near the bridging threshold: if $Y$ is exponentially small we expect $Y\approx 0$ for all $\Delta$ and hence bridging occurs, while if $Y$ is $O(1)$ we expect that the solution has already `buckled' and approaches the buckled branch as $\Delta$ increases. From Eq.~\eqref{eqn:SM_sol3_asymp}, this assumption implies that
\begin{equation}
    \frac{\Phi}{\dot{\Delta}^{1/2}}\exp\left[\frac{\pi\left(1-2\sqrt{\Lambda}\right)}{\sqrt{2}\dot{\Delta}}\right] = O(\dot{\Delta}^{\sigma}) \quad \mathrm{as} \quad \dot{\Delta}\to 0, \label{eqn:SM_Phiscaling}
\end{equation}
for some positive exponent $\sigma$.
Note that the argument of the exponential term is positive for $0<\Lambda<1/4$, so Eq.~\eqref{eqn:SM_Phiscaling} is consistent with our earlier assumption that $\Phi$ is exponentially small. Guided by Fig.~\ref{fig:SM_underdamped_terms}(b), we then calculate the size of the neglected cubic term compared to the retained linear term. Using Eqs.~\eqref{eqn:SM_sol3_asymp}--\eqref{eqn:SM_Phiscaling}, together with $Q(\Delta)\sim C_2(\Delta_2-\Delta)$ and $R(\Delta)\sim -D_2$ (Eq.~\ref{eqn:SM_expandQR} with $i=2$), we estimate
\begin{equation*}
    \frac{R(\Delta)Y^3}{Q(\Delta)Y} = O\left[\dot{\Delta}^{2\sigma}\left(\Delta_2-\Delta\right)^{-3/2}\right] \quad \mathrm{as} \quad \Delta\nearrow\Delta_2.
\end{equation*}
This ratio becomes $O(1)$, indicating the breakdown of Region 3, when $\Delta_2-\Delta=O(\dot{\Delta}^{4\sigma/3})$. At this stage, the other neglected terms in Eq.~\eqref{eqn:SM_rampode_neglected3}  can be verified to be asymptotically small. 
%\mg{Check}

We will show below that the exponent $\sigma=1/2$, so as $\Delta\nearrow\Delta_2$ the WKB solution \eqref{eqn:SM_sol3} first loses asymptotic validity when $\Delta_2-\Delta=O(\dot{\Delta}^{4\sigma/3})=O(\dot{\Delta}^{2/3})$. We also showed that, as $\Delta\searrow\Delta_1$, \eqref{eqn:SM_sol3} matches backwards to the solution in Region 2. Recalling that Region 2 is defined by $|\Delta-\Delta_1|=O(\dot{\Delta}^{2/3})$, this confirms that Region 3 corresponds to $\Delta_1<\Delta<\Delta_2$ and $|\Delta-\Delta_i|\gg\dot{\Delta}^{2/3}$ for $i=1,2$ as reported earlier. 

\subsubsection{\emph{\textbf{\uline{Region 4}:}}~~$|\Delta-\Delta_2|=O(\dot{\Delta}^{2/3})$}
% \vspace{5pt}
% \noindent\uline{\textbf{Region 4}}: $|\Delta-\Delta_2|=O(\dot{\Delta}^{2/3})$\\[0.2em]
In the vicinity of the second pitchfork bifurcation, we expand Eq.~\eqref{eqn:SM_rampode_expandF} in a similar way to the first pitchfork bifurcation, though now using Eq.~\eqref{eqn:SM_expandQR} with $i=2$ and $2\Lambda\Phi/(1-\Delta) = 2\Delta_2\Phi+O[(\Delta-\Delta_2)\Phi]$. We obtain
\begin{equation}
    \dot{\Delta}^2\dd{Y}{\Delta}+\Upsilon\dot{\Delta}\d{Y}{\Delta} \sim 2\Delta_2\Phi-C_2(\Delta-\Delta_2)Y+D_2Y^3.
    \label{eqn:SM_rampode_expand4} 
\end{equation}
The terms that are neglected here are
\begin{equation}
    O\left[\Phi^2,\Phi Y^2,Y^5,(\Delta-\Delta_2)\Phi,(\Delta-\Delta_2)Y^3,(\Delta-\Delta_2)^2Y\right].  \label{eqn:SM_rampode_neglected4} 
\end{equation}

Figure~\ref{fig:SM_underdamped_terms}(b) and the asymptotic behavior as the solution leaves Region $3$ suggest a dominant balance between the inertia, linear and cubic terms in Eq.~\eqref{eqn:SM_rampode_expand4}. We balance these terms by re-scaling
\begin{equation}
    \Delta = \Delta_2 + \left(\frac{\dot{\Delta}^2}{C_2}\right)^{1/3}\lambda, \qquad Y = \frac{(C_2\dot{\Delta})^{1/3}}{D_2^{1/2}}\mathscr{Y}, \label{eqn:SM_defn_lambdaYscr}
\end{equation}
where the local variables $(\lambda,\mathscr{Y})$ are $O(1)$. In particular, the first equation in \eqref{eqn:SM_defn_lambdaYscr} shows that the width of the region consistent with such a balance is $O(\dot{\Delta}^{2/3})$. We will next show that perfect matching can occur between Regions 3 and 4, so that Region 3 neighbors Region 4 and not some additional region. Because Region 3 first breaks down when $\Delta_2-\Delta=O(\dot{\Delta}^{4\sigma/3})$, we must have $\sigma=1/2$ (as reported above). Note that this also justifies the range of Region 4 stated earlier and in Fig.~\ref{fig:SM_underdamped_terms}.

Inserting Eq.~\eqref{eqn:SM_defn_lambdaYscr} into Eq.~\eqref{eqn:SM_rampode_expand4}, dividing through by $C_2\dot{\Delta}/D_2^{1/2}$ and accounting for the neglected terms in Eq.~\eqref{eqn:SM_rampode_neglected4} yields
% \mg{Check this} 
\begin{equation}
    \dd{\mathscr{Y}}{\lambda}+\frac{\Upsilon}{(C_2\dot{\Delta})^{1/3}}\d{\mathscr{Y}}{\lambda}=\frac{2D_2^{1/2}\Delta_2\Phi}{C_2\dot{\Delta}}-\lambda\mathscr{Y}+\mathscr{Y}^3+O\left(\Phi,\dot{\Delta}^{2/3},\Phi^2\dot{\Delta}^{-4/3},\Phi^4\dot{\Delta}^{-10/3}\right). \label{eqn:SM_rampode_expand4_rescale} 
\end{equation}
The damping term, imperfection term and terms within the big $O$ are all negligible under the same assumptions made earlier, i.e., that $\Upsilon \ll \dot{\Delta}^{1/3}\ll1$ and $\Phi$ is exponentially small. Equation~\eqref{eqn:SM_rampode_expand4_rescale} at leading order becomes
\begin{equation}
    \dd{\mathscr{Y}}{\lambda} \sim -\lambda\mathscr{Y}+\mathscr{Y}^3. \label{eqn:SM_rampode_expand4_red}
\end{equation}
This is the normal form for underdamped (second-order) dynamics near a sub-critical pitchfork bifurcation in which the control parameter varies linearly in time.

Matching backwards requires that $\mathscr{Y}\to0$ as $\lambda\to-\infty$. Equation~\eqref{eqn:SM_rampode_expand4_red} must then reduce to a balance between the inertia term $\id^2\mathscr{Y}/\id\lambda^2$ and the linear term $-\lambda\mathscr{Y}$, which is precisely the Airy equation with $\lambda\to-\lambda$.
The solution which decreases as $\lambda\to-\infty$ is proportional to the Airy function of the first kind, $\mathrm{Ai}(-\lambda)$. Using the asymptotic expansion of $\mathrm{Ai}$ for large, positive arguments, we therefore have the asymptotic behavior
\begin{equation}
     \mathscr{Y}(\lambda)\sim c\mathrm{Ai}(-\lambda) \sim \frac{c}{2\sqrt{\pi}}(-\lambda)^{-1/4}\exp\left[-\frac{2}{3}(-\lambda)^{3/2}\right] \quad \mathrm{as} \quad \lambda\to-\infty, \label{eqn:SM_rampode_asympl}
\end{equation}
where $c$ is a constant. Re-writing back in terms of $(\Delta,Y)$ using Eq.~\eqref{eqn:SM_defn_lambdaYscr}, this is equivalent to 
% \mg{Check this}
\begin{equation*}
    Y(\Delta)\sim \frac{c\,C_2^{1/4}\dot{\Delta}^{1/2}}{2\sqrt{\pi}D_2^{1/2}}\left(\Delta_2-\Delta\right)^{-1/4}\exp\left[- \frac{2C_2^{1/2}}{3\dot{\Delta}}(\Delta_2-\Delta)^{3/2}\right] \quad \mathrm{as} \quad \dot{\Delta}^{-2/3}\left(\Delta-\Delta_2\right)\to-\infty. 
\end{equation*}
Comparing with the limiting form of the solution in Region 3 as $\Delta\nearrow\Delta_2$ (Eq.~\ref{eqn:SM_sol3_asymp}), perfect matching is obtained when
\begin{equation}
    c=\frac{4\pi D_2^{1/2}\Delta_1\Phi}{(-C_1C_2)^{1/2}\dot{\Delta}}\exp\left[\frac{\pi\left(1-2\sqrt{\Lambda}\right)}{\sqrt{2}\dot{\Delta}}\right]. \label{eqn:SM_solncmatch} 
\end{equation}
This justifies Eq.~\eqref{eqn:solncmatch} in the main text.

\subsubsection{Calculation of bridging threshold}
\begin{figure}
\centering
\includegraphics[width=0.7\linewidth]{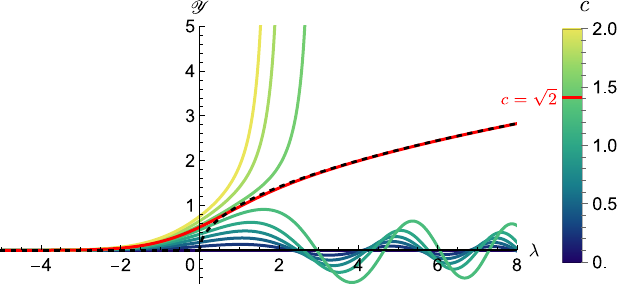}
\caption{Leading order solution in the vicinity of the second pitchfork bifurcation (Region 4) for underdamped dynamics. We plot trajectories obtained by numerical integration of Eq.~\eqref{eqn:SM_rampode_expand4_red} with asymptotic behavior $\mathscr{Y}(\lambda)\sim c\mathrm{Ai}(-\lambda) $ as $\lambda\to-\infty$ (Eq.~\ref{eqn:SM_rampode_asympl}) for different values of $c$ (colored curves; see colorbar). The critical trajectory with $c=\sqrt{2}$ separating bridging/non-bridging behavior is plotted as a red curve. Also shown are the equilibrium solutions of Eq.~\eqref{eqn:SM_rampode_expand4_red} (solid/dashed black curves).}
\label{fig:SM_underdamped_capture}
\end{figure}

Independently of the matching condition \eqref{eqn:SM_solncmatch}, we can consider the behavior of Eq.~\eqref{eqn:SM_rampode_expand4_red} with boundary condition \eqref{eqn:SM_rampode_asympl} for different values of the constant $c$. As a closed-form analytical solution for $\mathscr{Y}$ is not available, we integrate Eq.~\eqref{eqn:SM_rampode_expand4_red} numerically in \textsc{mathematica} with $c$ as a free parameter using the routine \texttt{ParametricNDSolve}. The asymptotic behavior \eqref{eqn:SM_rampode_asympl} is approximately imposed using the initial conditions $\mathscr{Y}(\lambda_{\mathrm{min}})=c\mathrm{Ai}(-\lambda_{\mathrm{min}})$ and $\mathscr{Y}'(\lambda_{\mathrm{min}})=-c\mathrm{Ai}'(-\lambda_{\mathrm{min}})$ where $\lambda_{\mathrm{min}}=-5$. Trajectories $\mathscr{Y}(\lambda)$ obtained in this way are plotted as colored curves in Fig.~\ref{fig:SM_underdamped_capture}. We have also plotted (as solid/dashed black curves) the equilibrium solutions $\mathscr{Y}=0$ and $\mathscr{Y}=\sqrt{\lambda}$ of Eq.~\eqref{eqn:SM_rampode_expand4_red}; in particular, $\mathscr{Y}=\sqrt{\lambda}$ is the local expansion of the unstable buckled branch which bifurcates at $\Delta=\Delta_2$, given by $Y \sim \sqrt{C_2(\Delta-\Delta_2)/D_2}$ in original dimensionless variables. Figure \ref{fig:SM_underdamped_capture} displays a clear threshold value of $c$, below which the solution oscillates about the primary branch $\mathscr{Y}=0$, and above which the solution grows without bound.

To rationalize the threshold behavior shown in Fig.~\ref{fig:SM_underdamped_capture}, we use the further change of variables
\begin{equation*}
    \lambda = -X, \qquad \mathscr{Y}=\sqrt{2}U,
\end{equation*}
to transform Eq.~\eqref{eqn:SM_rampode_expand4_red} to the (homogeneous) second Painlev\'{e} (PII) equation:
\begin{equation}
    \dd{U}{X} = XU+2U^3. \label{eqn:SM_PII}
\end{equation}
The boundary condition \eqref{eqn:SM_rampode_asympl} becomes
\begin{equation}
    U(X)\sim \frac{c}{\sqrt{2}}\mathrm{Ai}(X) \quad \mathrm{as} \quad X\to+\infty.
    \label{eqn:SM_rampode_asympl_resc}
\end{equation}
The asymptotics of the PII equation \eqref{eqn:SM_PII} have been analysed previously as an example of a nonlinear `connection problem' \cite{Hastings1980,deift1995asymptotics}, for which the behavior as $X\to-\infty$ must be linked with the required behavior \eqref{eqn:SM_rampode_asympl_resc} as $X\to+\infty$. For convenience, we translate the main results of these analyses back in terms of the variables $(\lambda,\mathscr{Y})$ below:
\begin{itemize}
    \item If $0<c<\sqrt{2}$, then $\mathscr{Y}$ shows decaying oscillatory behavior as $\lambda\to\infty$. In fact,
    \begin{equation*}
        \mathscr{Y}(\lambda) \sim \sqrt{2}a_1\lambda^{-1/4}\sin\left(\frac{2}{3}\lambda^{3/2}-\frac{3}{4}a_1^2\log\lambda-a_2\right) \quad \mathrm{as} \quad \lambda\to\infty,
    \end{equation*}
    where $a_1$ and $a_2$ are real constants that can be expressed in terms of $c$. Because $\mathscr{Y}$ decays to zero as it leaves Region 4, we expect that it remains near the primary branch in Region 5 and hence that bridging occurs.
    \item If $c>\sqrt{2}$, then $\mathscr{Y}$ blows up at a finite value of $\lambda$: there is a constant $\lambda_b>0$ (which depends on $c$) such that
    \begin{equation*}
        \mathscr{Y}(\lambda)\sim\sqrt{2}\left(\lambda_b-\lambda\right)^{-1} \quad \mathrm{as} \quad \lambda\nearrow\lambda_b.
    \end{equation*}
     In practice, once $\mathscr{Y}$ grows sufficiently large, Eq.~\eqref{eqn:SM_rampode_expand4_red} will no longer be asymptotically valid and higher order terms will become important. Nevertheless, we expect that the system approaches the buckled solution branch in Region 5, so that bridging does not occur.
    \item If $c=\sqrt{2}$, then $\mathscr{Y}$ asymptotically approaches the unstable buckled equilibrium branch:
        \begin{equation*}
        \mathscr{Y}(\lambda) \sim \sqrt{\lambda} \quad \mathrm{as} \quad \lambda\to\infty.
    \end{equation*}
\end{itemize}
These three cases are evident in the numerical trajectories shown in Fig.~\ref{fig:SM_underdamped_capture}. The critical trajectory with $c=\sqrt{2}$ is plotted as a red curve.

At the bridging threshold, we therefore set $c=\sqrt{2}$ and $\Phi=\Phi_c$ in the matching condition \eqref{eqn:SM_solncmatch}. After re-arranging for $\Phi_c$, we arrive at
\begin{align}
    \Phi_c = A^{\mathrm{UD}}\dot{\Delta}\exp\left(-\frac{B^{\mathrm{UD}}}{\dot{\Delta}}\right), \label{eq:SM_Phi_under}
\end{align}
where $A^{\mathrm{UD}}$ and $B^{\mathrm{UD}}$ are constants that depend only on $\Lambda$:
\begin{equation}
    A^{\mathrm{UD}} = \frac{(-2C_1C_2)^{1/2}}{4\pi D_2^{1/2}\Delta_1} = \frac{\sqrt{3 (1-4\Lambda)}}{\pi\sqrt{\Lambda  \left(5-16\Lambda+5\sqrt{1-4\Lambda}\right)}}, \qquad
    B^{\mathrm{UD}} = \frac{\pi\left(1-2\sqrt{\Lambda}\right)}{\sqrt{2}}. \label{eqn:SM_AB_UD}
\end{equation}
Equation \eqref{eq:SM_Phi_under} corresponds to Eq.~\eqref{eq:Phi_under} in the main text. Because $B^{\mathrm{UD}}>0$ over the range $0<\Lambda<1/4$ under consideration, Eq.~\eqref{eq:SM_Phi_under} implies that $\Phi_c$ is exponentially small as $\dot{\Delta}\to 0$, thus justifying our earlier assumption. 

\subsubsection{Numerical verification}
\begin{figure}
\centering
\includegraphics[scale=0.4]{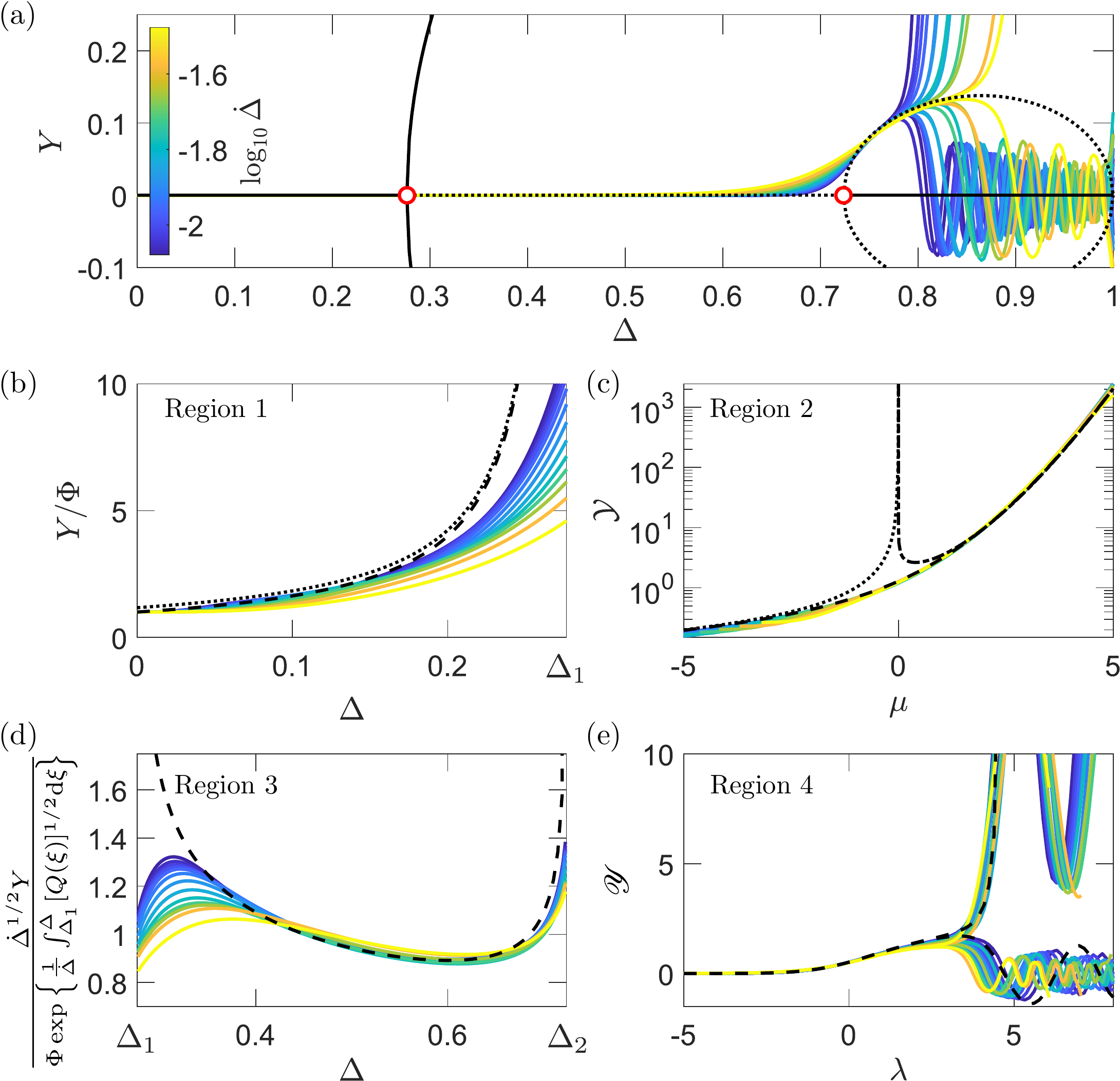}
\caption{Comparison between numerical trajectories and the asymptotic solution for underdamped dynamics just above/below the bridging threshold ($\Lambda=0.2$, $\Upsilon=0$). (a) Raw numerical trajectories $Y(\Delta)$ with $\Phi=0.999\Phi_c(\dot{\Delta})$ and $\Phi=1.001\Phi_c(\dot{\Delta})$ for various values of $\dot{\Delta}$ (colored curves; see colorbar). These trajectories are re-scaled in each of panels (b)--(e). Also plotted are the equilibrium solutions for $\Phi=0$ (solid/dotted black curves) and the pitchfork bifurcations $\Delta=\Delta_i$ ($i=1,2$) (red circles). (b) Region 1: plotting $Y/\Phi$ as a function of $\Delta$. Superimposed are the leading-order solution \eqref{eqn:SM_sol1} (black dashed curve) and its limiting behavior \eqref{eqn:SM_sol1_asymp} as $\Delta\nearrow\Delta_1$ (black dotted curve). (c) Region 2: plotting $\mathcal{Y}=(-C_1\dot{\Delta})^{2/3}Y/(2\Delta_1\Phi)$ as a function of $\mu=(-\dot{\Delta}^2/C_1)^{-1/3}(\Delta-\Delta_1)$. Also shown are the leading-order solution \eqref{eqn:SM_sol2} (black dashed curve) and its limiting behaviors \eqref{eqn:SM_matching2} (black dotted curve) and \eqref{eqn:SM_sol2_asymp} (black dashed-dotted curve) as $\mu\to-\infty$ and $\mu\to+\infty$, respectively. (d) Region 3: re-scaling $Y$ according to the WKB solution \eqref{eqn:SM_sol3} (black dashed curve). (e) Region 4: plotting $\mathscr{Y}=D_2^{1/2}Y/(C_2\dot{\Delta})^{1/3}$ as a function of $\lambda=(\dot{\Delta}^2/C_2)^{-1/3}(\Delta-\Delta_2)$. Also shown are the numerical solutions of the leading order problem \eqref{eqn:SM_rampode_expand4_red}--\eqref{eqn:SM_rampode_asympl}, where, from the matching condition \eqref{eqn:SM_solncmatch}, $c/\sqrt{2}=\Phi/\Phi_c=0.999$ and $1.001$ (black dashed curves).}
\label{fig:SM_UnderdampedTrussCompareAsymp}
\end{figure}

The asymptotic prediction in Eq.~\eqref{eq:SM_Phi_under} has been validated through excellent agreement with the numerically-determined values of $\Phi_c$; recall Fig.~\ref{fig:SM_trussunderoverdamped}(b) and \ref{fig:SM_trussunderoverdamped}(d), Fig.~\ref{fig:SM_comparescaling} and Fig.~\ref{fig:trussunderdamped}(b) of the main text. To further verify our asymptotic analysis, we compare our leading order solutions in each region with numerical solutions. Raw numerical trajectories for values of $\Phi$ near the bridging threshold, namely for $\Phi=0.999\,\Phi_c(\dot{\Delta})$ and $\Phi=1.001\,\Phi_c(\dot{\Delta})$, are shown in Fig.~\ref{fig:SM_UnderdampedTrussCompareAsymp}(a) for various ramping rates $\dot{\Delta}\ll 1$. We re-scale these numerical trajectories according to the leading order solution in each Region 1--4; see Figs.~\ref{fig:SM_UnderdampedTrussCompareAsymp}(b)--(e). For each region, we see that the trajectories collapse onto each other as $\dot{\Delta}$ decreases, in excellent agreement with the relevant leading order solution (black dashed curve).

\subsection{Overdamped limit $\dot{\Delta}^{1/3}\ll\Upsilon\ll\dot{\Delta}^{-1}$}
\label{sec:SM_truss_asymp_OD}
\begin{figure}
\centering
\includegraphics[width=0.575\linewidth]{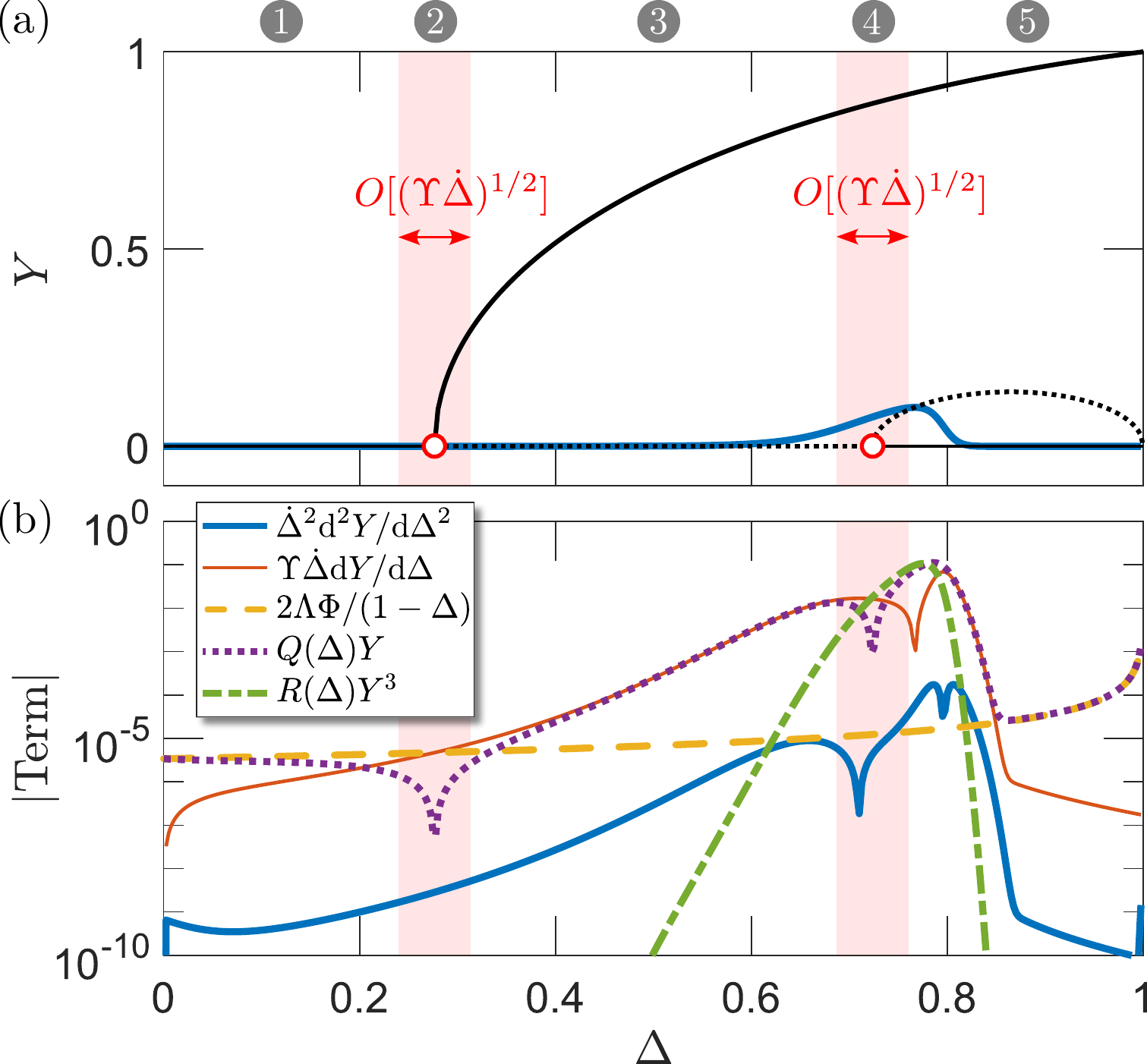}
\caption{Solution structure for small ramping rate $\Upsilon\dot{\Delta} \ll 1$ (overdamped dynamics); the horizontal axis in panel (b) applies to both panels. (a) Typical numerical trajectory just below the bridging threshold (blue curve); here $\Lambda=0.2$, $\Upsilon=20$, $\dot{\Delta}=10^{-3}$ and $\Phi=8.5\times10^{-6}$ ($\Phi_c\approx8.5937\times10^{-6}$). Also shown are the equilibrium solutions for $\Phi=0$ (solid/dotted black curves) and the location of the pitchfork bifurcations $\Delta=\Delta_i$ ($i=1,2$) (red circles). 
(b) Corresponding absolute values of the individual terms in Eq.~\eqref{eqn:SM_rampode_expandF} (colored curves; see legend). The interior layers of width $O[(\Upsilon\dot{\Delta})^{1/2}]$ around each pitchfork bifurcation are highlighted (light red); these separate the interval $0\leq\Delta<1$ into five regions (top labels).}
\label{fig:SM_overdamped_terms}
\end{figure}

We next consider overdamped dynamics, for which a slow ramping rate requires $\Upsilon\dot{\Delta}\ll1$ (recall the discussion at the start of \S\ref{sec:SM_truss_asymp}). This does not necessarily imply a large damping coefficient, $\Upsilon$: we will show that inertia remains negligible provided $\Upsilon\gg\dot{\Delta}^{1/3}$. Similar to the underdamped case, we begin by analysing a typical trajectory near the bridging threshold (from solving Eq.~\ref{eqn:SM_ode} with \ref{eqn:SM_Deltafun}--\ref{eqn:SM_ICs}; \S\ref{sec:SM_truss_dynamics}) and the corresponding sizes of terms in Eq.~\eqref{eqn:SM_rampode_expandF}; see Fig.~\ref{fig:SM_overdamped_terms}. This figure reveals a similar five region solution structure to the underdamped case (Fig.~\ref{fig:SM_underdamped_terms}), with the damping term $\Upsilon\dot{\Delta}\id Y/\id\Delta$ now playing the role of the inertia term $\dot{\Delta}^2\id^2 Y/\id\Delta^2$. We proceed through each Region 1--4 in turn, which allows us to formulate an analytical expression for the bridging threshold.

\subsubsection{\emph{\textbf{\uline{Region 1}:}}~~$0\leq\Delta<\Delta_1$,~\:$|\Delta-\Delta_1|\gg(\Upsilon\dot{\Delta})^{1/2}$}
For small $\Delta$ we expect that Eq.~\eqref{eqn:SM_rampode_expandF} reduces to a balance between the imperfection term $2\Lambda\Phi/(1-\Delta)$ and the linear term $Q(\Delta)Y$, so that the leading order solution is identical to the underdamped case and given by Eq.~\eqref{eqn:SM_sol1}. This solution satisfies the initial condition $Y(0)\sim\Phi$ but not $\dot{\Delta}\id Y/\id\Delta(0)= 0$, as required by Eq.~\eqref{eqn:SM_ICs_expand}. As in the underdamped analysis, both initial conditions can be satisfied by proceeding to first order and solving for $Y^{(1)}(\Delta)$ where $Y=-2\Lambda\Phi/[(1-\Delta)Q(\Delta)]+Y^{(1)}(\Delta)$, though as $Y^{(1)}(\Delta)$ remains asymptotically small we do not present the analysis here.

As $\Delta\nearrow\Delta_1$ and the system approaches the first pitchfork bifurcation, Fig.~\ref{fig:SM_overdamped_terms}(b) suggests that the leading order solution \eqref{eqn:SM_sol1} first breaks down when the damping term $\Upsilon\dot{\Delta}\id Y/\id\Delta$ becomes comparable to the linear term $Q(\Delta)Y$ in Eq.~\eqref{eqn:SM_rampode_expandF}. Using $Q(\Delta)\sim C_1(\Delta_1-\Delta)$ and the asymptotic behavior in Eq.~\eqref{eqn:SM_sol1_asymp}, we calculate the ratio
\begin{equation*}
    \frac{\Upsilon\dot{\Delta}(\id Y/\id\Delta)}{Q(\Delta)Y} \sim -\frac{\Upsilon\dot{\Delta}}{-C_1(\Delta_1-\Delta)^2} \quad \mathrm{as} \quad \Delta\nearrow\Delta_1.
\end{equation*}
Thus, the damping term is no longer negligible when $\Delta_1-\Delta=O[(\Upsilon\dot{\Delta})^{1/2}]\ll1$. Meanwhile, the ratios of the inertia and cubic terms to the linear term are given by Eqs.~\eqref{eqn:SM_sol1_asymp_ratios1}--\eqref{eqn:SM_sol1_asymp_ratios2}. These ratios increase as $\Delta\nearrow\Delta_1$; when $\Delta_1-\Delta=O[(\Upsilon\dot{\Delta})^{1/2}]$ they are 
\begin{equation}
    \frac{\dot{\Delta}^2(\id^2Y/\id\Delta^2)}{Q(\Delta)Y} = O\left(\dot{\Delta}^{1/2}\Upsilon^{-3/2}\right), \qquad  \frac{R(\Delta)Y^3}{Q(\Delta)Y} = O\left[\Phi^2(\Upsilon\dot{\Delta})^{-3/2}\right].
    \label{eqn:SM_OD_sol1_asymp_ratios}
\end{equation}
It follows that inertia remains negligible provided $\dot{\Delta}^{1/2}\Upsilon^{-3/2}\ll1$, i.e., $\Upsilon\gg\dot{\Delta}^{1/3}$. The cubic term $R(\Delta)Y^3$, as well as the neglected terms of $O\left(\Phi^2,\Phi Y^2,Y^5\right)$ in Eq.~\eqref{eqn:SM_rampode_expandF}, are exponentially smaller than the linear term provided $\Phi$ is exponentially small. We conclude that Region 1 first breaks down when $\Delta_1-\Delta=O[(\Upsilon\dot{\Delta})^{1/2}]$, as reported above and indicated by Fig.~\ref{fig:SM_overdamped_terms}.

\subsubsection{\emph{\textbf{\uline{Region 2}:}}~~$|\Delta-\Delta_1|=O[(\Upsilon\dot{\Delta})^{1/2}]$}
In the vicinity of the first pitchfork bifurcation, we substitute the local expansions of $Q(\Delta)$ and $R(\Delta)$ into Eq.~\eqref{eqn:SM_rampode_expandF} to obtain Eq.~\eqref{eqn:SM_rampode_expand2} with neglected terms \eqref{eqn:SM_rampode_neglected2} as with the underdamped analysis. The key difference here is that we seek a dominant balance between the damping, imperfection and linear terms; this is achieved by re-scaling (again recall that $C_1<0$)
\begin{equation}
    \Delta = \Delta_{1} + \left(\frac{\Upsilon\dot{\Delta}}{-C_1}\right)^{1/2}\chi, \qquad Y = \frac{2\Delta_{1}\Phi}{(-C_{1}\Upsilon\dot{\Delta})^{1/2}}\mathsf{Y},
    \label{eqn:SM_defn_chiYsf}
\end{equation}
where $\chi$ and $\mathsf{Y}$ are $O(1)$ as $\Upsilon\dot{\Delta}\to0$. Making this change of variables in Eq.~\eqref{eqn:SM_rampode_expand2} and dividing through by $2\Delta_1\Phi$ yields 
%\mg{Check this}
\begin{equation}
    \frac{(-C_1\dot{\Delta})^{1/2}}{\Upsilon^{3/2}}\dd{\mathsf{Y}}{\chi}+\d{\mathsf{Y}}{\chi} = 1+\chi\mathsf{Y}+\frac{4D_1\Delta_1^2\Phi^2}{(-C_1\Upsilon\dot{\Delta})^{3/2}}\mathsf{Y}^3+O\left[(\Upsilon\dot{\Delta})^{1/2},\Phi,\Phi^2(\Upsilon\dot{\Delta})^{-1},\Phi^4(\Upsilon\dot{\Delta})^{-5/2}\right], \label{eqn:SM_OD_rampode_expand2_rescale}
\end{equation}
where the $O[\cdot]$ terms are the neglected terms in Eq.~\eqref{eqn:SM_rampode_neglected2}. 
The relative sizes of the inertia and cubic terms are as given in Eq.~\eqref{eqn:SM_OD_sol1_asymp_ratios}; these are therefore negligible when $\Upsilon\gg\dot{\Delta}^{1/3}$ and $\Phi$ is exponentially small. We also note that the neglected terms in Eq.~\eqref{eqn:SM_OD_rampode_expand2_rescale} are all $O[(\Upsilon\dot{\Delta})^{1/2}]$ or smaller, so can safely be neglected under the assumption of a small ramping rate, $\Upsilon\dot{\Delta}\ll1$.
Equation~\eqref{eqn:SM_OD_rampode_expand2_rescale} to leading order is then
\begin{equation}
    \d{\mathsf{Y}}{\chi} \sim 1+\chi\mathsf{Y}. \label{eqn:SM_OD_rampode_expand2_red}
\end{equation}
The solution satisfying $\mathsf{Y}\to0$ as $\chi\to-\infty$ is
\begin{equation}
    \mathsf{Y}(\chi) = \sqrt{\frac{\pi}{2}}e^{\chi^2/2}\left[1+\erf{\left(\frac{\chi}{\sqrt{2}}\right)}\right]. \label{eqn:SM_OD_sol2}
\end{equation}
Using the expansion $\erf{x}\sim-1-e^{-x^2}/(x\sqrt{\pi})$ as $x\to-\infty$, Eq.~\eqref{eqn:SM_OD_sol2} implies that $\mathsf{Y}(\chi)\sim-1/\chi$ as $\chi\to-\infty$; this matches precisely with the asymptotic behavior as the solution leaves Region 1 (Eq.~\ref{eqn:SM_sol1_asymp}) when written in terms of the variables $(\chi,\mathsf{Y})$.

Taking the limit $\chi\to+\infty$ in Eq.~\eqref{eqn:SM_OD_sol2} shows that the solution exits the vicinity of the pitchfork bifurcation according to $\mathsf{Y}(\chi)\sim\sqrt{2\pi}e^{\chi^2/2}$; this reflects a dominant balance between the damping term $\id\mathsf{Y}/\id\chi$ and the linear term $\chi\mathsf{Y}$ in Eq.~\eqref{eqn:SM_OD_rampode_expand2_red}. Undoing the re-scalings in Eq.~\eqref{eqn:SM_defn_chiYsf}, this becomes, in terms of $(\Delta,Y)$, 
%\mg{Check this}
\begin{equation}
    Y(\Delta) \sim \frac{2\sqrt{2\pi}\Delta_1\Phi}{(-C_1\Upsilon\dot{\Delta})^{1/2}}\exp\left[\frac{-C_1}{2\Upsilon\dot{\Delta}}\left(\Delta-\Delta_1\right)^2\right] \quad \mathrm{as} \quad (\Upsilon\dot{\Delta})^{-1/2}\left(\Delta-\Delta_1\right)\to\infty. \label{eqn:SM_OD_exitpitchfork1}
\end{equation}
Similar to the underdamped case, we find that asymptotic validity is first lost when the neglected $O\left[(\Delta-\Delta_1)^2Y\right]$ term in Eq.~\eqref{eqn:SM_rampode_neglected2} becomes comparable to the imperfection term, $2\Delta_1\Phi$. Calculating the ratio $(\Delta-\Delta_1)^2Y/(2\Delta_1\Phi)$ using Eq.~\eqref{eqn:SM_OD_exitpitchfork1}, we find that this occurs when the argument of the exponential term in Eq.~\eqref{eqn:SM_OD_exitpitchfork1} grows much larger than unity, i.e., when $(\Delta-\Delta_1) \gg (\Upsilon\dot{\Delta})^{1/2}$. We deduce that Region 2 corresponds to the interior layer $|\Delta-\Delta_1|=O[(\Upsilon\dot{\Delta})^{1/2}]$, as given above and in Fig.~\ref{fig:SM_overdamped_terms}.

\subsubsection{\emph{\textbf{\uline{Region 3}:}}~~$\Delta_1<\Delta<\Delta_2$,~\:$|\Delta-\Delta_i|\gg(\Upsilon\dot{\Delta})^{1/2}\ (i=1,2)$}
% \vspace{5pt}
% \noindent\uline{\textbf{Region 3}}: $\Delta_1<\Delta<\Delta_2$, $|\Delta-\Delta_i|\gg(\Upsilon\dot{\Delta})^{1/2}\ (i=1,2)$\\[0.2em]
The above analysis indicates that as the solution leaves Region 2, Eq.~\eqref{eqn:SM_rampode_expandF} reduces to a dominant balance between the damping and linear terms; this same balance is evident in the numerical results shown in Fig.~\ref{fig:SM_overdamped_terms}(b). In Region 3, Eq.~\eqref{eqn:SM_rampode_expandF} then becomes 
\begin{equation}
    \Upsilon\dot{\Delta}\d{Y}{\Delta} \sim Q(\Delta)Y,
    \label{eqn:SM_OD_rampode_expand3}
\end{equation}
with neglected terms
\begin{equation}
    O\left(\dot{\Delta}^2\dd{Y}{\Delta},\Phi,Y^3,\Phi Y^2,Y^5\right).
    \label{eqn:SM_OD_rampode_neglected3}
\end{equation}
Assuming for now that the neglected terms are asymptotically small, the general solution of Eq.~\eqref{eqn:SM_OD_rampode_expand3} is
\begin{equation}
    Y(\Delta)\sim d\exp\left[\frac{1}{\Upsilon\dot{\Delta}}\int_{\Delta_1}^{\Delta}Q(\xi)\,\id\xi\right],  \label{eqn:SM_OD_sol3_general}
\end{equation}
where $d$ is a constant. Using Eqs.~\eqref{eqn:SM_defDeltai} and \eqref{eq:SM_force_expansion}, we evaluate the integral appearing in the exponential term:
\begin{equation}
    \int_{\Delta_1}^{\Delta}Q(\xi)\,\id\xi=\int_{\left(1-\sqrt{1-4\Lambda}\right)/2}^{\Delta}\frac{2\left(\xi-\xi^2-\Lambda\right)}{(1-\xi)^2}\id\xi=2 \left\{1-\Delta-\sqrt{1-4\Lambda}-\frac{\Lambda}{1-\Delta}+\log \left[\frac{1+\sqrt{1-4\Lambda}}{2(1-\Delta)}\right]\right\}. \label{eqn:SM_OD_intQ_indef}
\end{equation}
Similar to the underdamped case, even though the integral can be evaluated exactly, what is more useful for what follows are its expansions near $\Delta_1$ and $\Delta_2$. These can be obtained directly by expanding \eqref{eqn:SM_OD_intQ_indef}, or by substituting the expansions of $Q(\Delta)$ from Eq.~\eqref{eqn:SM_expandQR} then performing the integration; the result is
\begin{equation}
    \int_{\Delta_1}^{\Delta}Q(\xi)\,\id\xi\, \sim\:\begin{cases} -C_1(\Delta-\Delta_1)^2/2 \quad &\mathrm{as} \quad \Delta\searrow\Delta_1, \\ 4\left[\tanh^{-1}\left(\sqrt{1-4\Lambda}\right)-\sqrt{1-4\Lambda}\right]-C_2(\Delta_2-\Delta)^2/2 \quad &\mathrm{as} \quad \Delta\nearrow\Delta_2,\end{cases}
    \label{eqn:SM_OD_intQ_asymp}
\end{equation}
where, for the lower expression, we have used the identity $\tanh^{-1}x\equiv(1/2)\log{[(1+x)/(1-x)]}$.

To determine the matching constant $d$, we substitute the expansion in Eq.~\eqref{eqn:SM_OD_intQ_asymp} for $\Delta\searrow\Delta_1$ into Eq.~\eqref{eqn:SM_OD_sol3_general}, which yields
\begin{equation*}
    Y(\Delta)\sim d\exp\left[\frac{-C_1}{2\Upsilon\dot{\Delta}}\left(\Delta-\Delta_1\right)^2\right] \quad \mathrm{as} \quad \Delta\searrow\Delta_1.
\end{equation*}
Comparing with Eq.~\eqref{eqn:SM_OD_exitpitchfork1}, we obtain perfect matching at the boundary between Region 2 and Region 3 when
\begin{equation*}
    d = \frac{2\sqrt{2\pi}\Delta_1\Phi}{(-C_1\Upsilon\dot{\Delta})^{1/2}}.
\end{equation*}
The leading order solution \eqref{eqn:SM_OD_sol3_general} in Region 3 is therefore
\begin{equation}
    Y(\Delta)\sim \frac{2\sqrt{2\pi}\Delta_1\Phi}{(-C_1\Upsilon\dot{\Delta})^{1/2}}\exp\left[\frac{1}{\Upsilon\dot{\Delta}}\int_{\Delta_1}^{\Delta}Q(\xi)\,\id\xi\right]. \label{eqn:SM_OD_sol3}
\end{equation}

To determine when Eq.~\eqref{eqn:SM_OD_sol3} loses asymptotic validity, we substitute the expansion in Eq.~\eqref{eqn:SM_OD_intQ_asymp} for $\Delta\nearrow\Delta_2$ into \eqref{eqn:SM_OD_sol3} to obtain
\begin{equation}
    Y(\Delta)\sim \frac{2\sqrt{2\pi}\Delta_1\Phi}{(-C_1\Upsilon\dot{\Delta})^{1/2}}\exp\left\{\frac{4\left[\tanh^{-1}\left(\sqrt{1-4\Lambda}\right)-\sqrt{1-4\Lambda}\right]}{\Upsilon\dot{\Delta}}-\frac{C_2}{2\Upsilon\dot{\Delta}}(\Delta_2-\Delta)^2\right\} \quad \mathrm{as} \quad \Delta\nearrow\Delta_2. \label{eqn:SM_OD_sol3_asymp}
\end{equation}
We now make the same argument as in the underdamped case (see the discussion above Eq.~\ref{eqn:SM_Phiscaling}): if the system is near the bridging threshold, $Y(\Delta)$ must be \textit{algebraically} small in the vicinity of the second pitchfork bifurcation (i.e., $Y$ is much smaller than unity but not exponentially small as $\Upsilon\dot{\Delta}\to 0$). From the expansion in Eq.~\eqref{eqn:SM_OD_sol3_asymp}, we must therefore have
\begin{equation}
    \frac{\Phi}{(\Upsilon\dot{\Delta})^{1/2}}\exp\left\{\frac{4\left[\tanh^{-1}\left(\sqrt{1-4\Lambda}\right)-\sqrt{1-4\Lambda}\right]}{\Upsilon\dot{\Delta}}\right\} = O\left[\left(\Upsilon\dot{\Delta}\right)^{\beta}\right], \label{eqn:SM_OD_Phiscaling}
\end{equation}
for some exponent $\beta>0$. Because $\tanh^{-1}x>x$ for $0<x<1$, the argument of the exponential term is positive for $0<\Lambda<1/4$; Eq.~\eqref{eqn:SM_Phiscaling} then implies that $\Phi$ is exponentially small, as was assumed earlier. Inserting \eqref{eqn:SM_OD_Phiscaling} into Eq.~\eqref{eqn:SM_OD_sol3_asymp} implies that $Y(\Delta)=O[(\Upsilon\dot{\Delta})^{\beta}]$ as $\Delta\nearrow\Delta_2$; using $Q(\Delta)=O(\Delta_2-\Delta)$ and $R(\Delta)=O(1)$, the ratio of the neglected cubic term in Eq.~\eqref{eqn:SM_OD_rampode_neglected3} to $Q(\Delta)Y$ is
\begin{equation*}
    \frac{R(\Delta)Y^3}{Q(\Delta)Y} = O\left[\left(\Upsilon\dot{\Delta}\right)^{2\beta}\left(\Delta_2-\Delta\right)^{-1}\right] \quad \mathrm{as} \quad \Delta\nearrow\Delta_2.
\end{equation*}
Setting this to be $O(1)$, we find that the cubic term is no longer negligible when $\Delta_2-\Delta=O[(\Upsilon\dot{\Delta})^{2\beta}]$. Below, we will show that the exponent $\beta=1/4$.
% \mg{Check other neglected terms remain asymptotically small}

\subsubsection{\emph{\textbf{\uline{Region 4}:}}~~$|\Delta-\Delta_2|=O[(\Upsilon\dot{\Delta})^{1/2}]$}
The above analysis indicates that cubic term becomes important again when the system is near the second pitchfork bifurcation, $\Delta_2$. Equation~\eqref{eqn:SM_rampode_expandF} can be expanded in the same way as in the underdamped case, to obtain Eq.~\eqref{eqn:SM_rampode_expand4} with neglected terms \eqref{eqn:SM_rampode_neglected4}. We now consider the damping term in place of the inertia term, which we balance with both the linear and cubic terms in Eq.~\eqref{eqn:SM_rampode_expand4}. This balance is achieved by introducing another set of variables, $(\zeta,\mathfrak{Y})$, which are $O(1)$ in Region 4 and defined by
\begin{equation}
    \Delta = \Delta_2 + \left(\frac{\Upsilon\dot{\Delta}}{C_2}\right)^{1/2}\zeta, \qquad Y = \frac{(C_2\Upsilon\dot{\Delta})^{1/4}}{D_2^{1/2}}\mathfrak{Y}. \label{eqn:SM_defn_zetaYfrak}
\end{equation}
We conclude that the width of Region 4 must be $O[(\Upsilon\dot{\Delta})^{1/2}]$ as $\Upsilon\dot{\Delta}\to0$. Because the boundary of Region 3 matches directly into Region 4 (see below), Region 3 must break down when $\Delta_2-\Delta=O[(\Upsilon\dot{\Delta})^{1/2}]$; comparing with $\Delta_2-\Delta=O[(\Upsilon\dot{\Delta})^{2\beta}]$ gives $\beta=1/4$, as was reported above.

Substituting Eq.~\eqref{eqn:SM_defn_zetaYfrak} into Eq.~\eqref{eqn:SM_rampode_expand4}, we find that the inertia term, imperfection term and all terms in \eqref{eqn:SM_rampode_neglected4} are indeed negligible under the assumptions made earlier (i.e., that $\dot{\Delta}^{1/3}\ll\Upsilon\ll\dot{\Delta}^{-1}$ and $\Phi$ is exponentially small). 
% \mg{To check} 
To leading order, Eq.~\eqref{eqn:SM_rampode_expand4} then simplifies to
\begin{equation}
    \d{\mathfrak{Y}}{\zeta} \sim -\zeta\mathfrak{Y}+\mathfrak{Y}^3,\label{eqn:SM_OD_rampode_expand4_red}
\end{equation}
which we recognize as the normal form for overdamped (first-order) dynamics near a sub-critical pitchfork bifurcation with linear ramping. The general (positive) solution of Eq.~\eqref{eqn:SM_OD_rampode_expand4_red} satisfying $\mathfrak{Y}\to0$ as $\zeta\to-\infty$, as required for matching, is
\begin{equation}
    \mathfrak{Y}(\zeta) = \frac{e^{-\zeta^2/2}}{\sqrt{\mathfrak{Y}_0^{-2}-\sqrt{\pi}\erf{\zeta}}}, \label{eqn:SM_OD_sol4_general}
\end{equation}
where $\mathfrak{Y}_0=\mathfrak{Y}(0)$. Using $\erf{\zeta}\to-1$ as $\zeta\to-\infty$, Eqs.~\eqref{eqn:SM_defn_zetaYfrak} and \eqref{eqn:SM_OD_sol4_general} imply the following asymptotic behavior as the solution enters Region 4:
\begin{equation*}
    Y(\Delta) \sim \frac{(C_2\Upsilon\dot{\Delta})^{1/4}}{[D_2(\mathfrak{Y}_0^{-2}+\sqrt{\pi})]^{1/2}}\exp\left[-\frac{C_2}{2\Upsilon\dot{\Delta}}\left(\Delta_2-\Delta\right)^2\right] \quad \mathrm{as} \quad (\Upsilon\dot{\Delta})^{-1/2}\left(\Delta-\Delta_2\right)\to-\infty.
\end{equation*}
This agrees exactly with Eq.~\eqref{eqn:SM_OD_sol3_asymp} when
\begin{equation}
    \frac{2\sqrt{2\pi}\Delta_1\Phi}{(-C_1\Upsilon\dot{\Delta})^{1/2}}\exp\left[\frac{4\left(\tanh^{-1}\sqrt{1-4\Lambda}-\sqrt{1-4\Lambda}\right)}{\Upsilon\dot{\Delta}}\right] = \frac{(C_2\Upsilon\dot{\Delta})^{1/4}}{[D_2(\mathfrak{Y}_0^{-2}+\sqrt{\pi})]^{1/2}}. \label{eqn:SM_OD_sol4_matching}
\end{equation}

Equation \eqref{eqn:SM_OD_sol4_matching} allows the constant $\mathfrak{Y}_0$ to be determined in terms of $\Phi$, $\Upsilon$, $\dot{\Delta}$ and $\Lambda$ (via the constants $\Delta_1$, $C_1$, $C_2$ and $D_2$). However, this is not necessary: we can formulate the bridging threshold independently in terms of $\mathfrak{Y}_0$, then use the matching condition \eqref{eqn:SM_OD_sol4_matching} with this critical $\mathfrak{Y}_0$ to calculate the corresponding imperfection, $\Phi_c$. This is similar to the underdamped analysis, where the critical value of the relevant matching parameter $c$ was found to be $\sqrt{2}$; recall the discussion following Eq.~\eqref{eqn:SM_solncmatch}.

\subsubsection{Calculation of bridging threshold}
\begin{figure}
\centering
\includegraphics[width=0.7\linewidth]{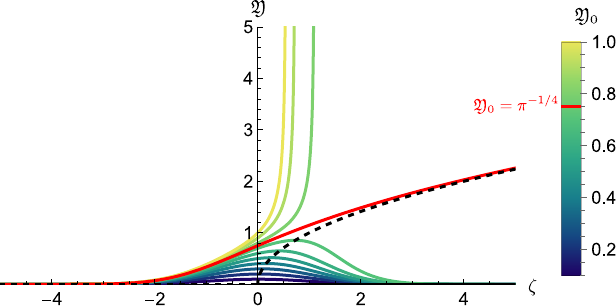}
\caption{Leading order solution in the vicinity of the second pitchfork bifurcation (Region 4) for overdamped dynamics. We plot trajectories using Eq.~\eqref{eqn:SM_OD_sol4_general}  for different values of $\mathfrak{Y}(0)=\mathfrak{Y}_0$ (colored curves; see colorbar). The critical trajectory with $\mathfrak{Y}_0=\pi^{-1/4}$ separating bridging/non-bridging behavior is plotted as a red curve. Also shown are the equilibrium solutions of Eq.~\eqref{eqn:SM_OD_rampode_expand4_red} (solid/dashed black curves).}
\label{fig:SM_overdamped_capture}
\end{figure}

Unlike the underdamped case, we now have the benefit of an analytical solution \eqref{eqn:SM_OD_sol4_general} in Region 4, from which the bridging threshold can be readily inferred. As $\zeta$ increases, we note that $\erf{\zeta}$ increases monotonically with $\erf{\zeta}\to 1$ as $\zeta\to\infty$. Looking at the denominator in the solution \eqref{eqn:SM_OD_sol4_general}, the term inside the square root then \textit{decreases} monotonically and approaches $(\mathfrak{Y}_0^{-2}-\sqrt{\pi})$ as $\zeta\to\infty$. We therefore have the following cases:
\begin{itemize}
    \item If $\mathfrak{Y}_0<\pi^{-1/4}$ (so $\mathfrak{Y}_0^{-2}-\sqrt{\pi}>0$), then the denominator in Eq.~\eqref{eqn:SM_OD_sol4_general} remains positive as $\zeta\to\infty$. The decaying exponential term in the numerator implies that $\mathfrak{Y}\to 0$; in fact,
    \begin{equation*}
        \mathfrak{Y}(\zeta) \sim \frac{e^{-\zeta^2/2}}{\sqrt{\mathfrak{Y}_0^{-2}-\sqrt{\pi}}} \quad \mathrm{as} \quad \zeta\to\infty.
    \end{equation*}
    The system decays to the primary equilibrium branch and hence bridging is expected to occur.
    \item If $\mathfrak{Y}_0 > \pi^{-1/4}$ (so $\mathfrak{Y}_0^{-2}-\sqrt{\pi}<0$), then the denominator in Eq.~\eqref{eqn:SM_OD_sol4_general} equals zero at $\zeta_b=\erf^{-1}{(\mathfrak{Y}_0^{-2}/\sqrt{\pi})}$ where $0<\zeta_b<\infty$. Because the numerator remains finite, $\mathfrak{Y}$ blows up at positive infinity as $\zeta\nearrow\zeta_b$. In fact, using the Taylor expansion of $\erf\zeta$ near $\zeta=\zeta_b$, we have the asymptotic behavior
    \begin{equation*}
        \mathfrak{Y}(\zeta)\sim\frac{1}{\sqrt{2\left(\zeta_b-\zeta\right)}} \quad \mathrm{as} \quad \zeta\nearrow\zeta_b.
    \end{equation*}
    While the solution \eqref{eqn:SM_OD_sol4_general} will lose asymptotic validity once $\mathfrak{Y}$ grows sufficiently large, we expect that the system approaches the buckled solution branch and hence that bridging does not occur.
    \item If $\mathfrak{Y}_0 = \pi^{-1/4}$ (so $\mathfrak{Y}_0^{-2}=\sqrt{\pi}$), then the denominator in Eq.~\eqref{eqn:SM_OD_sol4_general} tends to zero as $\zeta\to\infty$. Expanding for $\zeta\to\infty$ shows that the solution asymptotically approaches the unstable equilibrium branch:
        \begin{equation*}
        \mathfrak{Y}(\zeta) \sim \sqrt{\zeta} \quad \mathrm{as} \quad \zeta\to\infty.
    \end{equation*}
\end{itemize}
Trajectories $\mathfrak{Y}(\zeta)$ for different values of $\mathfrak{Y}_0$ are plotted as colored curves in Fig.~\ref{fig:SM_overdamped_capture}. The different behaviors as $\zeta\to\infty$, as described above, are clearly evident. In particular, the critical trajectory with $\mathfrak{Y}_0 = \pi^{-1/4}\approx0.75$ is superimposed as a red curve.

At the bridging threshold, $\Phi=\Phi_c$, setting $\mathfrak{Y}_0=\pi^{-1/4}$ in the matching condition \eqref{eqn:SM_OD_sol4_matching} and solving for $\Phi_c$ gives
\begin{align}
    \Phi_c = A^{\mathrm{OD}}\left(\Upsilon\dot{\Delta}\right)^{3/4}\exp\left(-\frac{B^{\mathrm{OD}}}{\Upsilon\dot{\Delta}}\right), \label{eq:SM_Phi_over}
\end{align}
for constants $A^{\mathrm{OD}}=A^{\mathrm{OD}}(\Lambda)$ and $B^{\mathrm{OD}}=B^{\mathrm{OD}}(\Lambda)$:
\begin{equation}
    A^{\mathrm{OD}} = \frac{(-C_1)^{1/2}C_2^{1/4}}{4\pi^{3/4}D_2^{1/2}\Delta_1} = \frac{\sqrt{3}(1-4\Lambda)^{3/8}}{2^{1/4}\pi^{3/4}\left(1+\sqrt{1-4\Lambda}\right) \sqrt{1+4\sqrt{1-4\Lambda}}}, \qquad
    B^{\mathrm{OD}} = 4\left[\tanh^{-1}\left(\sqrt{1-4\Lambda}\right)-\sqrt{1-4\Lambda}\right]. \label{eqn:SM_AB_OD}
\end{equation}
This result is summarized in Eq.~\eqref{eq:Phi_over} in the main text. Because $B^{\mathrm{OD}} > 0$ for $0<\Lambda<1/4$, we may verify our earlier assumption that $\Phi_c$ is exponentially small as $\Upsilon\dot{\Delta}\to0$.

\subsubsection{Numerical verification}
\begin{figure}[!htbp]
\centering
\includegraphics[scale=0.4]{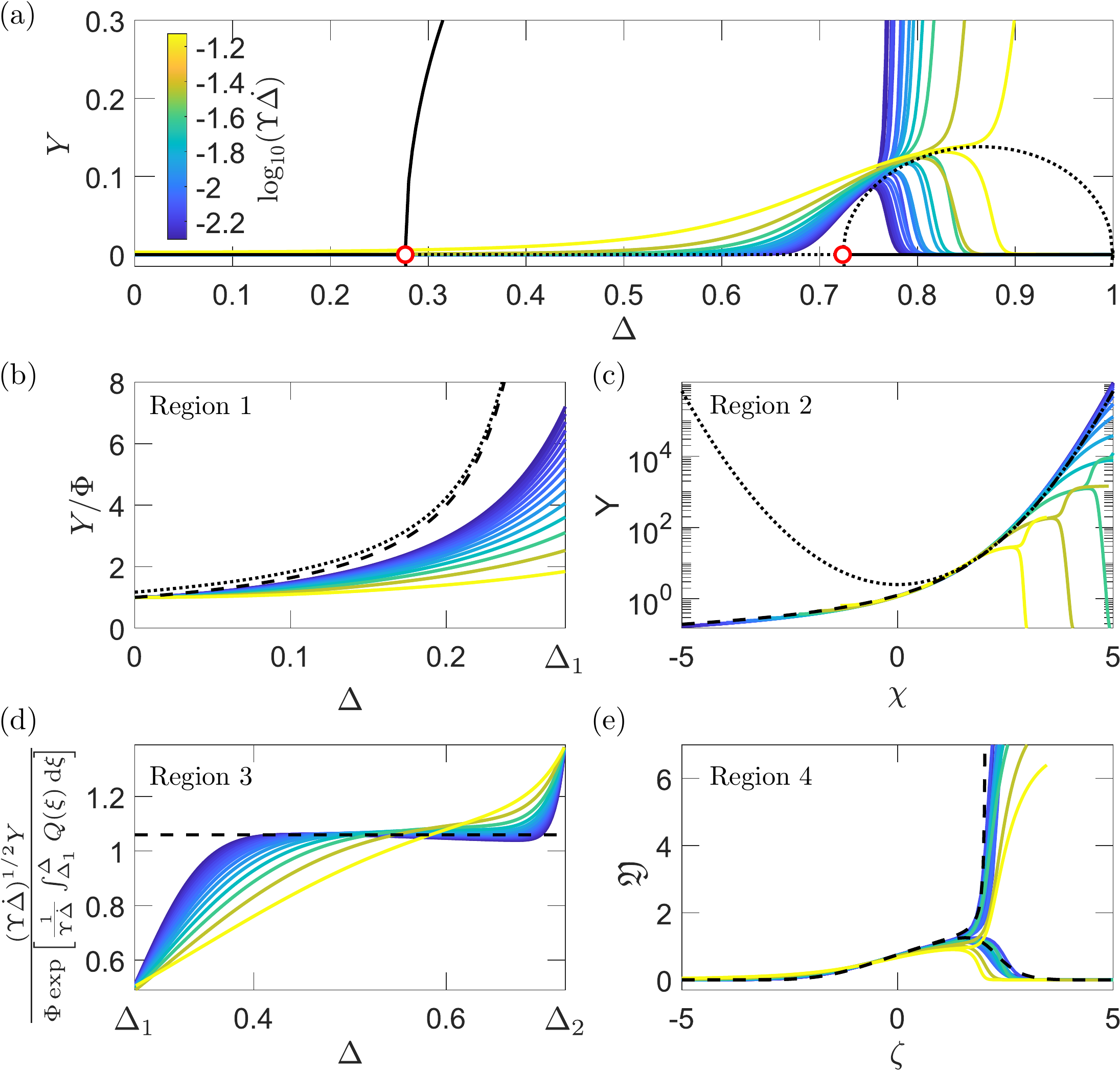}
\caption{Comparison between numerical trajectories and the asymptotic solution for overdamped dynamics just above/below the bridging threshold ($\Lambda=0.2$, $\Upsilon=20$). (a) Raw numerical trajectories $Y(\Delta)$ with $\Phi=0.999\Phi_c(\dot{\Delta})$ and $\Phi=1.001\Phi_c(\dot{\Delta})$ for various values of $\dot{\Delta}$ with $\Upsilon\dot{\Delta}\ll1$ (colored curves; see colorbar). These trajectories are re-scaled in each of panels (b)--(e). Also plotted are the equilibrium solutions for $\Phi=0$ (solid/dotted black curves) and the pitchfork bifurcations $\Delta=\Delta_i$ ($i=1,2$) (red circles). (b) Region 1: plotting $Y/\Phi$ as a function of $\Delta$. Superimposed are the leading-order solution \eqref{eqn:SM_sol1} (black dashed curve) and its limiting behavior \eqref{eqn:SM_sol1_asymp} as $\Delta\nearrow\Delta_1$ (black dotted curve). (c) Region 2: plotting $\mathsf{Y}=(-C_1\Upsilon\dot{\Delta})^{1/2}Y/(2\Delta_1\Phi)$ as a function of $\chi=(-\Upsilon\dot{\Delta}/C_1)^{-1/2}(\Delta-\Delta_1)$. Also shown are the leading-order solution \eqref{eqn:SM_OD_sol2} (black dashed curve) and its limiting behavior $\mathsf{Y}(\chi)\sim\sqrt{2\pi}e^{\chi^2/2}$ as $\chi\to\infty$ (black dotted curve). (d) Region 3: re-scaling $Y$ according to the WKB solution \eqref{eqn:SM_OD_sol3} (black dashed curve). (e) Region 4: plotting $\mathfrak{Y}=D_2^{1/2}Y/(C_2\Upsilon\dot{\Delta})^{1/4}$ as a function of $\zeta=(\Upsilon\dot{\Delta}/C_2)^{-1/2}(\Delta-\Delta_2)$. Also shown are the leading-order solutions \eqref{eqn:SM_OD_sol4_general} where, from the matching condition \eqref{eqn:SM_OD_sol4_matching}, $\mathfrak{Y}_0/\pi^{-1/4}=(\Phi/\Phi_c)/\sqrt{2-(\Phi/\Phi_c)^2}$ with $\Phi/\Phi_c=0.999$ and $1.001$ (black dashed curves).}
\label{fig:SM_OverdampedTrussCompareAsymp}
\end{figure}

The asymptotic prediction \eqref{eq:SM_Phi_over} is in excellent agreement with numerical results in the overdamped limit; recall Fig.~\ref{fig:SM_trussunderoverdamped}(f) and Fig.~\ref{fig:SM_comparescaling}. To further test our asymptotic analysis, as in the underdamped case, we compare the leading order solution in each region with numerical solutions of the full system. Again, we focus on the behavior just above ($\Phi=1.001\,\Phi_c$) and below ($\Phi=0.999\,\Phi_c$) the bridging threshold for different ramping rates; corresponding numerical trajectories are shown in Fig.~\ref{fig:SM_OverdampedTrussCompareAsymp}(a). Figure~\ref{fig:SM_OverdampedTrussCompareAsymp}(b)--(e) confirm that, when these trajectories are re-scaled according to the leading order solution in each Region 1--4, they collapse onto the leading order solution (black dashed curve) as $\Upsilon\dot{\Delta}$ decreases.

\subsection{Summary and discussion}
We have shown that, in the limit of a small ramping rate, the trajectory $Y(\Delta)$ exhibits a complex solution structure as the dimensionless end-shortening $\Delta$ varies. This structure consists of five asymptotic regions over the physical range $0\leq\Delta<1$: three regions of $O(1)$ width, separated by two narrow interior layers centered on each pitchfork bifurcation. Each of these regions is characterized by a different dominant balance between the terms in Eq.~\eqref{eqn:SM_rampode_expandF}. In the underdamped limit, corresponding to $\Upsilon\ll\dot{\Delta}^{1/3}\ll1$, the interior layers have width $O(\dot{\Delta}^{2/3})\ll1$ as $\dot{\Delta}\to 0$. In the overdamped limit, for which $\dot{\Delta}^{1/3}\ll\Upsilon\ll\dot{\Delta}^{-1}$, the layers instead have width $O[(\Upsilon\dot{\Delta})^{1/2}]\ll1$ as $\Upsilon\dot{\Delta}\to 0$. These different scalings arise due to the different order of the derivative which enters the dominant balance near each pitchfork bifurcation: first order for overdamped dynamics, and second order for underdamped dynamics. In either case, we found the leading order solution in each region by matching backwards in $\Delta$. By determining whether the solution grows or decays in amplitude as it leaves the vicinity of the second pitchfork bifurcation (Region 4), we were able to formulate simple analytical expressions for the threshold imperfection angle, $\Phi_c(\dot{\Delta})$, at which bridging occurs: these are Eq.~\eqref{eq:SM_Phi_under} (underdamped limit) and Eq.~\eqref{eq:SM_Phi_over} (overdamped limit). These expressions, which predict both the scaling form of $\Phi_c(\dot{\Delta})$ and the dimensionless pre-factors involved, are in excellent agreement with numerical solutions (Fig.~\ref{fig:SM_trussunderoverdamped}b,d,f, Fig.~\ref{fig:SM_comparescaling}, and Fig.~\ref{fig:trussunderdamped}b of the main text).

Interestingly, Eqs.~\eqref{eq:SM_Phi_under} and \eqref{eq:SM_Phi_over} do not involve the constant $D_1$, the coefficient of the cubic term $Y^3$ in the normal form expansion of $F$ near $\Delta=\Delta_1$: the pre-factors $A^{\mathrm{UD}}$ (Eq.~\ref{eqn:SM_AB_UD}) and $A^{\mathrm{OD}}$ (Eq.~\ref{eqn:SM_AB_OD}) depend only on the constants $C_1$, $C_2$ and $D_2$. Indeed, our scaling analysis and the numerical results in Figs.~\ref{fig:SM_underdamped_terms} and \ref{fig:SM_overdamped_terms} indicate that the cubic term is not important until the system is near the second pitchfork bifurcation, $\Delta=\Delta_2$. Thus, the leading order solutions in Regions $1$--$4$ do not depend on whether the first pitchfork bifurcation is supercritical ($D_1<0$, attained for $0<\Lambda<15/64$) or subcritical ($D_1>0$, attained for $15/64<\Lambda<1/4$). 

Taking this line of thought further, we also expect that our analysis applies equally to the scenario where the primary equilibrium branch first loses stability at a transcritical bifurcation rather than a pitchfork bifurcation. This is because the associated normal forms for these bifurcation types differ only in the form of the nonlinear term --- $Y^2$ for the transcritical bifurcation compared to $Y^3$ for the pitchfork bifurcation --- which are both negligible compared to the linear term. More specifically, if the bifurcation at $\Delta=\Delta_1$ is transcritical, then Eq.~\eqref{eqn:SM_rampode_expand2}, the local expansion of Eq.~\eqref{eqn:SM_rampode_expandF} near $\Delta=\Delta_1$, will modify to
\begin{equation*}
    \dot{\Delta}^2\dd{Y}{\Delta}+\Upsilon\dot{\Delta}\d{Y}{\Delta} \sim A_1\Phi+A_2(\Delta-\Delta_1)Y-A_3Y^2,
\end{equation*}
for some $O(1)$ constants $A_1$, $A_2$, $A_3$. In the underdamped case, making the change of variables $(\Delta,Y)\to(\mu,\mathcal{Y})$ as before (Eq.~\ref{eqn:SM_defn_muYcal}), the relative size of quadratic term $A_3Y^2$ will be $O(\Phi\dot{\Delta}^{-4/3})$; in the overdamped case, changing variables $(\Delta,Y)\to(\chi,\mathsf{Y})$ as in Eq.~\eqref{eqn:SM_defn_chiYsf}, the relative size of quadratic term will be $O[\Phi(\Upsilon\dot{\Delta})^{-1}]$. In either case, the quadratic term is negligible whenever $\Phi$ is exponentially small. Thus, we expect that the scaling laws in Eqs.~\eqref{eq:SM_Phi_under} and \eqref{eq:SM_Phi_over} will also apply to this scenario.

\section{Discrete simulation} \label{sec:SM_simulation}
In this section, we present a discrete numerical simulation for the dynamic elastic beam and ribbon systems.
Here, we use the discrete elastic rod (DER) algorithm to capture the geometrically nonlinear deformations of an elastic ribbon \cite{bergou2008discrete,tong2026discrete,huang2026tutorial}.
To capture its geometrically nonlinear configuration, the continuous ribbon is discretized into $ N $ nodes,
\begin{equation}
\left[ \mathbf{x}_{0}, \mathbf{x}_{1}, ..., \mathbf{x}_{i}, ..., \mathbf{x}_{N-1} \right], \; \mathrm{with} \; i \in [0, N-1],
\end{equation}
which leads to $ N - 1 $ edges, 
\begin{equation}
\left[ \mathbf{e}^{0}, \mathbf{e}^{1}, ..., \mathbf{e}^{N-2} \right],
\end{equation}
where 
\begin{equation}
\mathbf{e}^{i} = \mathbf{x}_{i+1} - \mathbf{x}_{i}, \; \mathrm{with} \; i \in [0, \ldots, N-2].
\end{equation}
Hereafter, subscripts are adopted for the quantities associated with nodes, e.g., $\mathbf x_i$, and superscripts are for the quantities associated with edges, e.g., $\mathbf e^i$.
Each edge, $ \mathbf{e}^{i} $, has an orthonormal adapted reference frame, $\left\{\mathbf{d}^{i}_{1}, \mathbf{d}^{i}_{2}, \mathbf{d}^{i}_{3} \right\}$, together with a material frame,
$ \left\{\mathbf{m}^{i}_{1}, \mathbf{m}^{i}_{2}, \mathbf{m}^{i}_{3} \right\}$,
and both of them share the tangential director, 
\begin{equation}
\mathbf{d}^{i}_{3} \equiv \mathbf{m}^{i}_{3}  = \frac {\mathbf e^i}  {|| \mathbf e^i ||}.
\end{equation}
The rotational difference between two frames along the tangential director is denoted by $\theta^{i}$.
Nodal positions and twist angles constitute a $ 4N-1 $  degree-of-freedom (DOF) vector,  
\begin{equation}
\label{eq:dof}
\mathbf{q} = \left[\mathbf{x}_{1}, \theta^{1}, \mathbf{x}_{2}, ..., \mathbf{x}_{N-1}, \theta^{N-1}, \mathbf{x}_{N} \right],
\end{equation}
to describe the configuration of the ribbon.
The strains of a deformed rod comprise three parts: stretching, bending, and twisting.
The discrete stretching strain of the $i$-th edge, $ \mathbf{e}^{i} $, can be evaluated as
\begin{equation}
\varepsilon^i = \frac{|| \mathbf e^i ||}{|| \hat{\mathbf{e}}^i ||} -1.
\label{eq:StrechingStain}
\end{equation}
Similarly, we use 
\begin{equation}
\Delta \hat{l}_i =  \frac{1} {2} ( || \hat{\mathbf{e}}^i || + || \hat{\mathbf{e}}^{i-1}|| ) 
\end{equation}
as the Voronoi length associated with the $i$-th node.
The bending curvature distribution can be evaluated by the curvature binormal that measures the misalignment between two consecutive edges at $\{ \mathbf{x}_{i-1}, \mathbf{x}_{i}, \mathbf{x}_{i+1} \}$ \cite{bergou2008discrete, huang2026tutorial},
\begin{equation}
\begin{aligned}
\kappa_{1,i} & =  \frac { {\left( \mathbf m_2^{i-1} + \mathbf m_2^i \right) } } {\Delta \hat{l}_i } \cdot \frac {\left( \mathbf{e}^{i-1} \times \mathbf{e}^{i} \right) }  { || \mathbf{e}^{i-1} || \cdot || \mathbf{e}^{i} || + ||\mathbf{e}^{i-1} \cdot \mathbf{e}^{i}|| } \\
\kappa_{2,i} & = - \frac { {\left( \mathbf m_1^{i-1} + \mathbf m_1^i \right) } } {\Delta \hat{l}_i } \cdot \frac {\left( \mathbf{e}^{i-1} \times \mathbf{e}^{i} \right) }  { || \mathbf{e}^{i-1} || \cdot || \mathbf{e}^{i} || + ||\mathbf{e}^{i-1} \cdot \mathbf{e}^{i}|| },
\end{aligned}
\label{eq:bendingStrain}
\end{equation}
The twisting strain distribution at the $i$-th node is measured as,
\begin{equation}
\kappa_{3,i} = \frac  {({ \theta^{i} - \theta^{i-1} + {m}_{i}^{\mathrm{ref}} } )} {\Delta \hat{l}_i } ,
\label{eq:TwistingCurvature}
\end{equation}
where $ {m}_{i}^{\mathrm{ref}} $ is the reference twist associated with the reference frame and can be computed from a parallel transport via time marching \cite{huang2026tutorial}.
%s
The total elastic potentials of a rod system are the sum of the stretching, bending, and twisting, expressed in its discretized form in terms of the DOF vector $\mathbf{q}$, as
\begin{equation}
E^{\mathrm{ela}} = E_{\mathrm{s}} + E_{\mathrm{b}} + E_{\mathrm{t}},
\end{equation}
where
\begin{equation}
\begin{aligned}
E_{\mathrm{s}} &=  \sum_{i=1}^{N-1} \frac{1}{2}EA \left( \varepsilon^i \right)^2 || \hat{\mathbf{e}}^i ||, \\
E_{\mathrm{b}} &= \sum_{i=1}^{N} \frac{1}{2}  {EI}_{1}  (\kappa_{1,i})^2  \Delta \hat{l}_i + \sum_{i=1}^{N} \frac{1}{2}  {EI}_{2} (\kappa_{2,i})^2 \Delta \hat{l}_i , \\
E_{\mathrm{t}} &= \sum_{i=1}^{N} \frac{1}{2} {GJ} (\kappa_{3,i} )^2 {{\Delta \hat{l}_i} } .
\label{eq:discreteEnergies}
\end{aligned}
\end{equation}
The elastic forces (associated with nodal positions) and elastic moments (associated with the twist angles) are the negative gradients of total potentials,
\begin{equation}
\mathbf{F}^{\text{int}} = - \frac { \partial } {\partial \mathbf{q}} \left( E_s+E_b+E_t \right).
\label{elasticForceRod}
\end{equation}
Finally, the implicit Euler method is adopted to update the DOF vector ${\mathbf {q}}$ from time step $ t_{k} $ to $ t_{k+1} = t_{k} +  dt$ (in which $ dt $ is the time step size):
\begin{equation}
\begin{aligned}
{\mathbb{M}} \mathbf{\ddot{q}}(t_{k+1}) &+ {\mathbb{C}} \dot{\mathbf{q}}(t_{k+1}) -  {\mathbf{F}}^{\text{int}}(t_{k+1}) - {\mathbf{F}}^{\text{ext}}(t_{k+1})  = \mathbf{0}, \\ 
&{\mathbf{q}}(t_{k+1}) = {\mathbf{q}}(t_{k}) + \dot{\mathbf{q}}(t_{k+1})  dt, \\
& \dot{\mathbf{q}}(t_{k+1}) = \dot{\mathbf{q}}(t_{k}) + \mathbf{\ddot{q}}(t_{k+1})  dt,
\end{aligned}
\label{eq:NewmarkBeta}
\end{equation}
where $\mathbb{M}$ is the mass matrix and $\mathbb{C}$ is the damping matrix. 
Here, we use $\mathbb{C} = \omega \mathbb{M}$ for simplification, where $\omega$ is the damping coefficient.
The Newton-Raphson method is applied to solve this set of nonlinear equations of motion.

\section{Numerical results}
\label{sec:SM_numresults}

In this section, we present the results obtained from the DER-based numerical simulations.
We first introduce the numerical parameters and the normalization used in the simulations.
We then examine the mechanical response of both the beam and ribbon systems under static and dynamic loading.
The purpose of these numerical results is twofold.
First, we show that the pre-buckled beam and ribbon systems exhibit two sequential pitchfork bifurcations, between which the primary symmetric mode becomes unstable.
Second, we demonstrate that dynamic loading can delay the growth of the unstable symmetry-breaking mode, allowing the structure to traverse the statically unstable regime and recover the primary symmetric configuration.

\subsection{Numerical parameters}

The geometric and material parameters of the elastic strip are specified as follows: length $l = 1.0\,\mathrm{m}$, width $w = 20.0\,\mathrm{mm}$, thickness $b = 1.0\,\mathrm{mm}$, Young's modulus $E = 1.0\,\mathrm{GPa}$, and material density $\rho = 1000.0\,\mathrm{kg/m^3}$.
In the numerical simulations, we use $N=201$ vertices and a time step of $dt=1.0\,\mathrm{ms}$, following a convergence study.
The system is first subjected to an axial pre-compression $\delta l$.
For the planar beam, the subsequent midpoint loading is denoted by $\delta z$; for the ribbon, the transverse shear displacement is denoted by $\delta w$.
The loading speed is denoted by $v$.
To trigger symmetry breaking, a small rotational perturbation is imposed at one clamped boundary.
This perturbation serves as the initial geometric imperfection and is denoted by $\Psi$.
The characteristic time scale of the system is defined as
\begin{equation}
\tau = l^{2}\sqrt{\frac{\rho A}{EI}} .
\end{equation}
Accordingly, the dimensionless variables are introduced as
\begin{equation}
\delta {L} = \frac{\delta l}{l},
\qquad
\delta {Z} = \frac{\delta z}{l},
\qquad
\delta {W} = \frac{\delta w}{l},
\qquad
{V} = \frac{v\tau}{l},
\qquad
{\Omega} = \omega \tau .
\end{equation}

\subsection{Pre-buckled beam under midpoint compression}

We first consider a pre-buckled beam under midpoint loading.
The axial pre-compression is fixed at $\delta {L} = 0.5$, and the midpoint of the structure is displaced along the $z$ axis through a prescribed Dirichlet boundary condition.
To quantify the symmetry of the beam, we introduce the asymmetry ratio $\mathcal{H}$, defined as
\begin{equation}
\mathcal{H}
=
\int_{1/2}^{1} Z(s) \, ds
-
\int_{0}^{1/2} Z(s) \, ds ,
\end{equation}
where $Z=z/l$ is the dimensionless height of the beam and $s \in[0,1]$ is the normalized arc-length coordinate.
For a symmetric beam configuration, the two halves of the beam have identical integrated heights and therefore $\mathcal{H}=0$.
A non-zero value of $\mathcal{H}$ indicates that the deformation is biased toward one side and that the beam has entered an asymmetric buckling mode.

\begin{figure*}[h!]
\centering
\includegraphics[width=1.0\linewidth]{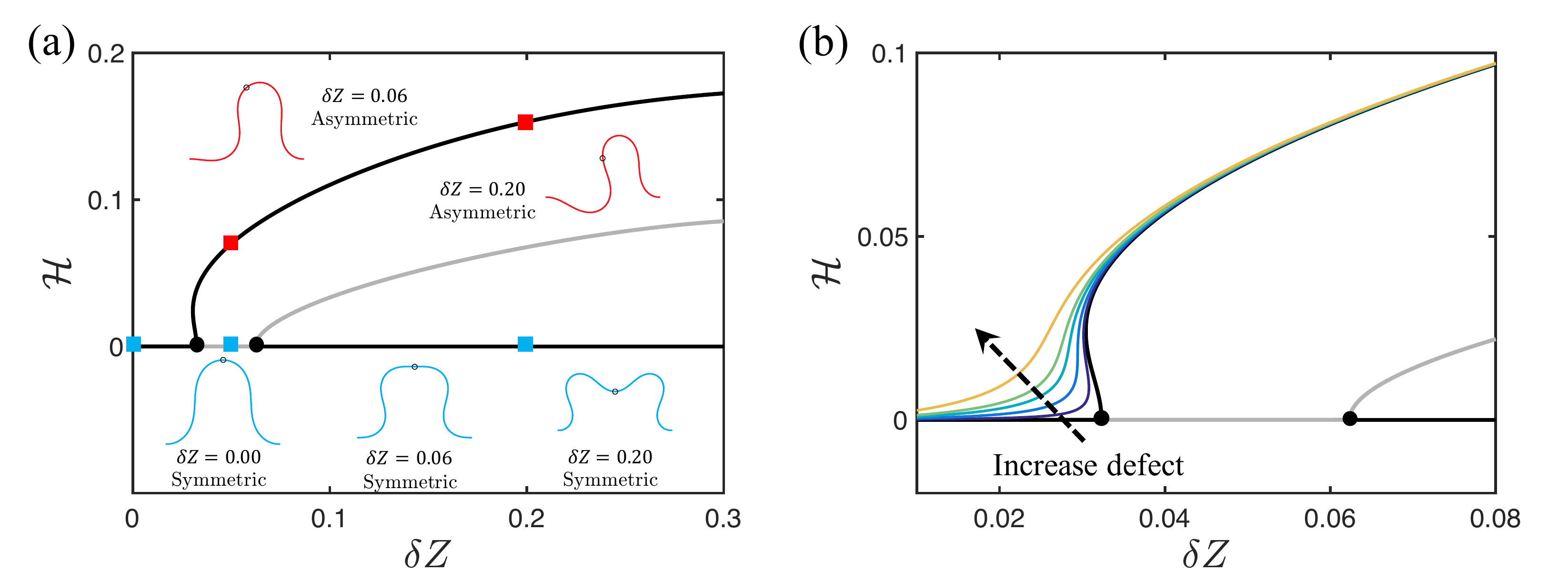}
\caption{
Static bifurcation of a pre-compressed beam under midpoint loading.
(a) Bifurcation diagram of the ideal beam system. The primary symmetric branch first loses stability through a pitchfork bifurcation, giving rise to two symmetry-related asymmetric branches. After the second pitchfork bifurcation, the primary symmetric branch regains stability.
(b) Bifurcation diagram of the beam system with an imposed rotational defect. The defect breaks the left--right symmetry and unfolds the ideal pitchfork bifurcation, thereby biasing the equilibrium path toward one asymmetric branch.
}
\label{fig:beam_static}
\end{figure*}

The static bifurcation diagram of the ideal beam is shown in Fig.~\ref{fig:beam_static}(a).
At a small midpoint displacement, the beam follows the primary symmetric equilibrium path, corresponding to $\mathcal{H}=0$.
As the midpoint displacement increases, this symmetric branch loses stability at the first pitchfork bifurcation point.
Beyond this point, the stable asymmetric branches emerge, representing the two equivalent symmetry-broken configurations of the beam.
The primary symmetric branch then remains unstable over an intermediate range of loading.
After the second pitchfork bifurcation point, the symmetric branch regains stability, indicating that the primary mode becomes dynamically accessible again if the system can pass through the unstable interval.
This static response, therefore, provides a mechanical setting in which mode selection is controlled by whether the system falls into the asymmetric branches or remains close to the primary symmetric path.
Figure~\ref{fig:beam_static}(b) shows the corresponding equilibrium response when a small rotational defect $\Psi$ is imposed at one clamped boundary.
The defect breaks the left--right symmetry of the ideal system and unfolds the pitchfork bifurcation.
As a result, the two symmetry-related asymmetric branches are no longer equivalent, and the response becomes biased toward the branch preferred by the imposed imperfection.
This defective case is important for the dynamic simulations because any real structure contains unavoidable geometric imperfections.
The numerical results, therefore, allow us to examine how the competition between imperfection growth and dynamic stabilization governs the final selected mode.

\begin{figure*}[h!]
\centering
\includegraphics[width=1.0\linewidth]{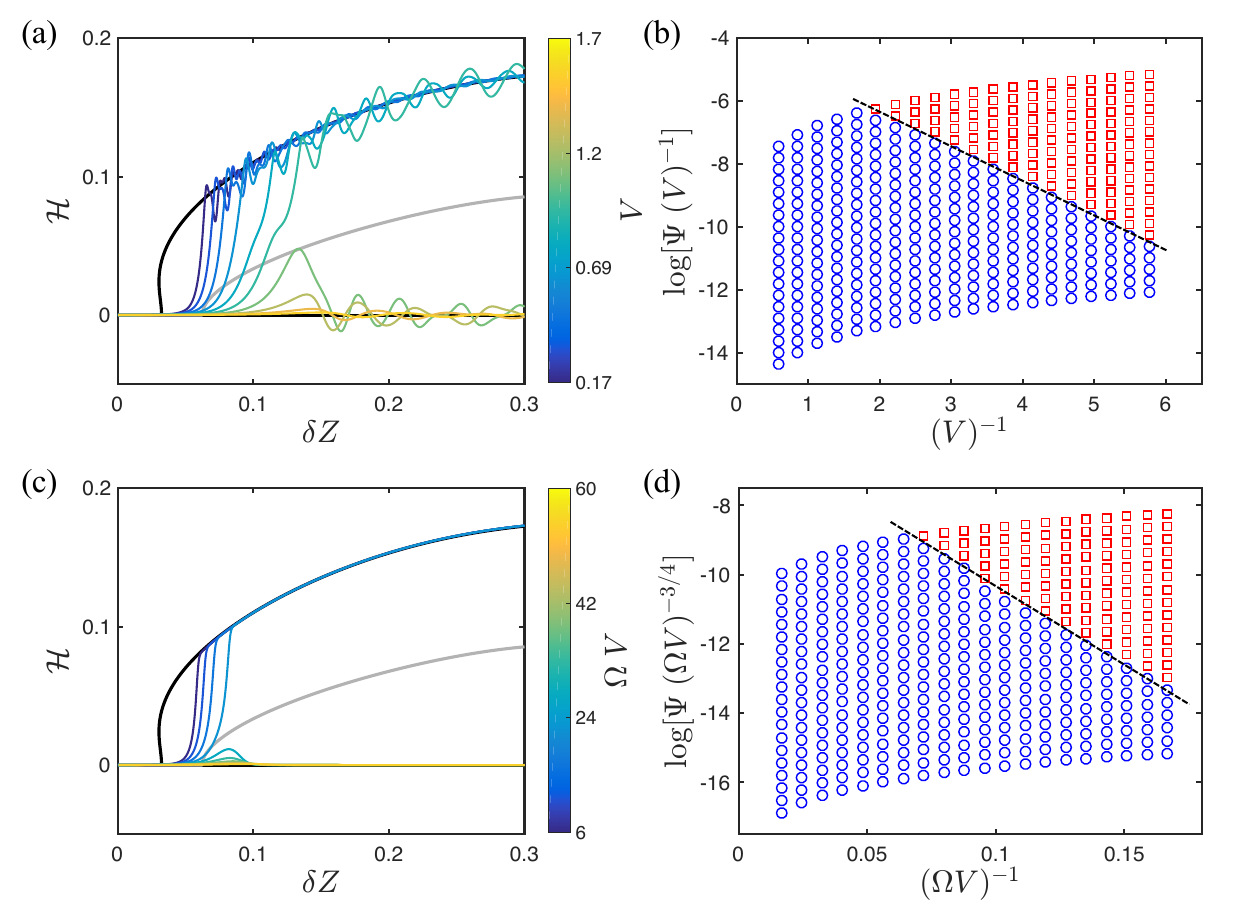}
\caption{
Dynamic bifurcation of a pre-compressed beam under midpoint loading.
(a) Dynamic trajectories in the underdamped regime, showing the asymmetry ratio as a function of the imposed midpoint displacement for different loading speeds. Slow loading leads to symmetry breaking, whereas fast loading delays the growth of the asymmetric mode and allows the beam to recover the primary symmetric path.
(b) Mode-selection diagram in the underdamped regime obtained by sweeping the initial defect and the loading speed. The rescaled transition boundary follows an approximately straight line, consistent with the underdamped scaling law.
(c) Dynamic trajectories in the overdamped regime. The same transition from asymmetric buckling to dynamic stabilization is observed, although the response is governed by viscous relaxation rather than inertia.
(d) Mode-selection diagram in the overdamped regime. The transition boundary collapses in the rescaled plane, confirming the overdamped scaling law.
}
\label{fig:beam_data}
\end{figure*}

When dynamic loading is considered, the beam does not necessarily follow the quasi-static equilibrium path.
Instead, the response depends on the relative time scale between the imposed loading and the intrinsic growth rate of the unstable symmetry-breaking mode.
If the loading is sufficiently slow, the instability has enough time to develop, and the beam departs from the primary symmetric path.
If the loading is sufficiently fast, the growth of the unstable mode is delayed, and the beam can pass through the statically unstable interval before a large asymmetric deformation develops.
In this case, the structure eventually reaches the restabilized primary symmetric branch.

For the underdamped case, $\Omega \ll 1$, inertia dominates the response.
Figure~\ref{fig:beam_data}(a) shows the evolution of the asymmetry ratio $\mathcal{H}$ as a function of the imposed midpoint displacement $\delta Z$ for different loading speeds $V$.
At low loading speeds, $\mathcal{H}$ grows rapidly after the first pitchfork point, indicating that the beam loses symmetry and buckles into an asymmetric mode.
As the loading speed increases, the onset of symmetry breaking is progressively delayed.
Above a critical loading speed, the asymmetry ratio remains close to zero throughout the unstable interval, showing that the beam successfully bypasses the symmetry-breaking branch and recovers the primary symmetric mode after the second pitchfork point.
These trajectories demonstrate a rate-dependent transition from quasi-static buckling to dynamic stabilization.
Figure~\ref{fig:beam_data}(b) summarizes this transition through a two-dimensional parameter sweep over the initial defect $\Psi$ and the loading speed $V$.
Each point in the mode-selection diagram corresponds to one dynamic simulation and is classified according to whether the beam ultimately selects the asymmetric mode or remains on the primary symmetric path.
The boundary separates the slow-loading regime, where imperfections are amplified, from the fast-loading regime, where the unstable growth is dynamically suppressed.
When the same data are plotted in the rescaled plane $\log \left[ \Psi V^{-1} \right] \sim V^{-1}$, the transition boundary becomes approximately straight.
This linear trend supports the proposed scaling law for the underdamped regime and confirms that the critical loading speed depends systematically on the initial defect amplitude.

We next perform a similar investigation for the overdamped regime, $\Omega \gg 1$, where viscous damping dominates over inertia.
Figure~\ref{fig:beam_data}(c) shows the dynamic trajectories for different loading speeds.
Although the detailed temporal response differs from the underdamped case, the same qualitative mechanism is observed.
For slow loading, the beam has sufficient time to relax toward the asymmetric equilibrium branch after the first pitchfork point, leading to symmetry breaking.
For fast loading, the deformation remains close to the primary symmetric path and the beam passes through the unstable interval before the asymmetric mode can grow appreciably.
Thus, even in the overdamped limit, sufficiently rapid loading enables dynamic traversal of the statically unstable regime.
Figure~\ref{fig:beam_data}(d) presents the corresponding mode-selection diagram in the overdamped regime.
The transition boundary again separates the asymmetric-buckling regime from the dynamically stabilized symmetric regime.
Compared with the underdamped case, the relevant scaling involves the combined parameter $\Omega V$, reflecting the balance between viscous relaxation and the loading rate.
When the data are plotted in the rescaled plane $\log\left[ \Psi(\Omega V)^{-3/4} \right] \sim (\Omega V)^{-3/4}$, the transition boundary is approximately linear.
This agreement confirms that the overdamped simulations follow the predicted scaling law and further demonstrates that dynamic mode selection is governed by a universal competition between imperfection growth and loading-induced delay.

\subsection{Pre-buckled ribbon under transverse shear}

We next consider a pre-buckled ribbon subjected to transverse shear.
The axial pre-compression is again fixed at $\delta L = 0.5$, and the clamped end is displaced through a prescribed Dirichlet boundary condition.
In contrast to the planar beam, the ribbon response involves out-of-plane bending and twisting.
To quantify the symmetry of the ribbon, we introduce the asymmetry ratio $\mathcal{A}$, defined as
\begin{equation}
\mathcal{A}
=
\int_{1/2}^{1} {\kappa}_{2}(s) l\, ds
-
\int_{0}^{1/2} {\kappa}_{2}(s)l\, ds ,
\end{equation}
where $\kappa_{2}$ is the normalized out-of-plane curvature.
For a symmetric ribbon configuration, the integrated out-of-plane curvature is balanced between the two halves of the ribbon and therefore $\mathcal{A}=0$.
A non-zero value of $\mathcal{A}$ indicates an asymmetric out-of-plane deformation and is used to identify symmetry breaking in the ribbon.

\begin{figure*}[h!]
\centering
\includegraphics[width=1.0\linewidth]{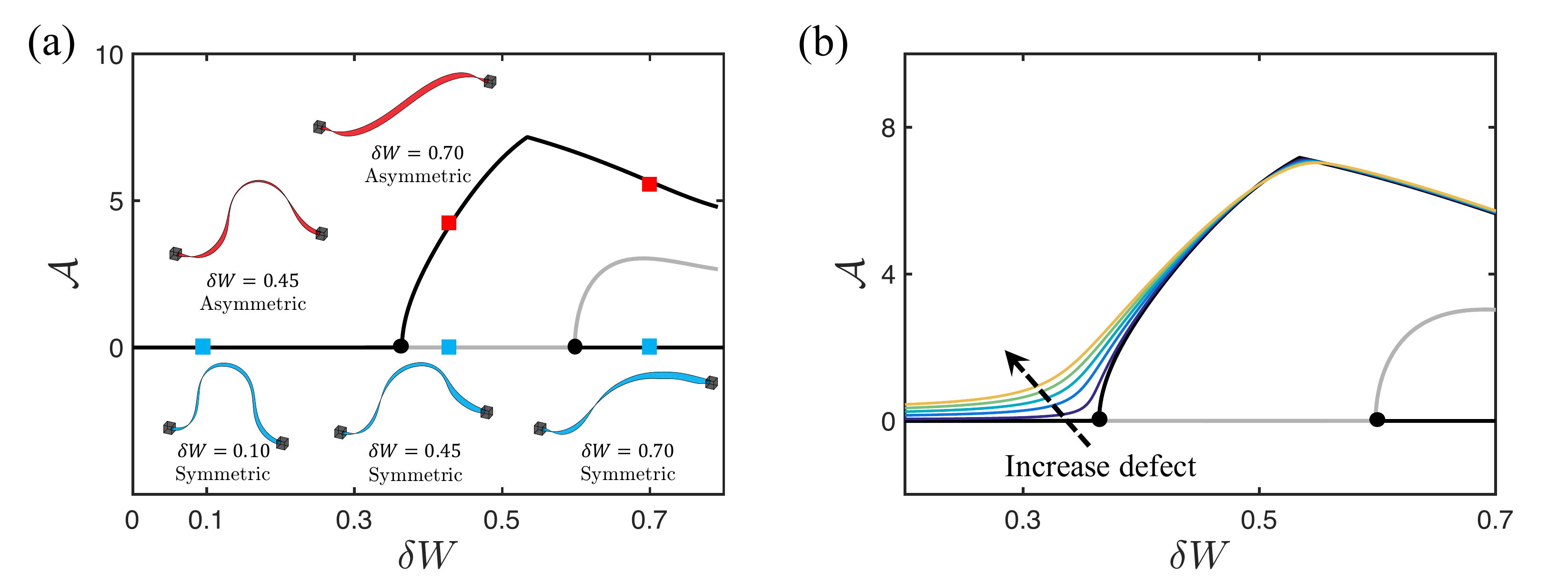}
\caption{
Static bifurcation of a pre-compressed ribbon under transverse shear.
(a) Bifurcation diagram of the ideal ribbon system. The primary symmetric branch loses stability at the first pitchfork bifurcation, giving rise to two asymmetric out-of-plane deformation branches, and regains stability after the second pitchfork bifurcation.
(b) Bifurcation diagram of the ribbon system with an imposed rotational defect. The defect unfolds the pitchfork bifurcation and biases the static response toward one of the asymmetric branches.
}
\label{fig:ribbon_static}
\end{figure*}

\begin{figure*}[h!]
\centering
\includegraphics[width=1.0\linewidth]{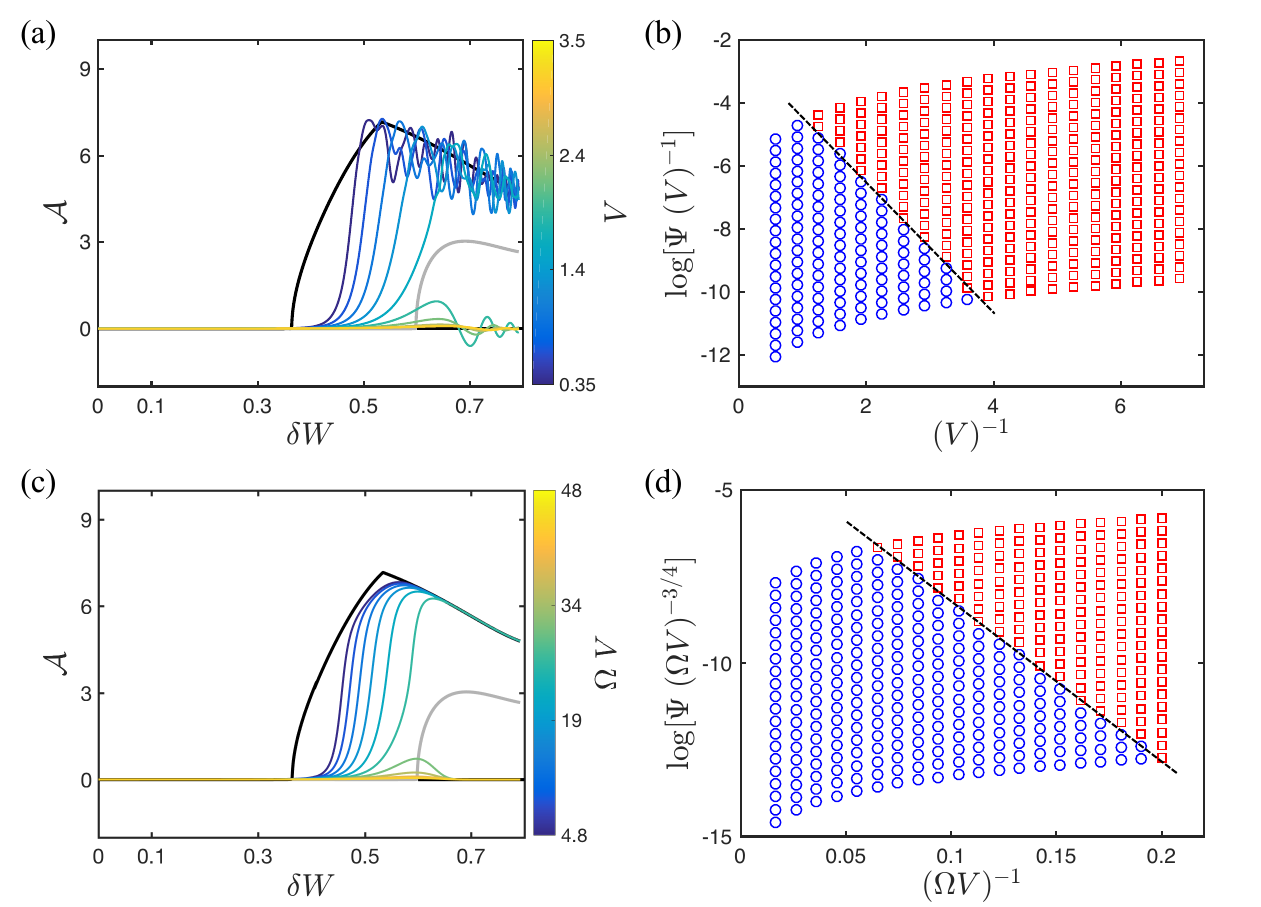}
\caption{
Dynamic bifurcation of a pre-compressed ribbon under transverse shear.
(a) Dynamic trajectories in the underdamped regime, showing the evolution of the asymmetry ratio with transverse shear displacement for different loading speeds. Slow loading results in asymmetric out-of-plane buckling, whereas fast loading suppresses the growth of the asymmetric mode.
(b) Mode-selection diagram in the underdamped regime. The approximately linear transition boundary in the rescaled plane confirms the underdamped scaling law.
(c) Dynamic trajectories in the overdamped regime. The ribbon displays the same rate-dependent transition from asymmetric buckling to dynamic stabilization, governed by the balance between viscous relaxation and loading rate.
(d) Mode-selection diagram in the overdamped regime. The collapse of the transition boundary in the rescaled plane confirms the overdamped scaling law.
}
\label{fig:ribbon_data}
\end{figure*}

The static bifurcation diagram of the ideal ribbon is shown in Fig.~\ref{fig:ribbon_static}(a).
The ribbon initially follows a primary symmetric branch under transverse shear.
As the shear displacement increases, this branch loses stability at the first pitchfork bifurcation point, and two asymmetric branches emerge.
These branches correspond to two symmetry-related out-of-plane deformation modes.
Over an intermediate loading range, the symmetric configuration is unstable.
After the second pitchfork bifurcation point, the symmetric branch regains stability, producing the same type of restabilized primary path observed in the beam system.
This result shows that the double-pitchfork mechanism is not restricted to planar bending, but also occurs in ribbon-like structures involving coupled bending and twisting.
Figure~\ref{fig:ribbon_static}(b) shows the static response of the ribbon with an imposed rotational defect $\Psi$.
As in the beam case, the defect unfolds the ideal pitchfork bifurcation and removes the exact symmetry between the two asymmetric branches.
The equilibrium path is therefore biased toward the deformation mode selected by the imperfection.
This unfolded response provides the static reference for understanding the dynamic simulations, in which the final mode depends on whether the imposed defect has enough time to grow during the passage through the unstable regime.

When dynamic transverse shear is applied, the ribbon response again becomes rate dependent.
For slow loading, the ribbon follows the quasi-static instability and develops a pronounced asymmetric out-of-plane curvature.
For fast loading, the instability is delayed and the ribbon remains close to the primary symmetric deformation until the symmetric branch restabilizes.
The dynamic response of the ribbon therefore provides a second, geometrically distinct example of rate-controlled mode selection.

For the underdamped case, $\Omega \ll 1$, inertia dominates the dynamic response.
Figure~\ref{fig:ribbon_data}(a) shows the asymmetry ratio $\mathcal{A}$ as a function of the transverse shear displacement $\delta W$ for different loading speeds $V$.
At low loading speeds, the asymmetry ratio grows after the first pitchfork point, indicating that the ribbon buckles into an asymmetric out-of-plane mode.
As the loading speed increases, this growth is delayed.
For sufficiently high loading speeds, $\mathcal{A}$ remains small throughout the unstable interval, showing that the ribbon bypasses the asymmetric branches and eventually recovers the primary symmetric mode.
This behavior is directly analogous to the beam response, despite the more complex three-dimensional deformation of the ribbon.
Figure~\ref{fig:ribbon_data}(b) presents the corresponding mode-selection diagram obtained by sweeping the initial defect $\Psi$ and the loading speed $V$.
The diagram identifies two regimes: an imperfection-dominated regime, in which the ribbon selects an asymmetric out-of-plane mode, and a dynamically stabilized regime, in which the ribbon remains close to the primary symmetric path.
The transition boundary becomes approximately linear in the rescaled plane $\log \left[ \Psi \;(V)^{-1} \right] \sim (V)^{-1}$.
This result confirms that the same underdamped scaling law captures the dynamic transition in both the planar beam and the ribbon systems.

We next examine the overdamped ribbon response, $\Omega \gg 1$.
Figure~\ref{fig:ribbon_data}(c) shows the dynamic trajectories for different loading speeds.
For slow loading, the ribbon relaxes toward the asymmetric branch once the primary symmetric branch loses stability.
For fast loading, the imposed shear drives the system across the unstable regime before the asymmetric curvature can grow to a finite amplitude.
Consequently, the ribbon remains close to the symmetric path and reaches the restabilized primary mode.
The overdamped ribbon simulations therefore demonstrate that dynamic stabilization persists even when the response is dominated by viscous damping.
Figure~\ref{fig:ribbon_data}(d) shows the overdamped mode-selection diagram.
As in the beam system, the boundary separates the asymmetric-buckling regime from the dynamically stabilized regime.
The collapse of the transition boundary in the rescaled plane $\log\left[ \Psi\; (\Omega V)^{-3/4} \right] \sim (\Omega V)^{-1}$ confirms the overdamped scaling law.
Together with the beam results, these ribbon simulations demonstrate that the proposed dynamic mode-selection mechanism is robust across different geometries and deformation modes.

\section{Supplemental Movies}
\label{sec:movies}

\noindent\textbf{Movie S1. Dynamic bridging in a von Mises truss.}
Comparison of the dynamic responses of a von Mises truss under
slow and fast end-shortening. The evolving configurations are
shown alongside the corresponding trajectories on the elastic
energy landscape in Fig.~1(b) of the main text.

\medskip

\noindent\textbf{Movie S2. Dynamic bridging under midpoint indentation.}
Comparison of the dynamic responses of a pre-compressed beam
under slow and fast midpoint indentation. The evolving
configurations are shown alongside the corresponding trajectories
in the $(\delta Z,\mathcal{H})$ plane in Fig.~3(a) of the main text.

\medskip

\noindent\textbf{Movie S3. Dynamic bridging under transverse shear.}
Comparison of the dynamic responses of a pre-compressed ribbon
under slow and fast transverse shear. The evolving configurations
are shown alongside the corresponding trajectories in the
$(\delta W,\mathcal{A})$ plane in Fig.~3(b) of the main text.
%TC:endignore

\end{document}